\documentclass[conference,compsoc,10pt,letterpaper]{IEEEtran}

\usepackage[nocompress]{cite}

\usepackage{amsmath,amssymb,balance}
\usepackage{graphicx}
\usepackage{url}
\usepackage{booktabs}
\usepackage[T1]{fontenc}

\begin{document}

\title{Entanglement Distillation via Hybrid Coherent
Control of Paths and Causal Order}

\author{%
\IEEEauthorblockN{%
Kiran Sreedhar Ram\IEEEauthorrefmark{1},
Seng W. Loke\IEEEauthorrefmark{1},
Jinho Choi\IEEEauthorrefmark{2},
Sutharshan Rajasegarar\IEEEauthorrefmark{1}, \\Chathurika Ranaweera\IEEEauthorrefmark{1},
and Ria Rushin Joseph\IEEEauthorrefmark{1}}
\IEEEauthorblockA{%
\IEEEauthorrefmark{1}Faculty of Science, Engineering and Built Environment,\\
Deakin University, Victoria, Australia}
\IEEEauthorblockA{%
\IEEEauthorrefmark{2}School of Electrical and Mechanical Engineering,\\
Adelaide University, Adelaide, South Australia, Australia}
\IEEEauthorblockA{Email: s215192387@deakin.edu.au}
}

\maketitle
\pagestyle{plain}
\thispagestyle{plain}

\begin{abstract}
Reliable distribution of high quality entanglement remains one of the critical challenges in realizing large scale quantum networks. Entanglement distillation can provide high fidelity and high concurrence links between distributed quantum processors. The number of raw pairs needed to reach a target fidelity depends on the protocol and its implementation. We introduce a Hybrid entanglement distillation protocol (EDP) in which two shared Bell diagonal pairs coherently control the propagation paths and local gate orders of initially separable target qubits. For suitable Bell diagonal inputs, including Werner states, the accepted target pair has higher fidelity and concurrence than either input. We derive the measurement conditioned operation and show that the relative vacuum phase between the paths can change the conditional entanglement. For independent Bell diagonal inputs, the specified vacuum extensions, ideal calibration and local corrections yield exactly the same unnormalized accepted state as the EDP of Deutsch, Ekert, Jozsa, Macchiavello, Popescu and Sanpera (DEJMPS). The two implementations therefore have identical success probabilities and conditional outputs in this limit, but respond differently to coherent errors. We simulate repeated distillation under correlated gate angle and control phase errors by propagating the full density matrix at each layer. Starting from Werner type pairs of fidelity $0.55$, the Hybrid protocol reaches fidelity $0.95$ at a common offset of $6^\circ$ using approximately $26{,}400$ raw pairs on average, compared with $320{,}770$ for DEJMPS and $10.76$ million for the EDP of Zuo, Hanks and Kim (ZHK). At $8.6^\circ$, the Hybrid output retains fidelity $0.982$ and concurrence $0.971$ at layer~20, while both benchmark EDPs have numerically zero concurrence. Under the specified error model and suitable Bell diagonal inputs, including Werner states, the Hybrid protocol can thus lower the raw pair cost of reaching a target fidelity and, in an offset regime, preserve entanglement where neither DEJMPS nor ZHK EDP does.
\end{abstract}

\section{Introduction}

Quantum computing is advancing rapidly, yet the difficulty of
scaling individual processors has motivated distributed quantum
computing (DQC), which links multiple quantum processing units
(QPUs) to achieve practical quantum advantage~\cite{boschero2025distributed}. In DQC, qubits are distributed among multiple QPUs. Hence DQC uses fragile shared entanglement to transfer quantum
states~\cite{bennett1993teleporting}, extend remote links through entanglement swapping, and perform
nonlocal operations on qubits via telegate or teledata~\cite{boschero2025distributed}~\cite{barral2025review}. Pre-shared entangled pairs or Bell pairs are essentially the
simplest building block of DQC~\cite{gottesman1999demonstrating}~\cite{loke2023distributed}. Teleportation and nonlocal gates rely on shared entanglement, and the quality of the shared pairs influences the accuracy of these operations. High fidelity with the intended Bell state, and unity concurrence, is therefore an important goal, although two pairs with the same Bell fidelity can produce different errors~\cite{unnikrishnan2020authenticated,van2006distributed,dur2003entanglement,main2025distributed,wootters1998entanglement}. But in practice, transmission loss, imperfect quantum memories
and operational errors degrade the fidelity as well as concurrence of the
Bell pairs~\cite{prakash2007effect,sena2025high,hubel2007high,razavi2009quantum,davies2024entanglement}.
    
    Entangled pair fidelity and concurrence requirements in DQC depend on the protocol, logical error rate, and available error control techniques \cite{li2012high} \cite{sutcliffe2025distributed}. Entanglement distillation can convert multiple noisy pairs into fewer but higher fidelity and high concurrence pairs using local operations and classical communication (LOCC). Therefore, for reliable logical computation, a distributed quantum computing network (DQCN) need not start with extremely high fidelity raw entanglement \cite{larasati2025towards}\cite{deutsch1996quantum}. For certain Bell diagonal input states, distillation
protocols that use two input pairs to produce one output
pair can achieve higher conditional output fidelity at
the expense of a lower success probability\cite{rozpkedek2018optimizing,zuo2023coherent}. There are numerous entanglement distillation protocols (EDPs) available. Among them, DEJMPS, introduced by Deutsch et al. \cite{deutsch1996quantum} in 1996, is commonly used as a benchmark for evaluating new protocols for distilling entangled qubit pairs \cite{rozpkedek2018optimizing}\cite{krastanov2019optimized}\cite{zhao2021practical}\cite{liu2026dynamic}. Conventional entanglement distillation protocols employ definite causal ordering. Departing from this framework, Zuo et al. \cite{zuo2023coherent} proposed a four to one distillation protocol, hereafter termed ZHK, that exploits indefinite causal order (ICO) by coherently superposing the orders of two DEJMPS distillation steps. A noisy shared entangled pair controls this ordering. The ZHK protocol acts on four Bell diagonal input pairs.
For one example in which the four pairs were Werner type states with differing fidelities, Zuo et al.
reported both higher output fidelity and higher success probability than the definite order strategies they compared. \cite{zuo2023coherent}. 
    
    Coherent control of  quantum channels and order of operations offers new possibilities for quantum communication. In a superposition of paths (SPP) configuration, an information carrier, such as a photon, propagates coherently along alternative paths associated with different channel configurations \cite{aharonov1990superpositions}\cite{oi2003interference}\cite{aaberg2004subspace}. A related but distinct approach uses a quantum switch to coherently control the order in which two channels act on a target system \cite{chiribella2009beyond}\cite{chiribella2013quantum}. The control states \( |0\rangle \) and \( |1\rangle \) select the two opposite orders; preparing the control in a coherent superposition, such as \( |+\rangle = (|0\rangle + |1\rangle)/\sqrt{2} \), and preserving this coherence produces a superposition of these orders. The quantum switch thereby provides a realization of ICO, which can offer advantages in many quantum communication tasks \cite{oreshkov2012quantum}\cite{araujo2015witnessing}\cite{chiribella2021indefinite}. 

Many ICO and SPP induced quantum communication protocols are emerging that have advantages which are not achievable using conventional protocols. For example, ICO can activate perfect quantum communication through certain entanglement breaking channels \cite{chiribella2021indefinite} and have been employed in protocols for entanglement distillation \cite{zuo2023coherent} and probabilistic channel distillation \cite{kechrimparis2025probabilistic}. ICO based protocols have also been proposed for deterministic generation of entangled target states at distant nodes, using pre-shared entangled control resources \cite{liu2025deterministic}\cite{koudia2023deterministic}. SPP can generate entanglement between initially separable targets \cite{sk2026entanglement}. In the SPP assisted teleportation protocol of Mondal et al.~\cite{mondal2026path}, an auxiliary qubit coherently controls two paths implementing the
teleportation process, allowing the two alternatives to interfere. With this additional resource, an unknown qubit can be teleported with unit fidelity and success probability $1/4$ for certain separable shared states, including pure product states.These developments motivate investigating ICO and SPP as potential resources for DQC (or quantum networking). Their advantages must  be assessed against explicitly defined baselines, accounting for control resources and success probabilities.

The need for high fidelity shared entanglement in DQC motivates investigating alternative protocols for entanglement purification. Previous work by Zuo et al. \cite{zuo2023coherent} incorporates ICO by coherently controlling the order of multiple DEJMPS entanglement distillation steps. This construction establishes a role for coherent order control at the level of existing distillation subroutines (DEJMPS), but leaves a distinct design question; can a purification operation instead be constructed directly through the combined coherent control of propagation paths and elementary local transformations? To address this question, we propose a Hybrid protocol combining SPP with ICO. Our Hybrid protocol is motivated by earlier work on
entanglement generation through coherent control of
operation order~\cite{koudia2023deterministic,
liu2025deterministic}. In a distributed setting, shared
entangled control qubits can be used to establish
entanglement between initially separable target qubits
through local quantum switches and subsequent control
measurements. This process can be understood as
entanglement transfer from the controls to the targets.
This raises a natural question: can such an entanglement
transfer mechanism be extended to entanglement
distillation using two noisy shared pairs? To investigate this question, we retain the quantum
switch as the basic entanglement transfer mechanism
and coherently combine two different switch
configurations using SPP. The two configurations
are based on the gate pairs considered by Koudia
\textit{et al.}~\cite{koudia2023deterministic}
and Liu and Wei~\cite{liu2025deterministic},
respectively. At each node, we place one configuration
in each propagation path, allowing the corresponding
operation histories to interfere. One shared noisy
Bell diagonal pair controls the operation order within
either path, while a second independently prepared
pair controls the propagation paths. For suitable
inputs and operating conditions, measurements of
the controls, classical communication and local
corrections produce an accepted target pair with
higher fidelity and concurrence than either input.

For our Hybrid EDP, we derive the conditional output states and their
associated probabilities. At a specified calibrated operating point, with matched vacuum phases and fixed local corrections, we analytically prove that the resultant Bell diagonal fidelity and its success probability coincide exactly with those of DEJMPS protocol for arbitrary Bell diagonal input pairs. Because both protocols consume two shared input pairs per attempt, this correspondence also establishes equal yield under the same acceptance convention and ideal operation assumptions. The simulations further show that relative vacuum phases affect the conditional
output entanglement.  Under the specified coherent
error model, for suitable Bell diagonal inputs, including Werner states, our Hybrid protocol can retain entanglement and reduce
raw pair consumption, in selected regimes, compared with DEJMPS and ZHK. These benefits depend on the error type, target fidelity and resource assumptions, rather than indicating uniform superiority. The paper is organised as follows. Section~2 presents our Hybrid protocol and its conditional outputs, and Section~3 establishes the calibrated correspondence with DEJMPS. Sections~4 and~5 describe the coherent error model, simulation details and resource accounting. Section~6 provides results of the simulations and discusses parameter sensitivity and compares fidelity, concurrence, success probability and yield, including the limitations of the observed advantages. Section~7 concludes the paper.
Supporting derivations and proofs are provided in
Appendices~A to E.

\section{Entanglement distillation through hybrid path and order control}

\begin{figure}
    \centering
    \includegraphics[width=1\linewidth]{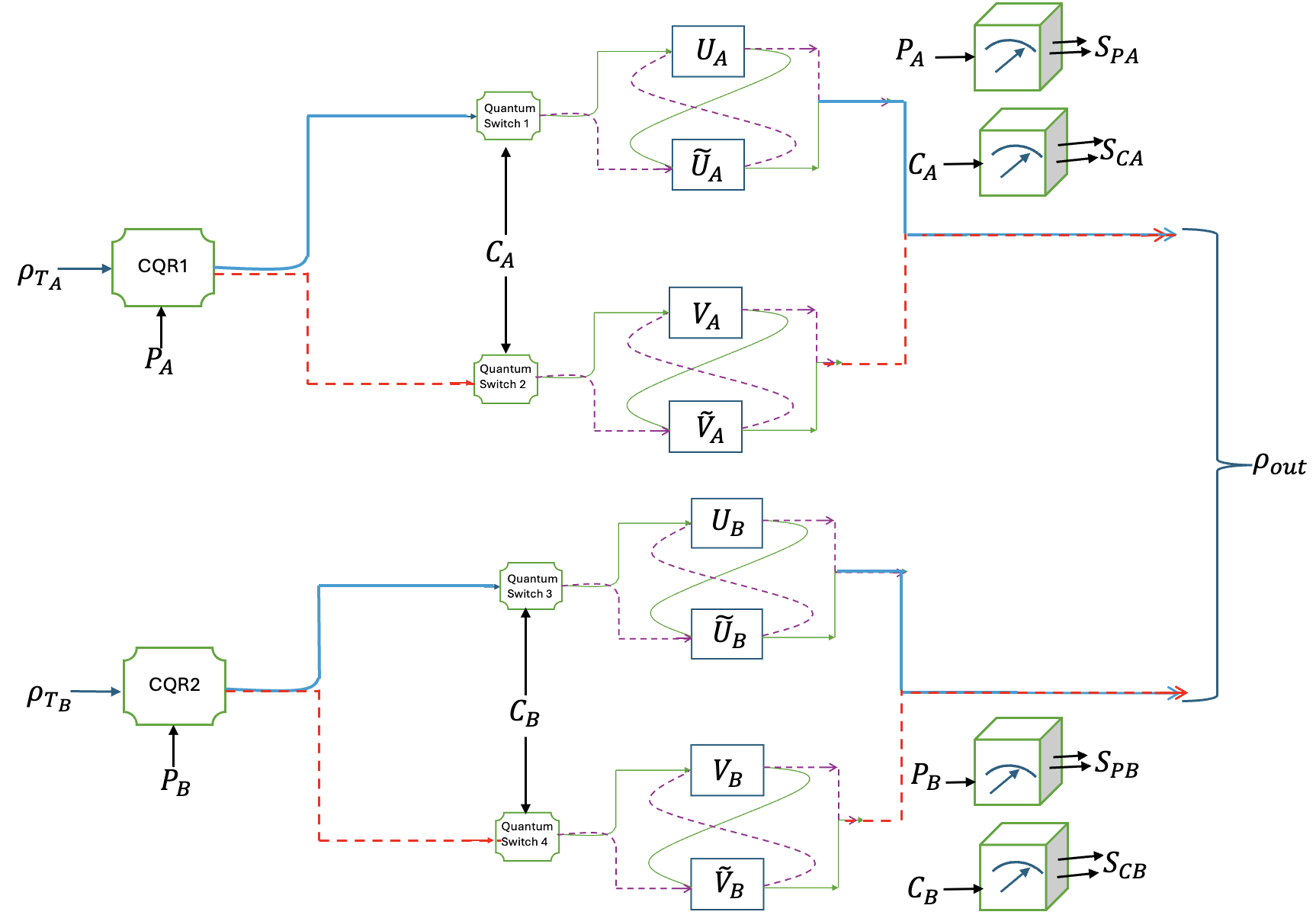}
    \caption{Hybrid SPP ICO entanglement distillation protocol.
Alice and Bob locally prepare initially separable targets
\(\rho_{T_A}\) and \(\rho_{T_B}\). The shared Bell diagonal state
\(\rho_P\) (or \(P_A P_B\)) controls the coherent quantum
routers (CQR1 and CQR2) \cite{yuan2015experimental}, while \(\rho_C\) (or \(C_A C_B\)) controls the operation order within each path. Blue solid and red dashed lines indicate
alternative propagation paths; green solid and purple
dashed lines indicate opposite operation orders.
The control qubits are measured in the \(X\) basis,
with outcomes \(S_{PA},S_{PB},S_{CA},S_{CB}\in\{+1,-1\}\).
}
    \label{fig:1}
\end{figure}

The Hybrid EDP illustrated in Figure. 1 is formulated in this section. Two shared Bell diagonal pairs control,
respectively, the propagation paths and the order of local
operations acting on initially separable target qubits.
Following these controlled transformations and measurements of
the control qubits, classical communication determine
the accepted outcomes and local output corrections. We first
specify the input states and operating assumptions, then
derive the conditional target states and the probabilities
of obtaining them.

\subsection{Input states and operating assumptions}
\label{subsec:hybrid-input-states}

Consider two distant parties, Alice and Bob, who locally
prepare target qubits in the input states
\(\phi_{T_A}\) and  \(\phi_{T_B}\), respectively, The target qubits are initially seperable:
\begin{equation}
\begin{aligned}
|\phi_{T_A}\rangle
&= \sqrt{\alpha_A}|0\rangle
 + \sqrt{1-\alpha_A}|1\rangle, \\
|\phi_{T_B}\rangle
&= \sqrt{\alpha_B}|0\rangle
 + \sqrt{1-\alpha_B}|1\rangle,
\end{aligned}
\label{eq:hybrid-target-states}
\end{equation}
with \(0\leq\alpha_A,\alpha_B\leq 1\).

Alice and Bob share two independently prepared Bell diagonal states, \(\rho_P \), comprising two qubits \(P_A\) and \(P_B\), and \(\rho_C \), comprising two qubits \(C_A\) and \(C_B\), which serve as the path control and order control resources, respectively. Alice holds qubits \(P_A\) and \(C_A\), while Bob holds \(P_B\) and \(C_B\). We label the four Bell states by two bits $x,z\in\{0,1\}$ \cite{araneda2016telecloning}:
\begin{equation}
|B_{xz}\rangle
= \frac{1}{\sqrt{2}}
  \sum_{k=0}^{1} (-1)^{zk}|k,k\oplus x\rangle.
\label{eq:binary-bell-states}
\end{equation}
The bit $x$ selects the Bell family ($\Phi$ for $x=0$ and $\Psi$ for $x=1$), while
$z$ selects the relative sign ($+$ for $z=0$ and $-$ for $z=1$).
Thus, the Bell basis $\mathcal{B}=\{\Phi^+,\Phi^-,\Psi^+,\Psi^-\}$
is labelled as follows:
$B_{00}=\Phi^+$, $B_{01}=\Phi^-$, $B_{10}=\Psi^+$ and $B_{11}=\Psi^-$ \cite{nielsen2000quantum,deutsch1996quantum}. 

The path control and order control pairs are prepared independently in Bell diagonal states~\cite{lang2010quantum}:
\begin{equation}
\begin{aligned}
\rho_P
&= \sum_{x,z=0}^{1} p_{B_{xz}}
   \bigl(|B_{xz}\rangle\langle B_{xz}|\bigr)_{P_A P_B}, \\
\rho_C
&= \sum_{y,w=0}^{1} q_{B_{yw}}
   \bigl(|B_{yw}\rangle\langle B_{yw}|\bigr)_{C_A C_B}.
\end{aligned}
\label{eq:hybrid-resource-states}
\end{equation}
Here $(x,z)$ labels the state of the path control pair, and $(y,w)$
labels the state of the order control pair using the same convention.
Their Bell probabilities satisfy:
\begin{equation}
\begin{aligned}
0 \leq p_{B_{xz}} \leq 1, \qquad
&\sum_{x,z=0}^{1} p_{B_{xz}} = 1, \\
0 \leq q_{B_{yw}} \leq 1, \qquad
&\sum_{y,w=0}^{1} q_{B_{yw}} = 1.
\end{aligned}
\label{eq:resource-normalization}
\end{equation}
The two probability distributions need not be identical. The initial joint control target state is:
\begin{equation}
\rho_{\mathrm{in}}
= \rho_P \otimes \rho_C
  \otimes \rho_{T_A} \otimes \rho_{T_B},
\label{eq:hybrid-initial-state}
\end{equation}
where
\(\rho_{T_A}=|\phi_{T_A}\rangle\langle\phi_{T_A}|\) and
\(\rho_{T_B}=|\phi_{T_B}\rangle\langle\phi_{T_B}|\)
denote the locally prepared target states.

Each party uses a single order control qubit across both
local path branches: \(C_A\) controls the two quantum switches at Alice, and \(C_B\) controls the two quantum switches at Bob. Throughout the ideal protocol analysis, local preparation, coherent routing, gate operations, measurements and
feed forward are assumed error free. The input entangled
states are noisy, and post selection remains
probabilistic. Every attempt consumes both shared resource
pairs; an accepted attempt retains the target pair. The locally prepared targets are not additional shared
entanglement resources, but are separable states.

\subsection{Local path and order controlled transformations}
\label{subsec:local controlled transformations}

At each node \(j\in\{A,B\}\), the path control register
\(P_j\) coherently selects between two propagation paths
for the target \(\rho_{T_j}\). The upper path contains the
operations \(U_j\) and \(\widetilde{U}_j\), whereas the
lower path contains \(V_j\) and \(\widetilde{V}_j\) (see Fig.~\ref{fig:1}).  We use the computational basis value
\(P\in\{0,1\}\) of \(P_j\) to label the selected path:
\(P=0\) selects the upper path, and \(P=1\) selects
the lower path. Within either path, the
order control register \(C_j\), with its computational basis value \(C\in\{0,1\}\), coherently selects
the order of the two operations \cite{chiribella2013quantum}. For \(C=0\), the selected order is
\(U_j\widetilde{U}_j \) or
\(V_j\widetilde{V}_j \) and
for \(C=1\), the order is reversed. Throughout, the rightmost operator acts
first \cite{chiribella2013quantum, patra2026communication}. 

Let \(H^{(j)}_{PC}\) denote the target transformation
associated with the path label \(P\) and the order
label \(C\). Thus, each node has four histories indexed by the two
control bits \((P,C)\).  The four local histories are listed
in Table~\ref{tab:1}. 

\begin{table}[t]
\centering
\caption{Local target histories selected by the
path control and order control registers.
}
\label{tab:1}
\renewcommand{\arraystretch}{1.3}
\begin{tabular}{ccl}
\hline
Path \(P\)& Order \(C\)& Target transformation \(H^{(j)}_{PC}\)\\
\hline
\(0\) & \(0\) &
\(H^{(j)}_{00}=U_j\widetilde{U}_j\)\\
\(0\) & \(1\) &
\(H^{(j)}_{01}=\widetilde{U}_jU_j\) \\
\(1\) & \(0\) &
\(H^{(j)}_{10}=V_j\widetilde{V}_j\) \\
\(1\) & \(1\) &
\(H^{(j)}_{11}=\widetilde{V}_jV_j\) \\
\hline
\end{tabular}
\end{table}

For the gate family considered in this work, we
use the Pauli operators X, Y and Z. We define the y rotation gate
\(R_y(2\theta)=e^{-i\theta Y}\)\cite{nielsen2000quantum}. The operations at both nodes are chosen as:
\begin{equation}
\begin{aligned}
U_j &= Z,
&\qquad \widetilde{U}_j &= R_y(2\lambda), \\
V_j &= X,
&\qquad \widetilde{V}_j &= R_y(2\nu),
\end{aligned},
\label{eq:hybrid-gate-family}
\end{equation}
with independently adjustable real parameters
\(\lambda\) and \(\nu\). Substitution into Table~\ref{tab:1}
gives:
\begin{equation}
\begin{aligned}
H^{(j)}_{00} &= ZR_y(2\lambda), \\
H^{(j)}_{01} &= R_y(2\lambda)Z, \\
H^{(j)}_{10} &= XR_y(2\nu), \\
H^{(j)}_{11} &= R_y(2\nu)X.
\end{aligned}
\label{eq:hybrid-occupied-histories}
\end{equation}
Thus, \(C=0\) places the rotation before the Pauli
operation, while \(C=1\) places it after the Pauli
operation. Since these operations generally do not
commute, the two order histories can produce
different target transformations. Each $H^{(j)}_{PC}$ describes the target operation on the occupied
path; the next subsection accounts for the vacuum amplitude
contributed by the unoccupied path.

\subsection{Vacuum extended coherent path control}
\label{sec:vacuum-path-control}

The histories $H_{PC}^{(j)}$ defined in
Table~\ref{tab:1} act only on the target qubit $\rho_{T_j}$. Using the standard quantum switch construction in \cite{ebler2018enhanced}, we include
the order control register $C_j$ and obtain the
following ideal quantum switched operators for the two paths:\\
\begin{equation}
\begin{aligned}
S^{U,j}
&=\sum_{C=0}^{1}
|C\rangle\langle C|_{C_j}\otimes H_{0C}^{(j)},\\
S^{V,j}
&=\sum_{C=0}^{1}
|C\rangle\langle C|_{C_j}\otimes H_{1C}^{(j)}.
\end{aligned}
\label{eq:switch-history-relation}
\end{equation}
Thus, $S^{U,j}$ combines histories $H_{00}^{(j)}$ and
$H_{01}^{(j)}$, whereas $S^{V,j}$ combines
$H_{10}^{(j)}$ and $H_{11}^{(j)}$. Coherent path control must also specify the action of
the unoccupied arm \cite{chiribella2019quantum, patra2026communication}. The vacuum state
$|\mathrm{vac}\rangle$ denotes the absence of the target
carrier, not its logical state $|0\rangle$ \cite{chiribella2019quantum}. The extended
target space is \cite{chiribella2019quantum, patra2026communication}:
\begin{equation}
\widehat{\mathcal H}_{\rho_{T_j}}
=
\mathcal H_{\rho_{T_j}}
\oplus\operatorname{span}\{|\mathrm{vac}\rangle\}.
\label{eq:extended-target-space}
\end{equation}
The order control qubit remains present in both occupied and vaccum sectors.

More generally, let
$\{U_{j,m}\}$, $\{\widetilde U_{j,n}\}$,
$\{V_{j,r}\}$ and $\{\widetilde V_{j,s}\}$
be Kraus families for the four constituent channels, then 
following Table~1, the switched Kraus operators in Eq. \eqref{eq:switch-history-relation} become \cite{ebler2018enhanced}:
\begin{equation}
\begin{aligned}
S_{m,n}^{U,j}
&=|0\rangle\langle0|_{C_j}
  \otimes U_{j,m}\widetilde U_{j,n}
\\
&\quad+|1\rangle\langle1|_{C_j}
  \otimes\widetilde U_{j,n}U_{j,m},
\\
S_{r,s}^{V,j}
&=|0\rangle\langle0|_{C_j}
  \otimes V_{j,r}\widetilde V_{j,s}
\\
&\quad+|1\rangle\langle1|_{C_j}
  \otimes\widetilde V_{j,s}V_{j,r}.
\end{aligned}
\end{equation}
For trace preserving constituent channels,
the switched Kraus operators satisfy the
following completeness relations:
\begin{equation}
\begin{aligned}
\sum_{m,n}
(S_{m,n}^{U,j})^\dagger S_{m,n}^{U,j}
&=I_{C_jT_j},
\\
\sum_{r,s}
(S_{r,s}^{V,j})^\dagger S_{r,s}^{V,j}
&=I_{C_jT_j}.
\end{aligned}
\end{equation} \\We model each complete switched arm as a single device.
When the target carrier is absent, we assume that each Kraus operator of the arm acts on the order control qubit $C_j$ as a scalar multiple of the identity. With this device assumption, the vacuum extensions are \cite{chiribella2019quantum,patra2026communication}: 
\begin{equation}
\begin{aligned}
\widehat S_{m,n}^{U,j}
&=S_{m,n}^{U,j}\oplus a_{m,n}^{(j)}I_{C_j},\\
\widehat S_{r,s}^{V,j}
&=S_{r,s}^{V,j}\oplus b_{r,s}^{(j)}I_{C_j},
\end{aligned}
\qquad
\begin{aligned}
\sum_{m,n}|a_{m,n}^{(j)}|^2&=1,\\
\sum_{r,s}|b_{r,s}^{(j)}|^2&=1.
\end{aligned}
\label{eq:vacuum-extended-switches}
\end{equation} The coefficients $a^{(j)}_{m,n}$ and $b^{(j)}_{r,s}$ are the
vacuum amplitudes of the complete switched arms $P=0$ and $P=1$, respectively. We do not assume
that these coefficients are products of vacuum amplitudes assigned
to the individual gates. For independent arm environments, the local hybrid
Kraus operators are \cite{chiribella2019quantum, patra2026communication}:
\begin{equation}
\begin{aligned}
N_{j}^{m,n,r,s}
&=|0\rangle\langle0|_{P_j}
  \otimes b_{r,s}^{(j)}S_{m,n}^{U,j}\\
&\quad+
  |1\rangle\langle1|_{P_j}
  \otimes a_{m,n}^{(j)}S_{r,s}^{V,j}.
\end{aligned}
\label{eq:hybrid-kraus-operators}
\end{equation}
Each occupied  arm operation is therefore multiplied
by the vacuum amplitude of the other arm. For any state $\rho$ of the local path, order and target qubits $(P_j,C_j,T_j)$ at node $j$, the Hybrid channel is:\\
\begin{equation}
\mathcal E_{\mathrm{hyb}}^{(j)}(\rho)
=
\sum_{m,n,r,s}
N_{j}^{m,n,r,s}\rho\bigl(N_{j}^{m,n,r,s}\bigr)^\dagger.
\label{eq:local-hybrid-channel}
\end{equation}
The preceding completeness conditions give
$\sum_{m,n,r,s}(N_{j}^{m,n,r,s})^\dagger N_{j}^{m,n,r,s}
=I_{P_jC_j\rho_{T_j}}$, so this map is trace preserving. The vacuum extension construction and trace preservation
proof are given in Appendix~\ref{app:hybrid-derivation}.

For the ideal model, we assume single Kraus unitary
extensions and hence coherent, phase only vacuum action. Then the Kraus labels disappear and vaccum amplitude have unit magnitude but only phase:
$a_j=e^{i\theta_{aj}}$, $b_j=e^{i\theta_{bj}}$, and
$\vartheta_j=\theta_{aj}-\theta_{bj}$. Substituting
Eq.~\eqref{eq:switch-history-relation} into
Eq.~\eqref{eq:hybrid-kraus-operators} gives:
\begin{equation}
N_j
=
e^{i\theta_{bj}}
\sum_{P,C=0}^{1}
e^{iP\vartheta_j}
|P\rangle\langle P|_{P_j}
\otimes|C\rangle\langle C|_{C_j}
\otimes H_{PC}^{(j)}.
\label{eq:ideal-local-hybrid}
\end{equation}
The common phase is irrelevant as its a global phase; $\vartheta_j$ is the
relative path phase. To obtain the joint state in this unitary model, we use the Bell state definition in Eq.~\eqref{eq:binary-bell-states}. For corresponding input path and order control, we have:
$|B_{xz}\rangle_P\otimes|B_{yw}\rangle_C$,
Alice's control values $(p,c)$ correspond to Bob's
$(p\oplus x,c\oplus y)$.

Let $|\phi_T\rangle=|\phi_{T_A}\rangle\otimes|\phi_{T_B}\rangle$ and define the vacuum phase factors:
\[
\begin{aligned}
\gamma_x &= e^{i(\theta_{b_A}+\theta_{b_B}+x\vartheta_B)},\\
\eta_x   &= e^{i[\vartheta_A+(-1)^x\vartheta_B]} .
\end{aligned}
\]
The factor $\gamma_x$ is common to all four histories for a fixed
$x$, but it can differ between $x=0$ and $x=1$. Retaining this
factor, the state before measurement is:
\begin{equation}
\begin{aligned}
|\Psi^{xz,yw}\rangle
&=\frac{\gamma_x}{2}\sum_{p,c=0}^{1}
(-1)^{zp+wc}\eta_x^p\\
&\quad\times
|p,p\oplus x\rangle_P
\otimes|c,c\oplus y\rangle_C\\
&\quad\otimes
\left(
H_{pc}^{(A)}
\otimes H_{p\oplus x,c\oplus y}^{(B)}
\right)|\phi_T\rangle .
\end{aligned}
\label{eq:ideal-joint-state}
\end{equation}\\For the Bell diagonal resources, the probability of $|B_{xz}\rangle$ and $|B_{yw}\rangle$ are  $p_{B_{xz}}$ and $q_{B_{yw}}$, respectively, then the complete density matrix in the unitary model is:
\begin{equation}
\Omega
=
\sum_{x,z,y,w=0}^{1}
p_{B_{xz}}q_{B_{yw}}
|\Psi^{xz,yw}\rangle
\langle\Psi^{xz,yw}|.
\label{eq:ideal-joint-density}
\end{equation}
The expansion for Bell state input combinations, including the general
Kraus sum expression, is derived in
Appendix~\ref{app:hybrid-derivation}.

\subsection{Control measurements and conditional output states}
\label{sec:control-measurements}

Alice and Bob measure their path and order control
qubits in the Pauli-$X$ basis~\cite{nielsen2000quantum}.
We label the conventional basis states $|+\rangle$
and $|-\rangle$ by their respective eigenvalues $s=+1$ and $s=-1$:
\begin{equation}
|s\rangle_X =
\frac{|0\rangle+s|1\rangle}{\sqrt{2}},
\qquad s\in\{+1,-1\}.
\end{equation}
The measurement record is
$\boldsymbol{s}=(s_{PA},s_{PB},s_{CA},s_{CB})$,
with corresponding product state
$|\boldsymbol{s}\rangle_X$ in the register order
$(P_A,P_B,C_A,C_B)$.
The measured parities are $S_P=s_{PA}s_{PB}$ and
$S_C=s_{CA}s_{CB}$. For each Bell state input combination $(xz,yw)$ in the unitary
model of Section~2.3, define:
\begin{equation}
\begin{aligned}
    \sigma &=(-1)^zS_P,
    \qquad \tau=(-1)^wS_C,\\
    K_{pc}^{xy}
    &=H_{pc}^{(A)}
      \otimes H_{p\oplus x,c\oplus y}^{(B)}
\end{aligned}
\label{eq:effective-signs-histories}
\end{equation} \\ For each Bell state input combination, we represent the
parity class $(S_P,S_C)$ by the unnormalized vector:
\begin{equation}
\begin{aligned}
    |\chi_{S_P,S_C}^{xz, yw}\rangle
    &=\frac{\gamma_x}{4}\Bigl[
      K_{00}^{xy}+\tau K_{01}^{xy}
      +\sigma\eta_x K_{10}^{xy}\\
    &\hspace{3em}
      +\sigma\tau\eta_x K_{11}^{xy}
      \Bigr]|\phi_T\rangle .
\end{aligned}
\label{eq:conditional-sector-vector}
\end{equation}
For an individual measurement record $\boldsymbol{s}$ in this class,
the corresponding vector is:
\begin{equation}
|\chi_{\boldsymbol{s}}^{xz,yw}\rangle
=
\frac{s_{P_B}^{x}s_{C_B}^{y}}{2}
|\chi_{S_P,S_C}^{xz,yw}\rangle.
\label{eq:conditional-sector-vector2}
\end{equation}
The factor $1/2$ gives each record one quarter of the class probability. Thus, when
the class occurs, all four records give the same normalized target state. Adding their unnormalized density operators gives the unnormalized density operator for the class \cite{chitambar2014everything
}. Appendix~A gives the derivation.

For the independent Bell diagonal inputs considered here, the
unnormalized target state conditioned on one raw measurement
record $\boldsymbol{s}$ is:\\
\begin{equation}
\begin{aligned}
    \widetilde{\rho}_{\boldsymbol{s}}
    &=
    \left({}_X\langle\boldsymbol{s}|\otimes I_T\right)
    \Omega
    \left(|\boldsymbol{s}\rangle_X\otimes I_T\right)\\
    &=
    \sum_{x,z,y,w=0}^{1}
    p_{B_{xz}}q_{B_{yw}}
    |\chi_{\boldsymbol{s}}^{xz,yw}\rangle
    \langle\chi_{\boldsymbol{s}}^{xz,yw}|.
\end{aligned}
\label{eq:conditional-target-state}
\end{equation} \\Its probability ($p_s$) and normalized state ($\rho_s$) are:
\begin{equation}
\begin{aligned}
p_{\boldsymbol{s}}
&= \operatorname{Tr}\widetilde{\rho}_{\boldsymbol{s}},
&& 0 \leq p_{\boldsymbol{s}} \leq 1,\\
\rho_{\boldsymbol{s}}
&= \frac{\widetilde{\rho}_{\boldsymbol{s}}}{p_{\boldsymbol{s}}},
&& \text{if } p_{\boldsymbol{s}}>0.
\end{aligned}
\end{equation}
The probabilities satisfy
$\sum_{\boldsymbol{s}}p_{\boldsymbol{s}}=1$. For general channels, the projection formula remains
valid with $\Omega$ obtained from the complete Kraus
sum. Acceptance and local corrections are specified
in the next section.

\section{Calibrated correspondence with DEJMPS}
\label{sec:calibrated_correspondence}

We now specify the calibration, acceptance condition and
\textit{reduced local corrections} (see Figure~2) under which
our ideal Hybrid protocol reproduces the accepted output and
success probability of DEJMPS \cite{deutsch1996quantum}. Appendix B provides more details of DEJMPS distillation protocol. 

Here, \textit{reduced} means that the correction rule only
needs to align the outputs of the retained measurement
outcomes, for which $S_P=S_C$. The \textit{reduced local corrections} is sufficient for the accepted output correspondence established below and
its use in the cascade.

A \textit{layer} is one level in a recursive
sequence of purification operations. \textit{Layer}~0 denotes the
initial raw entangled pairs, before any purification.
\textit{Layer}~1 applies the chosen protocol to these pairs.
Each later \textit{layer} uses independently obtained accepted
outputs from the preceding \textit{layer} as its shared input pairs.
Repeating a failed attempt does not add a new purification
\textit{layer}. Thus, the \textit{layer} number describes the depth of
purification, rather than the total number of attempts
or the elapsed time.

\begin{figure}
    \centering
    \includegraphics[width=1\linewidth]{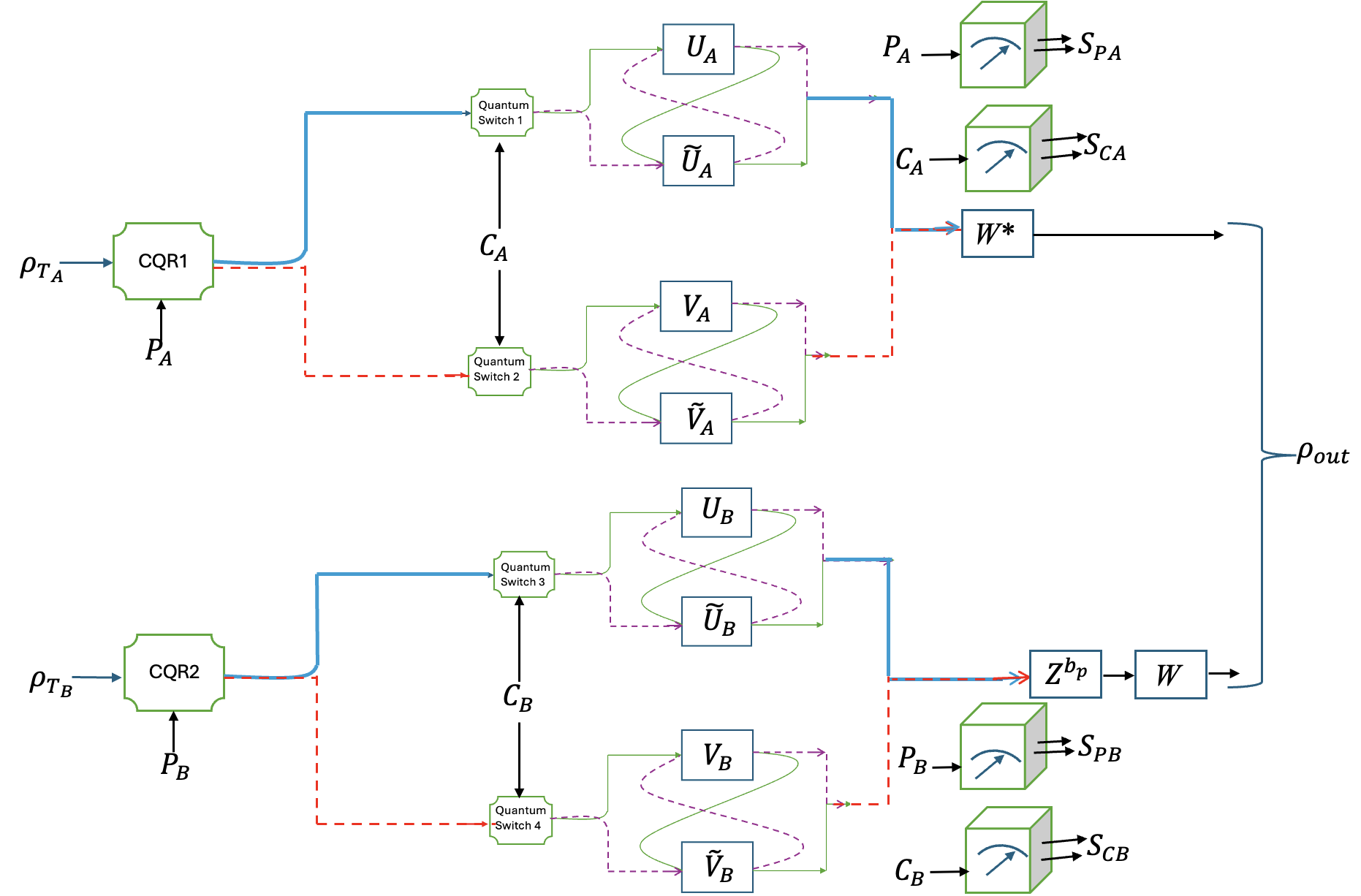}
    \caption{Hybrid SPP ICO entanglement distillation protocol
with the calibrated acceptance and \textit{reduced local correction} rule. Alice applies \(W^{*}\), and Bob applies \(Z^{b_P}\)
followed by \(W\), with \(b_P=(1-S_P)/2\), producing
the conditional output state \(\rho_{\mathrm{out}}\). Here
\(S_P=S_{PA}S_{PB}\) and \(S_C=S_{CA}S_{CB}\).}

    \label{fig:2}
\end{figure}

\subsection{Calibrated and fixed correction rule}
\label{subsec:calibrated_fixed_rule}

We choose the operating point:
\begin{equation}
\begin{aligned}
    \alpha_A=\alpha_B&=\frac12,
    &\lambda=\nu&=\frac{\pi}{4},\\
    \vartheta_A=\vartheta_B&=0\pmod{2\pi}.
\end{aligned}
\label{eq:hybrid_calibration}
\end{equation}
These operating points are chosen based on the results of SHDED simulation (see section 5.1 and 6.1). Thus, the targets are prepared in
$|\varphi_T\rangle=|+\rangle_{\rho_{T_A}}|+\rangle_{\rho_{T_B}}$,
and the relative path factors satisfy $\eta_0=\eta_1=1$. Alice and Bob accept precisely those measurement records
whose path and order parities agree:
\begin{equation}
    \mathcal{A}
    =\{\boldsymbol{s}:S_P=S_C\}.
\label{eq:hybrid_acceptance}
\end{equation}
This includes the two parity classes $(+1,+1)$ and
$(-1,-1)$, comprising eight raw measurement records.
All other records are rejected.

For an accepted record, define:
\begin{equation}
    b_P=\frac{1-S_P}{2},
    \qquad
    W=\frac{I-i(X+Y+Z)}{2}.
\label{eq:hybrid_fixed_clifford}
\end{equation}
The local correction is:
\begin{equation}
    U_{\boldsymbol{s}}
    =W^{*}\otimes
      \bigl(WZ^{\,b_P}\bigr),
\label{eq:hybrid_record_correction}
\end{equation}
where $*$ denotes entry wise complex conjugation in the
computational basis,  $W^*$ is applied to Alice's side and $WZ^{\,b_P}$ is applied to Bob's side; this \textit{reduced correction} is sufficient for the accepted parity
classes. 

Using the unnormalized raw record states
$\widetilde{\rho}_{\boldsymbol{s}}$ from Section~2.4,
the accepted output is:
\begin{equation}
    \widetilde{\rho}_{\mathrm{acc}}
    =\sum_{\boldsymbol{s}\in\mathcal{A}}
      U_{\boldsymbol{s}}\,
      \widetilde{\rho}_{\boldsymbol{s}}\,
      U_{\boldsymbol{s}}^{\dagger}.
\label{eq:hybrid_accepted_state}
\end{equation}
Its success probability and normalized state are:
\begin{equation}
\begin{aligned}
P_{\mathrm{succ}}
&= \operatorname{Tr}(\tilde{\rho}_{\mathrm{acc}})
 = \sum_{\boldsymbol{s}\in\mathcal{A}} p_{\boldsymbol{s}},
 \qquad 0 \leq P_{\mathrm{succ}} \leq 1,\\
\rho_{\mathrm{out}}
&= \frac{\tilde{\rho}_{\mathrm{acc}}}{P_{\mathrm{succ}}},
 \qquad \text{if } P_{\mathrm{succ}}>0.
\end{aligned}
\label{eq:hybrid_success_output}
\end{equation}
Distinct measurement records are therefore combined
incoherently, before normalization. Thus callibration refers to the chosen ideal
operating point, whereas fixed means that the
acceptance condition and nominal correction rule are
retained throughout the subsequent error analysis. The ideal correspondence is established in the next subsection.

\subsection{Correspondence theorem}
\label{subsec:correspondence_theorem}

\noindent\textbf{Theorem (calibrated correspondence).}
Let the independently prepared Bell diagonal resources
$\rho_P$ and $\rho_C$ have probabilties
$(a,b,c,d)$ and $(e,f,g,h)$, respectively, in the order
$(\Phi^+,\Phi^-,\Psi^+,\Psi^-)$. In the Hybrid protocol, Alice and Bob locally prepare
their target qubits in the product state
$|+\rangle_{T_A}\otimes|+\rangle_{T_B}$.
Under the ideal calibration, acceptance condition and
fixed corrections of
Section~\ref{subsec:calibrated_fixed_rule}, with the
coherent single Kraus vacuum extensions specified in
Section~2.3, our Hybrid protocol and the ideal DEJMPS \cite{deutsch1996quantum}
produce the same unnormalized accepted state:
\begin{equation}
\begin{aligned}
\widetilde{\rho}_{\mathrm{acc}}
={}&(ae+dh)\Pi_{\Phi^+}
   +(ah+de)\Pi_{\Phi^-}\\
 &+(bf+cg)\Pi_{\Psi^+}
   +(bg+cf)\Pi_{\Psi^-},
\end{aligned}
\label{eq:correspondence_accepted_state}
\end{equation}
where $\Pi_\beta=|\beta\rangle\langle\beta|$. Consequently, both protocols have the same success probability:
\begin{equation}
P_{\mathrm{succ}}
=(a+d)(e+h)+(b+c)(f+g).
\label{eq:correspondence_probability}
\end{equation}
For $0 < P_{\mathrm{succ}} \leq 1$, their normalized output state
and fidelity with the chosen target Bell state
$|\Phi^+\rangle$ are \cite{jozsa1994fidelity,nielsen2000quantum}:
\begin{equation}
\begin{aligned}
\rho_{\mathrm{out}}
&=\frac{\widetilde{\rho}_{\mathrm{acc}}}
        {P_{\mathrm{succ}}},\\
F_{\Phi^+}^{\mathrm{out}}
&=\langle\Phi^+|\rho_{\mathrm{out}}|\Phi^+\rangle
 =\frac{ae+dh}{P_{\mathrm{succ}}}.
\end{aligned}
\label{eq:31}
\end{equation}
Here, $|\Phi^+\rangle$ is the fixed target state;
it need not have the largest Bell probability. Appendix~\ref{app:equivalence} proves this correspondence theorem.

\subsection{Consequences and limits}
\label{subsec:consequences_limits}

The correspondence theorem establishes the calibrated Hybrid
protocol as an alternative realization of the DEJMPS
accepted transformation on independent Bell diagonal
inputs. Equality of the unnormalized accepted states
implies equality of both the success probability and,
whenever acceptance is possible, the complete normalized
output state. Consequently, the two protocols have
identical output fidelity and concurrence \cite{wootters1998entanglement} at this
operating point (see Figs. 5 to 10). The theorem therefore provides an
analytic benchmark rather than an ideal performance
advantage over DEJMPS. This agreement does not guarantee a fidelity improvement at every step: even for two identical Bell diagonal inputs, the accepted output can have lower fidelity with $|\Phi^+\rangle$ than either input.

The correspondence also extends to recursive ideal
purification when each \textit{layer} uses two independent
copies of the preceding accepted state. Since the
calibrated output remains Bell diagonal, equality
persists by induction. Thus, the protocols also have equal yield (see Eq.~\eqref{eq:protocol_dependent_yield}) \cite{fujii2009entanglement,kim2025purification} under this
resource model. The accounting for yeild includes shared input pairs but excludes
local target preparation overhead, control device overhead,
storage time and implementation losses; equality of
raw pair consumption does not establish equality of
these additional costs.

In short, the correspondence theorem is restricted to the specified ideal
calibration, coherent vacuum extensions, independent
Bell diagonal inputs, and fixed acceptance and correction
rules. It does not establish equivalence under imperfect
operations. Section 4 therefore examines a separate model of systematic
coherent gate angle errors and local path and
order control phase errors. 

\section{Systematic coherent gate angle and control phase errors}
\label{sec:coherent_error_model}
We retain the nominal calibration and the fixed
acceptance and correction rules, but allow the
implemented gates and control phases to depart
coherently from their ideal values. Error parameters
remain fixed across repeated uses and purification
\textit{layers} within each run; they are varied between runs. The CNOTs are applied on every attempt with the coherent error specified in Table~2. We do not assign a separate probability of hardware failure to a CNOT, router or switch. Thus, $P_{\mathrm{succ}}$ is the probability that the measurement
outcomes satisfy the distillation acceptance rule, not the
probability that the hardware completes the operation.

We treat coherent routing and order selection as ideal operations. For Hybrid, these include the routers that separate and recombine the paths and the switches that select the order of the gates within each path. These are joint control - target operations, even though the gates in each occupied arm act on a single target qubit. For ZHK, the coherent selection of the two DEJMPS orders and the routing of the surviving qubit to a common output register are also ideal. We assign no separate loss, gate error, or hardware
cost to these routing operations. Errors are included only in the gates listed in Table~2, including the local CNOTs in DEJMPS and ZHK and the Hybrid correction gates when applied, and in the control phases specified in Sec.~4.2. We take the shared input states as specified, with no additional preparation error, and assume ideal preparation of the local targets, ideal measurements in the prescribed bases, and error free classical processing of the measurement outcomes.

\subsection{Gate angle errors}
\label{sec:gate_angle_offsets}

Table~\ref{tab:coherent_gate_errors} specifies the
implemented gates in our \textit{Systematic Coherent
Gate Angle and Control Phase} (SCGA-CP) error model.
Following the coherent error description of
Hashim \textit{et al.}~\cite{hashim2025practical},
we model an imperfect single qubit gate as an ideal
gate $G$ followed by an unintended rotation of angle
$\delta_g$ about a specified axis $\widehat{\mathbf n}_G$. The implemented gate is:
\begin{equation}
\widetilde G
=R_{\widehat{\mathbf n}_G}(\delta_g)G,
\label{eq:systematic_gate_offset}
\end{equation}
where $R_{\widehat{\mathbf n}}(\theta)
=\exp[-i\theta\widehat{\mathbf n}\cdot
\boldsymbol{\sigma}/2]$ and $\boldsymbol{\sigma}=(X,Y,Z)$. For a nominal rotation about the same axis, Eq.~\eqref{eq:systematic_gate_offset} adds
$\delta_g$ to its signed angle. In our common offset scenario, we set $\delta_g=\delta$ at all enabled gate locations
and zero elsewhere, keeping these offsets fixed
throughout the cascade. Consequently,
$R_x(-\pi/2)$ becomes $R_x(-\pi/2+\delta)$. Stars * in Table~\ref{tab:coherent_gate_errors}
identify nominal complex conjugate gates.

The CNOT entry uses the coherent error model
$\widetilde {CNOT}(\delta_g)=e^{-i\delta_g CNOT/2}CNOT$,
where $CNOT$ is the ideal CNOT \cite{zhang2022hidden}. In addition to an
$X$ axis target rotation $R_x(\delta_g)$ in the
control-$1$ branch, this model introduces the
phase $e^{-i\delta_g/2}$ in the control-$0$ branch (see Table 2). This branch dependent phase is retained and
cannot be discarded as a common global phase. Within each quantum switch, both order histories
reuse the same faulty physical gate matrices.
Conditional correction errors are included only
when the corresponding correction is executed.
Please see Appendix~\ref{app:coherent_error_derivation} for more details.

\subsection{Path and order control phase offsets}
\label{sec:control_phase_offsets}

Relative phases determine the interference between
coherently controlled paths
\cite{oi2003interference}. Phase instability has been
reported in experimental superpositions of quantum
channels \cite{pang2023experimental} and optical
quantum switches
\cite{procopio2015experimental,rubino2017experimental}.
Motivated by this sensitivity, we consider a restricted
model of fixed local control phase offsets, in addition
to the gate errors in
Table~\ref{tab:coherent_gate_errors}:
\begin{equation}
E_Q(\epsilon_Q)=R_z^{(Q)}(\epsilon_Q).
\label{eq:local_control_phase_offsets}
\end{equation}
For the hybrid protocol,
$Q\in\{P_A,P_B,C_A,C_B\}$, ZHK has only
$Q\in\{C_A,C_B\}$ and none for DEJMPS. Each offset is applied once per
local control, immediately before its ideal
$X$ basis measurement. The hybrid order control
is shared by the two alternative paths at each
node and therefore receives only one offset.

For the path control and order control Bell states, $B_{xz}$ and
$B_{yw}$, respectively, the resulting relative
phases are:
\begin{equation}
\begin{aligned}
\phi_x
&=\epsilon_{P_A}+(-1)^x\epsilon_{P_B},\\
\psi_y
&=\epsilon_{C_A}+(-1)^y\epsilon_{C_B}.
\end{aligned}
\label{eq:distributed_control_phases}
\end{equation}
Equal local offsets $\epsilon$ consequently
produce relative phase $2\epsilon$ between the computational basis components of either
$\Phi^\pm$ state, and zero for either $\Psi^\pm$ state.
This cancellation does not remove target gate
errors. For details of derivation, see Appendix D.

\begin{table*}[t]
\centering
\small
\renewcommand{\arraystretch}{1.4}
\caption{Implemented gates in SCGA-CP error model. Each $\delta_g$ is
the offset assigned to that gate location.}
\label{tab:coherent_gate_errors}
\begin{tabular}{lll}
\toprule
Protocol & Ideal gate & Implemented faulty gate\\
\midrule
Hybrid
& $X$
& $\widetilde X=R_x(\delta_g)X$\\

Hybrid
& $Z$
& $\widetilde Z=R_z(\delta_g)Z$\\

Hybrid
& $R_y(2\lambda)$
& $R_y(2\lambda+\delta_g)$\\

Hybrid
& $R_y(2\nu)$
& $R_y(2\nu+\delta_g)$\\

Hybrid
& $W$
& $\widetilde W
   =R_{\widehat{\mathbf n}_{W}}(2\pi/3+\delta_g)$\\

Hybrid
& $W^*$
& $\widetilde{W^*}
   =R_{\widehat{\mathbf n}_{W^*}}(2\pi/3+\delta_g)$\\

DEJMPS and ZHK
& $R_x(\pi/2)$
& $R_x(\pi/2+\delta_g)$\\

DEJMPS and ZHK
& $R_x(-\pi/2)$
& $R_x(-\pi/2+\delta_g)$\\

DEJMPS and ZHK
& $\mathrm{CNOT}$
& $\begin{aligned}
   \widetilde {CNOT}(\delta_g)
   ={}&e^{-i\delta_g/2}P_0\otimes I\\
      &+P_1\otimes R_x(\delta_g)X
   \end{aligned}$\\

\end{tabular}
\end{table*}

\section{Simulation details}
\label{subsec:numerical_comparison}

The simulations are divided into two complementary
studies: single Hybrid device entanglement distillation
(SHDED) and cascaded entanglement distillation protocols (CEDP). SHDED examines a single application of the Hybrid protocol, while CEDP examines repeated
distillation and compares Hybrid with DEJMPS and ZHK.
The two studies use different initial states and
parameter settings and are conducted independently.

All simulations were implemented in Python 3.12.13
using Jupyter notebooks. We used NumPy for the
density matrix calculations and numerical linear
algebra, Matplotlib for generating the figures,
and pandas for preparing the numerical tables.
For each set of input parameters, we explicitly
evaluate the contributions of the relevant measurement
records and calculate their probabilities from the
traces of the corresponding unnormalized density
matrices. Although measurement outcomes and protocol
acceptance are probabilistic, the numerical calculations
are deterministic. No measurement shots are used. Each plotted data point is calculated directly, without averaging over repeated simulation runs.

\subsection{SHDED simulation}
\label{subsec:shd_sim}
The SHDED simulation models use of the Hybrid protocol in Fig.~\ref{fig:1}, including the local operations and measurements at both Alice's and Bob's nodes. For each measurement record $\boldsymbol{r}$, we use
the Hybrid measurement operator defined later in
Eq.~\eqref{eq-Hybrid_cascade_1}, with the output
correction $\widetilde{U}_{\boldsymbol{r}}$ replaced
by the identity operator on the two target qubits. The local maps are evaluated using the target preparations, gate angles and vacuum phases specified for each scan. The resulting target pair is not fed into another distillation round.

For both SHDED scans, we use two independently
prepared Werner type control pairs with Bell
probabilities:
\[
\left(0.8,\frac{1}{15},\frac{1}{15},\frac{1}{15}\right)
\]
in the order $(\Phi^+,\Phi^-,\Psi^+,\Psi^-)$.
The initial fidelity of $0.8$ is chosen for
illustrative purposes and is kept fixed to study
the effects of varying the protocol parameters
on the conditional output entanglement. The study examines how the local target preparation, gate rotation
angles and, in a separate one, relative vacuum phases affect
the concurrence \cite{wootters1998entanglement} of the conditional output states. The SCGA-CP error model is absent in this study.

The purpose is to understand the operating conditions and calibration sensitivity of our Hybrid protocol before assessing repeated purification. The measurement classes are examined separately to show their different behaviour. Rejected classes are included for comparison and are not counted as successful outputs. In Fig.~3, we vary the common rotation angle $\lambda=\nu$
from $0$ to $\pi/2$ in steps of $\pi/180$ radians. At each
angle, we use 100 equally spaced values of the target state parameter $\alpha_A=\alpha_B$, from $0.001$ to $1$, including
both endpoints. In Fig.~\ref{fig:results_vacuum_equal}, we vary Alice's relative vacuum phase $\vartheta_A$ from $0$ to $\pi$
in steps of $\pi/180$ radians. We keep Bob's phase fixed at
$\vartheta_B=0$ in panel~(a) and set $\vartheta_B=\vartheta_A$ in panel~(b).

\subsection{CEDP simulation}
\label{subsec:cascaded_sim}

The CEDP study examines repeated purification using three different protocols ($q$), Hybrid ($q=H$, given in Fig. 2, i.e. with \textit{reduced local corrections}), DEJMPS ($q=D$) and ZHK ($q=Z$). That is, this study tests how systematic gate angle and control phase errors affect distillation over successive \textit{layers}, and to determine whether each protocol reaches a specified fidelity target and how many raw entangled pairs are required. Fidelity, concurrence, success probability and cumulative yield are therefore considered together.

A \textit{layer} means one level
of protocol applications using independently obtained accepted outputs from the preceding \textit{layer}. The first \textit{layer} uses the initial raw entangled pairs. The accepted output of one layer can contain coherences between Bell states and become an input to the next layer. Phases that were irrelevant for separate Bell inputs can then be relative phases between their contributions to the same measurement record. We therefore use Eq.~\eqref{eq:noisy_recursive_operation} with the full input density matrix and the record operators specified in subsection Sec.~\ref{sec:cedp-record-operators}. Only a phase common to the entire operator for a given record can always be omitted.

The relative vacuum phases are kept at their calibrated values. For each cascade, we use the same signed offset $\delta$ at every
enabled gate ($\delta_g=\delta$) and control ($\epsilon_Q=\delta$). We vary $\delta$ between runs but keep
it fixed across all layers of a given run. All protocols retain their nominal acceptance rules
and output corrections fixed throughout. For each protocol $q$, let $n_q$ denote the number of
shared input pairs consumed per attempt:
\begin{equation}
n_{\mathrm H}=n_{\mathrm D}=2,
\qquad n_{\mathrm Z}=4.
\label{eq:protocol-input-count}
\end{equation}
In the Hybrid protocol, at every attempt, Alice and Bob
locally prepare fresh target qubits in the product state. Since this preparation requires no additional shared entanglement, it is excluded from the raw pair cost.

For each protocol, let $\boldsymbol r$ denote the complete
measurement record and let $\widetilde K_{q,\boldsymbol r}$ denote the corresponding implemented measurement operator,
including the prescribed output correction where applicable. The unnormalized \textit{layer}-$\ell$ accepted state is:
\begin{equation}
\widetilde{\rho}_{q,\ell}
=
\sum_{\boldsymbol{r}\in\mathcal A_q}
\widetilde K_{q,\boldsymbol{r}}
\rho_{q,\ell-1}^{\otimes n_q}
\widetilde K_{q,\boldsymbol{r}}^{\dagger},
\label{eq:noisy_recursive_operation}
\end{equation}
where $\mathcal A_q$ is the fixed acceptance set as described earlier. Its trace gives the \textit{per device} success probability,
and normalization gives the state passed to the
next \textit{layer} \cite{jozsa1994fidelity,nielsen2000quantum}:
\begin{equation}
\begin{aligned}
P_{q,\ell}
&= \operatorname{Tr}(\tilde{\rho}_{q,\ell}),
 \qquad 0 \leq P_{q,\ell} \leq 1,\\
\rho_{q,\ell}
&= \frac{\tilde{\rho}_{q,\ell}}{P_{q,\ell}},
 \qquad \text{if } P_{q,\ell}>0.
\end{aligned}
\label{eqn_success_prob}
\end{equation}
If $P_{q,\ell}>0$, the full density matrix $\rho_{q,\ell}$ is
passed to the next layer. If $P_{q,\ell}=0$, no pair is produced:
the cascade stops, and its yield is zero at this and all subsequent layers. Following the yield definition of Fujii and Yamamoto~\cite{fujii2009entanglement}, we calculate the cumulative yield of protocol~$q$ by multiplying the individual layer yields. After $L$ layers, the cumulative yield is:
\begin{equation}
Y_{q,L}
=\prod_{\ell=1}^{L}\frac{P_{q,\ell}}{n_q}.
\label{eq:protocol_dependent_yield}
\end{equation}\\
This yield assumes that successful intermediate pairs are
stored in ideal memories, without decoherence or expiry,
until they are needed. Each attempt consumes all $n_q$ input
pairs, whether it succeeds or fails. After a failure, the
consumed inputs are replaced and the attempt is repeated;
accepted pairs stored for other branches are not discarded.
For a given protocol and layer, attempts use independently
prepared inputs and are independent at the same fixed error
offset $\delta$. Accepted records are pooled after applying
the prescribed correction, where applicable.

Let $N_{q,\ell}$ be the expected number of raw pairs needed
to obtain one accepted pair at layer $\ell$. A raw pair has
unit cost, $N_{q,0}=1$. Each attempt at layer $\ell$ costs
$n_q N_{q,\ell-1}$ raw pairs on average. For
$P_{q,\ell}>0$, the mean number of attempts until success
is $1/P_{q,\ell}$. Following the resource accounting of Kim
et al.~\cite{kim2025purification}, with the number of
input pairs per attempt generalized from two to $n_q$,
we obtain:\\
\begin{equation}
\begin{aligned}
N_{q,\ell} &= \frac{n_q N_{q,\ell-1}}{P_{q,\ell}}, \\
N_{q,L} &= \prod_{\ell=1}^{L} \frac{n_q}{P_{q,\ell}}
         = \frac{1}{Y_{q,L}}.
\end{aligned}
\label{eq:raw-pair-cost}
\end{equation}\\
provided every layer up to $L$ has nonzero acceptance.
Thus $1/Y_{q,L}$ is the expected raw pair cost per accepted
output. The yield is neither the probability that an entire
preparation tree succeeds without retries nor a rate per
unit time \cite{fujii2009entanglement,kim2025purification}. For the Werner type inputs \cite{bennett1996purification}, let $F_0$ denote the fidelity of each
raw pair with $|\Phi^+\rangle$. In the Bell state order
$(\Phi^+,\Phi^-,\Psi^+,\Psi^-)$, the input probabilities are \cite{bennett1996purification}:
\[
\left(F_0,\frac{1-F_0}{3},\frac{1-F_0}{3},\frac{1-F_0}{3}\right).
\]
Unless stated otherwise, the CEDP simulations use $F_0=0.55$,
giving the probabilities $(0.55,0.15,0.15,0.15)$.

In Figs.~\ref{fig:werner-yield-surface} and~\ref{fig:werner-yield-cuts},
we vary $F_0$, denoted by $F_{\Phi^+}^{\mathrm W}$ on the plots. For Figures.~5 to 10, we vary the common error offset $\delta$ from $0$ to $\pi/10$ in steps of $\pi/300$ radians. This gives
31 offsets, including both endpoints. At each offset, we run the cascade for 20 layers. We also evaluate $8.6^\circ$
separately, since it is not on this grid. For Table~3, we use the offsets listed in the table and run up to 23 layers. We report the first layer at which the unrounded fidelity satisfies $F_{\Phi^+}\geq 0.95$. If no layer meets the target, we report NR. Unless stated otherwise, we take $|\Phi^+\rangle$ as
the target Bell state. Following the fidelity definition
used by Rozpedek et al.\cite{rozpkedek2018optimizing},
we evaluate the fidelity of the normalized output state as:
\begin{equation}
F_{\Phi^+}^{(q,\ell)}
=\langle\Phi^+|\rho_{q,\ell}|\Phi^+\rangle.
\label{eq:cascade-fidelity}
\end{equation}\\
We also evaluate the overlaps with the other
three Bell states. Whenever the $\Phi^+$ overlap
is smaller than the largest of these overlaps,
we explicitly identify the corresponding
parameter settings and \textit{layers}. This comparison
is diagnostic only: it does not change the
target state, introduce additional postselection,
or relabel the output.

We calculate the concurrence $\mathcal{C}(\rho)$ from the full
normalized two qubit output state $\rho$, using Wootters'
formula~\cite{wootters1998entanglement}. Each shared pair is written in the computational basis
$(|00\rangle,|01\rangle,|10\rangle,|11\rangle)$, with Alice's qubit first. For multiple pairs, we keep the two qubits of each pair together: the Hybrid inputs are ordered as path then order, the DEJMPS inputs as pair~1 then pair~2, and the ZHK inputs as $\chi_0,\chi_1,\chi_2,\chi_3$. Let $s_1\geq s_2\geq s_3\geq s_4$ be the singular values of
$\sqrt{\rho}\,(Y\otimes Y)(\sqrt{\rho})^*$, where $Y$ is the Pauli  matrix and  denotes complex conjugation in the computational basis. We evaluate \cite{wootters1998entanglement}:
\begin{equation}
\mathcal{C}(\rho)=\max\{0,s_1-s_2-s_3-s_4\}.
\label{concurrence-eqn}
\end{equation}
This calculation retains the Bell basis coherences. Before evaluating $\sqrt{\rho}$, we check Hermiticity and unit trace with an absolute tolerance of $10^{-10}$. We then symmetrize $\rho$, reject eigenvalues below $-10^{-10}$, and set any remaining negative eigenvalues to zero. No additional cutoff is applied to positive concurrence values \cite{wootters1998entanglement}.

For Figs.~5--10, we use 31 common offsets
$\delta_k=k\pi/300$, $k=0,\ldots,30$, covering $0^\circ$
to $18^\circ$ in steps of $0.6^\circ$. The cascade runs for
20 layers. A fidelity target is reached at the first layer
whose unrounded value satisfies $F_{\Phi^+}\geq F_{\rm tar}$;
no interpolation is used. For Table~3, we evaluate the listed
offsets directly and report NR if the target is not reached
within 23 layers.

\subsection{Measurement operators for individual records}
\label{sec:cedp-record-operators}
\noindent\textbf{(a) Hybrid operator}\par\nobreak
\noindent

The two shared input pairs supply the path and order controls,
and each node $j$ prepares a fresh target
$|\phi_{T_j}\rangle=|+\rangle$. Let $\boldsymbol r_j=(s_{P_j},s_{C_j})$ denote the two local
outcomes in the complete record $\boldsymbol r$. For path ($p$) and order ($c$) control bits, the local map is:
\begin{equation}
\begin{aligned}
A_{j,\boldsymbol r_j}|p,c\rangle
={}& e^{ip\vartheta_j}
 \bigl({}_X\langle s_{P_j}|R_z(\epsilon_{P_j})|p\rangle\bigr)\\
&{}\times
 \bigl({}_X\langle s_{C_j}|R_z(\epsilon_{C_j})|c\rangle\bigr)
 \widetilde H^{(j)}_{pc}|\phi_{T_j}\rangle .
\end{aligned}
\label{eq-Hybrid_cascade_local}
\end{equation}
Here $\widetilde H^{(j)}_{pc}$ acts on the target, while the two overlaps give
the amplitudes for the recorded control outcomes. The vacuum factor $e^{ip\vartheta_j}$ is unity at the calibration used
in the cascade. Combining the local maps and applying the
prescribed correction $\widetilde U_{\boldsymbol r}$ gives:
\begin{equation}
\begin{aligned}
&\widetilde K_{\mathrm H,\boldsymbol r}
 \bigl(|p_A,p_B\rangle_P\otimes|c_A,c_B\rangle_C\bigr)\\
&\quad =
 \widetilde U_{\boldsymbol r}
 \Bigl[
 \bigl(A_{A,\boldsymbol r_A}|p_A,c_A\rangle\bigr)
 \otimes
 \bigl(A_{B,\boldsymbol r_B}|p_B,c_B\rangle\bigr)
 \Bigr].
\end{aligned}
\label{eq-Hybrid_cascade_1}
\end{equation}
The two targets are the output qubits; their fixed
preparations are already included in the local maps.
Appendix~A.4 gives the derivation.

\medskip
\noindent\textbf{(b) DEJMPS operator}\par\nobreak
\noindent

In the DEJMPS protocol~\cite{deutsch1996quantum}, Alice and Bob
measure their qubits from the second pair and retain the first
pair if their outcomes agree. At node $j$, let
$r\in\{0,1\}$ denote the outcome on qubit $j2$. The corresponding
local map is
$L^{(j)}_r=(I_{j1}\otimes{}_{j2}\langle r|)
\widetilde{\mathrm{CNOT}}_{j1\to j2}
[R_x(\theta_{j1})\otimes R_x(\theta_{j2})]$.\\Writing $r_\theta(a,b)=\langle a|R_x(\theta)|b\rangle$ for a
rotation matrix element, the gate error model in Table~2 gives:
\begin{equation}
\begin{aligned}
L^{(j)}_r|s,t\rangle_{j1j2}
={}& e^{-i\delta_g/2}\,
 r_{\theta_{j1}}(0,s)\,r_{\theta_{j2}}(r,t)\,|0\rangle_{j1}\\
&+ r_{\theta_{j1}}(1,s)\,
 r_{\theta_{j2}+\delta_g}(r\oplus1,t)\,|1\rangle_{j1}.
\end{aligned}
\label{eq-DEJMPS_cascade_local}
\end{equation}
The angles $\theta_{j1}$ and $\theta_{j2}$ already include
the local rotation offsets. The CNOT offset $\delta_g$ gives
the phase $e^{-i\delta_g/2}$ in the $|0\rangle_{j1}$ branch
and the additional angle shift in the $|1\rangle_{j1}$ branch.

For Alice, the local outcome is $r=m$; for Bob, it is $r=n$.
Together they form the measurement record $\boldsymbol r=(m,n)$.
The joint operator acts on the two input pairs as:
\begin{equation}
\begin{aligned}
&\widetilde K_{\mathrm D,\boldsymbol r}
 \bigl(|a,b\rangle_{A_1B_1}\otimes|c,d\rangle_{A_2B_2}\bigr)\\
&\quad =
 \bigl(L^{(A)}_m|a,c\rangle_{A_1A_2}\bigr)
 \otimes
 \bigl(L^{(B)}_n|b,d\rangle_{B_1B_2}\bigr).
\end{aligned}
\label{eq-DEJMPS_cascade_1}
\end{equation}
Appendix~B.3 derives the local map and shows how the
unnormalized outputs for the accepted records $(0,0)$ and
$(1,1)$ are added to obtain the accepted density matrix. \\

\noindent\textbf{(c) ZHK operator}

In the protocol of Zuo \textit{et al.}~\cite{zuo2023coherent},
the shared pair $\chi_0$ controls the order of two DEJMPS
steps, $D_1$ and $D_2$. Each DEJMPS step couples the \emph{carrier} pair to the \emph{resource} pair assigned to that step, then measures
the carrier qubits and retains the resource qubits as its output. The initial carrier is $\chi_3$;
$D_1$ uses resource pair $\chi_2$, and $D_2$ uses resource
pair $\chi_1$. An accepted record has the form
$\boldsymbol r=(m,m,n,n,h,h)$: the parties agree on the
outcome $m$ of $D_1$, the outcome $n$ of $D_2$, and the
order control readout $h$ ($0$ for $+$ and $1$ for $-$).
The labels $m$ and $n$ stay attached to their respective
steps when the order is reversed.

Write $L^{(j,k)}_r$ for the local DEJMPS map in
Eq.~\eqref{eq-DEJMPS_cascade_local} applied in step $D_k$,
with inputs ordered as (resource, carrier). For the local
data ket $|\boldsymbol s_j\rangle=|s_{1j},s_{2j},s_{3j}\rangle$,
the control bit $s_{0j}$ selects the history:
\begin{equation}
\begin{aligned}
H^{(j)}_{0;mn}|\boldsymbol s_j\rangle
 &= L^{(j,2)}_n\!
    \left(|s_{1j}\rangle\otimes
          L^{(j,1)}_m|s_{2j},s_{3j}\rangle\right),\\
H^{(j)}_{1;mn}|\boldsymbol s_j\rangle
 &= L^{(j,1)}_m\!
    \left(|s_{2j}\rangle\otimes
          L^{(j,2)}_n|s_{1j},s_{3j}\rangle\right).
\end{aligned}
\label{eq-ZHK_cascade_local}
\end{equation}
In each line, the inner map supplies the carrier for the
outer map. Both histories are routed to the same local
output register (Fig.~AE.1). With $E_{\mathrm Z}
=R_z(\epsilon_{C_A})\otimes R_z(\epsilon_{C_B})$ acting
on the order control pair, the record operator acts on a
pair ordered basis input as:
\begin{equation}
\begin{aligned}
&\widetilde K_{\mathrm{Z},\boldsymbol r}
 \left(|s_{0A},s_{0B}\rangle
 \otimes\bigotimes_{i=1}^{3}|s_{iA},s_{iB}\rangle\right)\\
&\quad =
 \bigl({}_X\langle h,h|E_{\mathrm Z}|s_{0A},s_{0B}\rangle\bigr)\\
&\qquad {}\times
 \Bigl[
 \bigl(H^{(A)}_{s_{0A};mn}|\boldsymbol s_A\rangle\bigr)
 \otimes
 \bigl(H^{(B)}_{s_{0B};mn}|\boldsymbol s_B\rangle\bigr)
 \Bigr].
\end{aligned}
\label{eq-ZHK_cascade_1}
\end{equation}
The full derivation and details available in Appendix E.

\section{Results and discussion}

We first examine the conditional outputs of SHDED simulations and then compare the CEDP simulations under the SCGA-CP error model. Angles specified as multiples of $\pi$ are evaluated directly, and angles specified in degrees are converted to radians before the calculation. Decimal radian values shown on figure axes or in panel labels are rounded for display only.

\subsection{Target states and local rotation parameters}
\label{sec:results_local_parameters}

\begin{figure}
    \centering
    \includegraphics[width=1\linewidth]{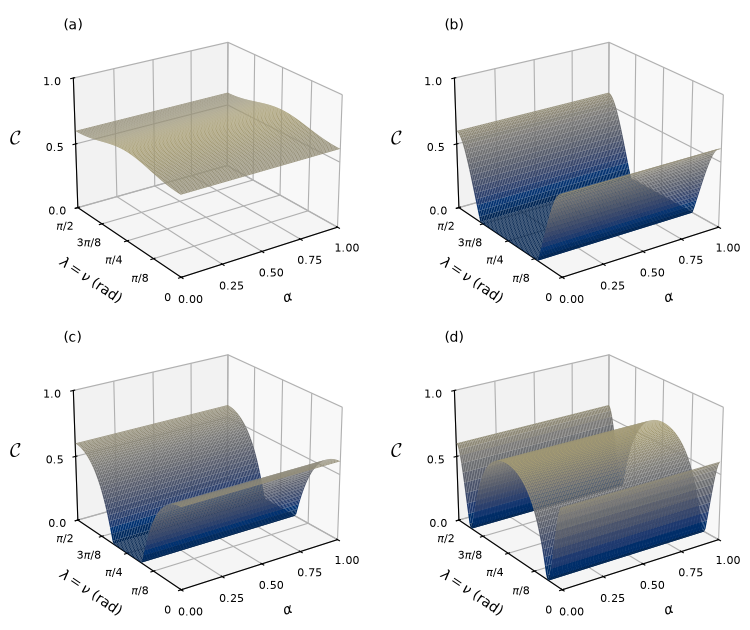}
      \caption{Conditional concurrence of the hybrid output for
    (a) $(S_P,S_C)=(+,+)$, (b) $(+,-)$,
    (c) $(-,+)$, and (d) $(-,-)$.
    Here $ \alpha_A=\alpha_B=\alpha$ and $\lambda=\nu$.
Panels (a) and (d) are accepted, while (b) and
    (c) are rejected. }
    \label{fig:results_local_concurrence}
\end{figure}

Figure~\ref{fig:results_local_concurrence} shows the concurrence of each normalized parity class output when the local targets are prepared identically, i.e. $ \alpha_A=\alpha_B=\alpha$, and $\lambda=\nu$ for rotation gates.
Vacuum phases and additional gate and control phase errors are zero. Only the $(+,+)$ and $(-,-)$ classes satisfy the fixed acceptance rule $S_P=S_C$.

The $(+,+)$ class remains entangled throughout the plotted range, with concurrence increasing from $0.6$ at the angle endpoints to approximately $0.6763$ at $\lambda=\nu=\pi/4$. The $(-,-)$ class reaches the same central maximum but passes through narrow regions of zero concurrence. The unequal parity classes become separable over broader central intervals. They are shown to explain the dependence on the measurement outcome and are not counted as successful outputs.

Figure~3 also shows that changing the target state parameter $\alpha$ does not change the concurrence of a given parity class at a fixed rotation angle. Appendix~A.3.1 shows analytically why; for the real target states and ideal gates used here, changing the target preparation only rotates the two output qubits locally. These rotations preserve the class probability and concurrence, but can change the fidelity with the fixed target. This result does not extend the calibrated DEJMPS correspondence to arbitrary target preparations.

\subsection{Sensitivity to relative vacuum phases}
\label{sec:results_vacuum_phases}

\begin{figure}
    \centering
    \includegraphics[width=1\linewidth]{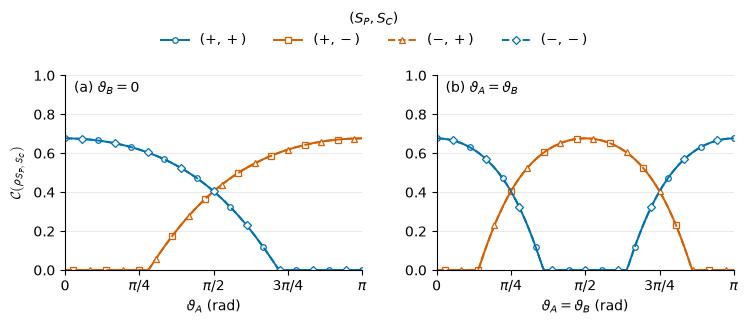}
    \caption{Conditional concurrence of the
Hybrid output as the relative vacuum phase $\vartheta_A$ varies from
$0$ to $\pi$ radians. In (a), $\vartheta_B=0$; in (b), the two phases
vary together, $\vartheta_A=\vartheta_B$. For the inputs shown, the
$(+,+)$ and $(-,-)$ curves overlap (blue circles and diamonds,
respectively), as do the $(+,-)$ and $(-,+)$ curves (orange squares
and triangles, respectively). Each curve is calculated from its own
normalized parity class state.}
    \label{fig:results_vacuum_equal}
\end{figure}

Figure~\ref{fig:results_vacuum_equal} shows how the relative vacuum
phases affect the conditional concurrence of the Hybrid output.
In panel~(a), $\vartheta_A$ varies from $0$ to $\pi$ while
$\vartheta_B=0$. In panel~(b), both phases vary together over the
same range, with $\vartheta_A=\vartheta_B$. Both target qubits are
prepared in $|+\rangle$, the target gates are ideal, and
$\lambda=\nu=\pi/4$. Each curve shows the concurrence of a separately normalized parity class state $\rho_{S_P,S_C}$. For these inputs, the two blue curves, $(+,+)$ and $(-,-)$, coincide, as do the two orange curves, $(+,-)$ and $(-,+)$. The markers distinguish the individual classes. The curves overlap because their concurrences agree, not
because their density matrices have been pooled.

In Fig.~\ref{fig:results_vacuum_equal}(a), the concurrence of the
equal parity classes decreases from $\mathcal{C}\simeq0.6763$ at
$\vartheta_A=0$ to numerical zero at the first sampled phase of
$130^\circ$, and remains zero up to $\vartheta_A=\pi$. The
unequal parity classes are initially separable but become entangled as $\vartheta_A$ increases, reaching $\mathcal{C}\simeq0.6763$ at $\vartheta_A=\pi$. At $\vartheta_A=\pi/2$, all four classes have the same concurrence, $\mathcal{C}\simeq0.4044$. Thus, changing Alice's relative vacuum phase alone can make both accepted classes separable even when the target gates are ideal.

The behaviour in Fig.~\ref{fig:results_vacuum_equal}(b) follows from the relative vacuum phase factor $\eta_x$ derived in Appendix~A. When $\vartheta_B=\vartheta_A$, this factor is
$e^{2i\vartheta_A}$ for $x=0$ and unity for $x=1$. Thus, varying
both local phases together changes the relative phase between the two path histories for $x=0$, rather than simply adding a global phase to the output. The concurrence of the equal parity classes falls to zero over an interval around $\vartheta_A=\pi/2$ and returns to
$\mathcal{C}\simeq0.6763$ at $\vartheta_A=\pi$. In contrast, the unequal parity classes reach their maximum concurrence, $\mathcal{C}\simeq0.6763$, at $\vartheta_A=\pi/2$ and return to zero at $\vartheta_A=\pi$. At $\vartheta_A=\pi/4$ and $3\pi/4$, all four classes have the same concurrence, $\mathcal{C}\simeq0.4044$.

This phase dependent behaviour is consistent with the role
of relative phases in coherent channel
interference~\cite{oi2003interference}. The concurrence increases when the phase is varied in a controlled way. The simulation does not include random phase changes or dephasing. Unequal parity classes remain rejected under the fixed rule
$S_P=S_C$, even when they have larger concurrence.
Their improvement therefore does not establish recovery of
the specified accepted output. 

Figure~4 varies the relative vacuum phases with the control
offsets set to zero. In the unitary Hybrid model, a path control
offset $\epsilon_{P_j}$ at node $j$ has the same effect on the
output state as shifting $\vartheta_j$ by $\epsilon_{P_j}$, with all other settings fixed. An order control offset does not, in general, admit the same interpretation (Appendix~\ref{appD:distributed_control_phases}). Thus, Figure~\ref{fig:results_vacuum_equal} shows how changing only the relative vacuum phases affects the concurrence of a single Hybrid device. In the cascade simulations, we keep the vacuum phases fixed
and vary the gate angle and control phase offsets together.

\subsection{Cascaded fidelity and concurrence under systematic coherent errors}
\label{sec:results_cascade_fidelity}
\label{sec:results_concurrence_limits}

We compare the cascaded Hybrid, DEJMPS and ZHK protocols
using the CEDP modelling discussed in Section~5. Every initial shared pair
has Bell probabilities corresponding
to $F_{\Phi^+}=0.55$ and $\mathcal{C}=0.10$. 

\begin{figure}
    \centering
    \includegraphics[width=1\linewidth]{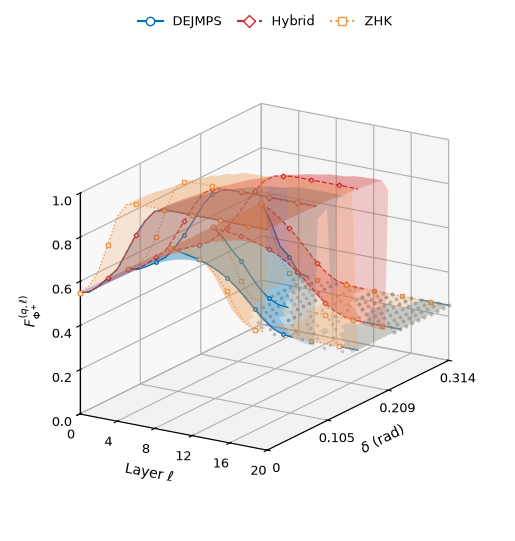}
   \caption{Conditional $\Phi^+$ fidelity over purification
    \textit{layer} $\ell$ and common signed offset $\delta$.
    Hybrid, DEJMPS and ZHK are shown in red, blue, and light
    orange, respectively.
    Grey crosses identify outputs for which $\Phi^+$ is not
    the largest Bell overlap.}
    \label{fig:results_fidelity_surface}
\end{figure}

\begin{figure}
    \centering
    \includegraphics[width=1\linewidth]{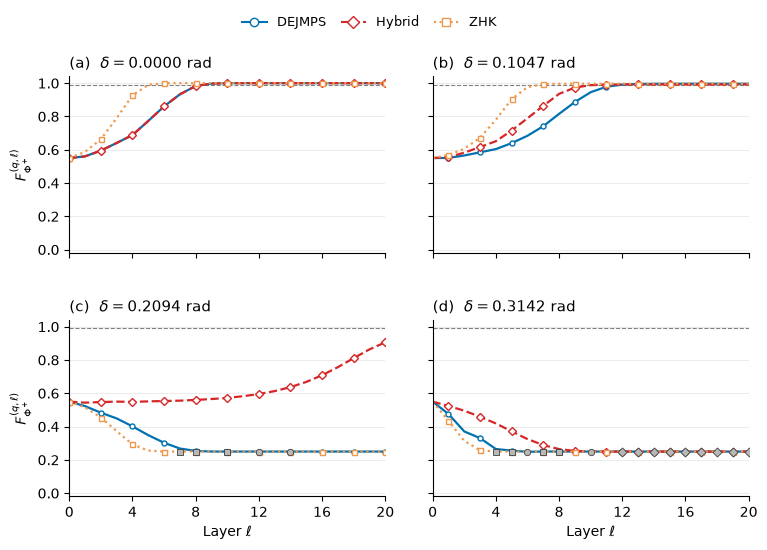}
   \caption{\textit{layer} dependence of the conditional $\Phi^+$
    fidelity at four different values of $\delta$ (rad) (a) $0$, (b) $\pi/30$ ($6^\circ$),
    (c) $\pi/15$ ($12^\circ$), and (d) $\pi/10$ ($18^\circ$).
    The dashed horizontal line marks $F_{\mathrm{tar}}=0.99$.
    Grey filled markers indicate $\Phi^+$ non dominance only}
    \label{fig:results_fidelity_slices}
\end{figure}

\begin{figure}
    \centering
    \includegraphics[width=1\linewidth]{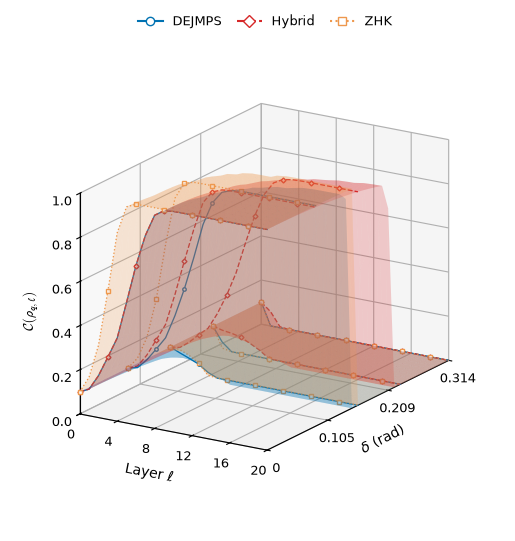}
   \caption{Concurrence $\mathcal{C}(\rho_{q,\ell})$ over the sampled
    \textit{layer} vs offset $\delta$ }
    \label{fig:results_concurrence_surface}
\end{figure}

\begin{figure}
    \centering
    \includegraphics[width=1\linewidth]{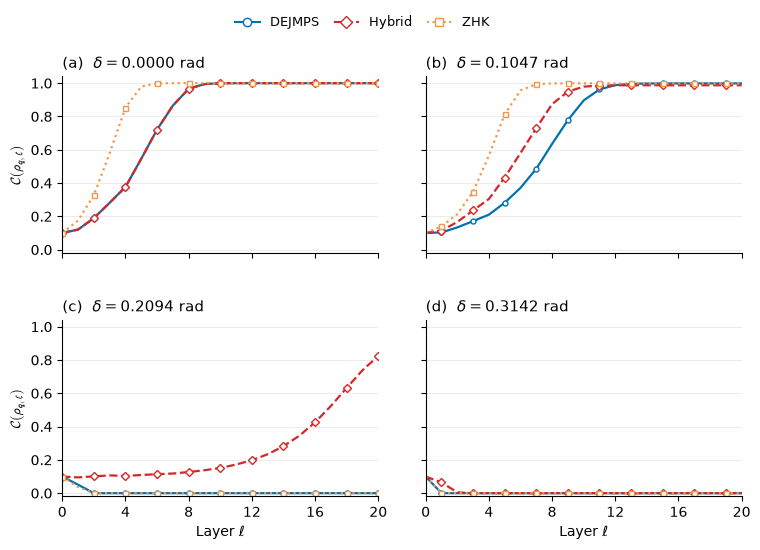}
    \caption{Concurrence versus \textit{layer} at
    (a) $\delta=0$, (b) $\pi/30$, (c) $\pi/15$, and
    (d) $\pi/10$ rad, for the same runs as
    Figure.~\ref{fig:results_fidelity_slices}.
    These are concurrences of the pooled accepted states,
    not averages of the concurrences of separate
    measurement records.}
    \label{fig:results_concurrence_slices}
\end{figure}

Figures~\ref{fig:results_fidelity_surface} and
\ref{fig:results_concurrence_surface} show fidelity and
concurrence over the $\delta$ offsets in $[0,\pi/10]$ and \textit{layers}
$0\leq\ell\leq20$. These separate plots distinguish target state alignment from entanglement. Figures~\ref{fig:results_fidelity_slices}
and \ref{fig:results_concurrence_slices} show four cross sectional cuts ($F_{\Phi^+}$vs $l$ plane) through the same trajectories. A fall in fixed target fidelity therefore need not mean a fall in entanglement. Conversely,
concurrence alone does not identify the Bell target or show whether a different Bell state has a larger overlap.

The grey markers in the fidelity plots identify sampled
outputs for which another Bell state has a larger overlap
than $|\Phi^+\rangle$. The comparison is diagnostic only: it does not
change the accepted state, apply additional corrections,
or introduce further post selection. The plotted fidelity
remains the overlap with $|\Phi^+\rangle$, and the full
normalized accepted state is passed to the next \textit{layer}
without Bell state relabelling. An appropriate ideal local Pauli operation could improve
target alignment at a marked output without changing its
concurrence~\cite{bennett1996mixed,wootters1998entanglement,zuo2023coherent,nielsen2000quantum},
but this additional operation is not applied here since we are dealing with fixed circuits.
The markers may therefore indicate a possible benefit from
corrections, not recovery of lost entanglement.
Some times, more general local rotations may help even when
$|\Phi^+\rangle$ remains the largest Bell overlap \cite{zuo2023coherent}.
Introducing corrections between \textit{layers} would change the
inputs to subsequent devices, so their effect on fidelity,
concurrence, success probability and yield requires a
separate simulation, including any added gate errors.
The present results describe the fixed protocols and do
not establish an adaptive correction advantage.

At $\delta=0$, Hybrid and DEJMPS coincide in both fidelity, and concurrence, as required by the calibrated correspondence.
Both first reach $F_{\Phi^+}\geq0.99$ at \textit{layer}~9, whereas
ZHK first reaches this target at \textit{layer}~6. All three attain
concurrence close to unity within the simulated range.
However, ZHK consumes more input pairs per device, so its
smaller \textit{layer} count does not by itself establish an advantage
in shared pair cost.

At $\delta=\pi/30\simeq0.1047$ rad, Hybrid reaches the
$0.99$ fidelity target at \textit{layer}~11, DEJMPS at \textit{layer}~12,
and ZHK at \textit{layer}~7. At \textit{layer}~20, their fidelities are
approximately $0.9921$, $0.9966$, and $0.9966$ for Hybrid,
DEJMPS, and ZHK, respectively. Their corresponding
concurrences are approximately $0.9872$, $0.9985$, and
$0.9986$. Hybrid therefore reaches the target one \textit{layer}
before DEJMPS, but has slightly lower fidelity and concurrence at
\textit{layer}~20 than both alternatives. Its higher \textit{layer} 20
acceptance probability and higher yield at the first
target reaching \textit{layer}, discussed in
Section~\ref{sec:results_success_yield}, show why output
quality and shared pair cost must be assessed separately.

The clearest Hybrid advantage in fidelity and concurrence
among the displayed cuts occurs at
$\delta=\pi/15\simeq0.2094$ rad.
DEJMPS and ZHK have numerically zero concurrence by
\textit{layer}~2, and their fidelities move towards $0.25$ over the
simulated \textit{layers}. Hybrid improves after a slow initial
stage and reaches approximately $F_{\Phi^+}=0.9062$ and
$\mathcal{C}=0.8240$ at \textit{layer}~20. Its larger target fidelity is
therefore accompanied by greater output entanglement,
not merely better alignment with $|\Phi^+\rangle$.
Nevertheless, none of the protocols reaches the $0.99$
fidelity target within 20 \textit{layers} at this offset. In a separate calculation, we set the common offset to
$\delta=8.6^\circ$ ($0.1501$ rad) and use the same inputs
and circuit settings as in the cascade sweep. The Hybrid output has $\mathcal{C}=0.9706$ at layer~20. By contrast, the concurrence first falls to zero at layer~6 for DEJMPS and at layer~8 for ZHK, and remains numerically zero for both through layer~20.

At $\delta=\pi/10\simeq0.3142$ rad, the fidelities of all
three protocols move towards $0.25$. Concurrence becomes
zero at \textit{layer}~1 for DEJMPS and ZHK, and at
\textit{layer}~3 for Hybrid. Hybrid therefore delays, but does not
avoid, the observed entanglement loss. Thus Hybrid output already has numerically
zero concurrence at layer~3, when its fidelity with $|\Phi^+\rangle$
is still $0.4589$. By layer~20, all four Bell overlaps are close
to $1/4$, but the output retains non zero Bell basis coherences and is therefore not maximally mixed. Entanglement can therefore vanish well before the target fidelity approaches $0.25$, and a value above $0.25$ alone is not sufficient evidence of retained entanglement. 

Fidelity and concurrence are therefore shown together
because they provide complementary information about the
cascaded outputs. The fixed target fidelity makes the
purification progress clear and identifies the \textit{layer} at
which a requirement such as $F_{\Phi^+}\geq0.99$ is met.
Concurrence quantifies the remaining two qubit entanglement,
which cannot generally be inferred from this fidelity
alone~\cite{wootters1998entanglement}. Acceptance probability and yield
are additionally needed to assess shared pair efficiency;
neither fidelity nor concurrence alone determines practical
usefulness, and \textit{layer} count alone does not measure execution
time.

\subsection{Acceptance probability and shared pair cost}
\label{sec:results_success_yield}

\begin{figure}
    \centering
    \includegraphics[width=1\linewidth]{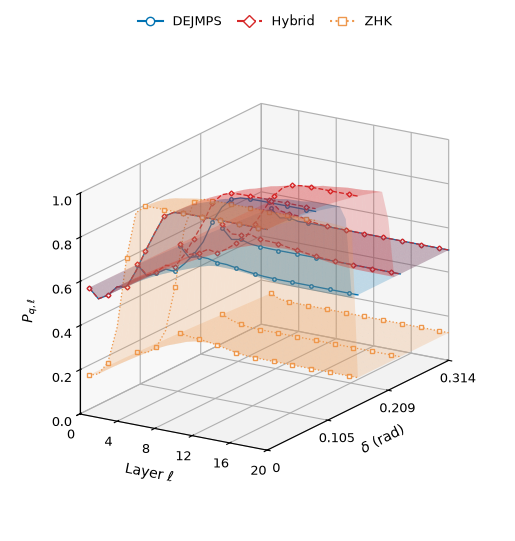}
    \caption{Per device success probability $P_{q,\ell}$ over
    \textit{layer} {\textit{l}} and common offset $\delta$ for the Hybrid, DEJMPS and ZHK, which are shown in red, blue and light
    orange, respectively.
    This probability is conditioned on the availability of
    the device's input pairs and is not cumulative yield.}
    \label{fig:results_success_surface}
\end{figure}

\begin{figure}
    \centering
    \includegraphics[width=1\linewidth]{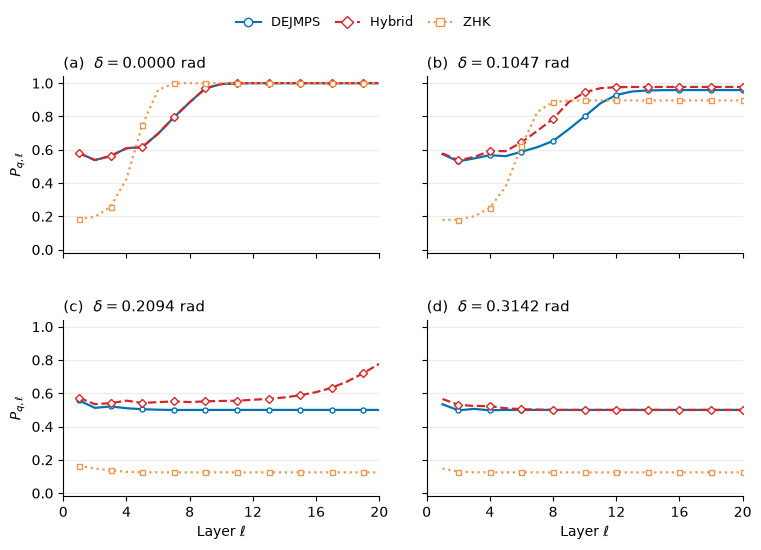}
   \caption{Per device success probability versus \textit{layer} {\textit{l}} at different values of $\delta$ (rad)
    (a) $0$, (b) $\pi/30$, (c) $\pi/15$, and
    (d) $\pi/10$.}
    \label{fig:results_success_slices}
\end{figure}

Figures~\ref{fig:results_success_surface} and
\ref{fig:results_success_slices} show the per device success
probability. At zero error, Hybrid and DEJMPS again coincide,
and all protocols approach unit success as their inputs
become highly purified. At $\delta=\pi/30$, the \textit{layer} 20
probabilities are approximately $0.9773$ for Hybrid,
$0.9585$ for DEJMPS, and $0.8961$ for ZHK.
Here, Hybrid's higher acceptance accompanies a slightly
lower final fidelity, illustrating why neither quantity
alone determines the preferred protocol.

At $\delta=\pi/15$, $P_{q,20}$ of Hybrid reaches $\simeq0.7773$,
while DEJMPS and ZHK approach $0.5$ and $0.125$,
respectively. At the largest offset, Hybrid and DEJMPS approach
$0.5$ while ZHK approach 0.125, although their output have zero concurrence.
A finite acceptance probability therefore does not by itself
indicate successful purification. It records how often the
acceptance condition is met, not whether the accepted state
meets a useful fidelity target. Resource accounting further changes the comparison.

\begin{table*}[t]
    \centering
    \small
    \setlength{\tabcolsep}{4pt}
    \renewcommand{\arraystretch}{1.25}

    \caption{Resource comparison at the first \textit{layer} satisfying
    $F_{\Phi^+}\geq0.95$, with a maximum of 23 \textit{layers}.}
    \label{tab:results_target_095}

    \begin{tabular}{|c|rrr|rrr|rrr|}
        \hline

        $\delta$
        & \multicolumn{3}{c|}{DEJMPS}
        & \multicolumn{3}{c|}{Hybrid}
        & \multicolumn{3}{c|}{ZHK}\\

        \cline{2-10}

        $(^\circ)$
        & $L_{0.95}$
        & $\overline N_{\mathrm{raw}}/10^3$
        & $10^{4}Y$& $L_{0.95}$
        & $\overline N_{\mathrm{raw}}/10^3$
        & $10^{4}Y$& $L_{0.95}$
        & $\overline N_{\mathrm{raw}}/10^3$
        & $10^{4}Y$\\

        \hline

        $0$
        & $8$ & $7.93$ & $\boldsymbol{1.261}$
        & $8$ & $7.93$ & $\boldsymbol{1.261}$
        & $5$ & $343.47$ & $0.029$\\

        $4$
        & $9$ & $27.34$ & $0.366$
        & $8$ & $9.41$ & $\boldsymbol{1.062}$
        & $5$ & $668.35$ & $0.015$\\

        $6$
        & $11$ & $320.77$ & $0.0312$
        & $9$ & $26.40$ & $\boldsymbol{0.379}$
        & $6$ & $10756.7$ & $0.0009$\\

        $8$
        & NR & --- & ---
        & $10$ & $91.35$ & $\boldsymbol{0.109}$
        & $9$ & $6.717\times10^7$ & $1.49\times10^{-7}$\\

        $10$
        & NR & --- & ---
        & $12$ & $1112.88$ & $\boldsymbol{0.00899}$
        & NR & --- & ---\\

        $12$
        & NR & --- & ---
        & $23$ & $6.05\times10^8$
        & $\boldsymbol{1.65\times10^{-8}}$
        & NR & --- & ---\\

        \hline
    \end{tabular}
\vspace{2mm}
\begin{minipage}{\linewidth}
\footnotesize
\raggedright
\textsuperscript{*} NR denotes a target not reached within
the stated horizon; dashes --- indicate that no target reaching
resource value is reported. \textbf{Bold} values identify the
largest yield among protocols reaching the target at each
offset.
\end{minipage}
\end{table*}

Starting from Bell diagonal raw pairs, Table~\ref{tab:results_target_095} compares the expected number of raw pairs consumed and the corresponding yield for each protocol at the first layer that reaches $F_{\Phi^+}\geq 0.95$, with a maximum of 23 layers. The offsets are expressed in degrees in this table. For each protocol, $L_{0.95}$ is the first \textit{layer} meeting the target, and the expected raw pair consumption is $\overline N_{\mathrm{raw}}
=1/Y_{q,L_{0.95}}$.

At zero error, Hybrid and DEJMPS both reach
$F_{\Phi^+}\geq0.95$ at layer~8 and require about
$7.93\times10^3$ raw pairs on average. ZHK reaches the same
target at layer~5 but requires about $3.43\times10^5$ raw
pairs, or $43.3$ times as many as Hybrid. To understand this
ratio, consider the two contributions in
Eq.~\eqref{eq:raw-pair-cost}. If every attempt succeeded,
ZHK would require $4^5=1024$ raw pairs and Hybrid would
require $2^8=256$, giving a ratio of only $4$. The remaining
factor of about $10.8$ comes from retries due to the different
acceptance probabilities across layers.

At $4^\circ$, DEJMPS and ZHK require about $2.9$ and $71$
times as many raw pairs as Hybrid, respectively. At $6^\circ$,
these ratios rise to about $12$ and $407$. In the latter case,
ZHK reaches the target at layer~6 and Hybrid at layer~9.
Their input counts and depths give a factor of $4^6/2^9=8$;
retries account for the remaining factor of about $50.9$.
Thus, ZHK's four input requirement alone does not explain
the observed cost gap. Thus, among the protocols
reaching this target, Hybrid has the highest yield at
these nonzero offsets, despite ZHK using fewer \textit{layers}.

At $8^\circ$, DEJMPS does not reach the target within
23 \textit{layers}. ZHK reaches it at \textit{layer}~9, one \textit{layer} before
Hybrid, but its expected consumption is approximately
$6.72\times10^{10}$ pairs, compared with
$9.13\times10^4$ for Hybrid. The difference is about $5.87$ orders of magnitude in raw pair cost. This result illustrates
why \textit{layer} count alone can give a misleading impression
of resource efficiency.

At $10^\circ$ and $12^\circ$, only Hybrid reaches the
target within the stated horizon, at \textit{layers}~12 and~23,
respectively. However, its expected consumption rises
from approximately $1.11\times10^6$ to
$6.05\times10^{11}$ raw pairs, while the yield falls
from $8.99\times10^{-7}$ to $1.65\times10^{-12}$.
Consequently, retaining the ability to reach the fidelity
target does not imply a practically useful production rate.
The $12^\circ$ result also complements the \textit{layer} 20
fidelity of approximately $0.9062$, i.e. three additional
\textit{layers} raise the fidelity above $0.95$, but with a very
large resource cost. Here, NR means only that the target
was not reached within 23 \textit{layers}.

\begin{figure}
    \centering
    \includegraphics[width=1\linewidth]{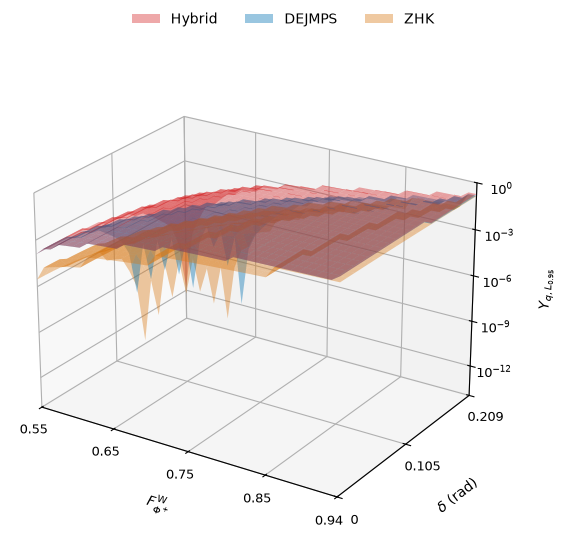}
\caption{Cumulative yield $Y_{q,L_{0.95}}$ at the first layer where
protocol $q$ reaches $F_{\Phi^+}\geq0.95$, as a function of the
starting Werner fidelity $F_{\Phi^+}^{\mathrm W}$ and the common
offset $\delta$. Yield is shown on a logarithmic scale.
}
\label{fig:werner-yield-surface}
\end{figure}

\begin{figure}
    \centering
    \includegraphics[width=1\linewidth]{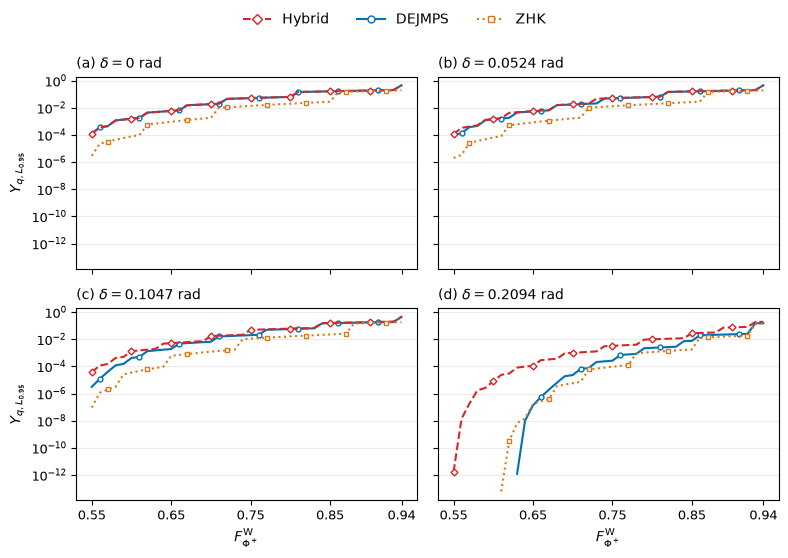}
\caption{Cumulative yield at the first layer reaching
$F_{\Phi^+}\geq0.95$ versus starting Werner fidelity for fixed
common offsets: (a) $0$, (b) $0.0524$, (c) $0.1047$ and
(d) $0.2094$ rad.}
\label{fig:werner-yield-cuts}
\end{figure}

Figures~\ref{fig:werner-yield-surface} and~\ref{fig:werner-yield-cuts}
show how the starting fidelity ($F_{\Phi^+}^{\mathrm W}$) of the Werner pairs affects the raw pair
cost of reaching the same target fidelity. At zero offset, Hybrid and
DEJMPS have the same yield, as expected from their ideal equivalence.
At every sampled nonzero offset, Hybrid gives a higher yield than
each benchmark wherever that benchmark also reaches the target.
The distinction is clearest at $\delta=0.2094$ rad: the lowest
sampled input fidelities that reach the target are $0.55$ for Hybrid,
$0.63$ for DEJMPS and $0.61$ for ZHK. However, at $0.55$ Hybrid
requires all 23 layers and its yield is only $1.65\times10^{-12}$. Thus, under the specified error model, Hybrid reaches the target from a wider range of sampled inputs, but reaching it need not imply an overall lower cost.

To test whether the raw pair saving also occurs for a non-Werner input, we keep the initial fidelity at $0.55$ and distribute the remaining weight unequally among the other three Bell states. In the order $(\Phi^+,\Phi^-,\Psi^+,\Psi^-)$, the Bell probabilities of each independently prepared raw pair are
$(0.55,\,0.16,\,0.15,\,0.14)$. At the common offset $\delta=\pi/30$, Hybrid first reaches
$F_{\Phi^+}\geq 0.95$ at layer~9, using approximately $25{,}687$
raw pairs on average. DEJMPS requires $135{,}232$ raw pairs at
layer~10, while ZHK reaches the target earlier, at layer~6, but
requires $10.08$ million raw pairs. At $10^\circ$ and $12^\circ$,
only Hybrid reaches the target within the 23 layers tested.
However, at $12^\circ$ it requires 21 layers and approximately
$4.67\times10^{10}$ raw pairs on average. Thus, the raw pair
saving at $6^\circ$ extends to this biased input, but reaching
the same target at a larger offset can still be costly.

\subsection{Role of error correlations and interference}
\label{sec:error-correlations-interference}

Under the prescribed ideal calibration, Hybrid and DEJMPS give
the same unnormalized accepted output for independent
Bell diagonal inputs (Appendix~\ref{app:equivalence}). Under coherent errors, however, their accepted outputs can differ. In the main cascade sweep, we vary the gate angle error and control phase error together
where both are present. This sweep alone therefore cannot
identify which error source accounts for the observed Hybrid
advantage. Moreover, because the protocols use different gates,
applying the same angular offset does not necessarily subject
them to the same level of physical error.

The relative signs of the local offsets matter. Under the common
signed offset in Table~2, the implemented Hybrid corrections
satisfy $\widetilde{W^*}=(\widetilde W)^*$. This final pair of
rotations preserves the overlap with $|\Phi^+\rangle$, but does
not restore fidelity lost in earlier operations. In contrast,
the same signed offset breaks the conjugacy of the bilateral
$R_x$ rotations in DEJMPS
(see Appendix~\ref{app:matched-w-protection} for more details).

Interference between gate histories is distinct from the symmetry of the output corrections. When the histories remain coherent, their amplitudes can interfere~\cite{oi2003interference}. Appendix~\ref{app:history-ry-protection} examines this effect in one calibrated Hybrid device with two  control pairs and two $|+\rangle$ targets. Only the internal $R_y$ rotations are faulty; all other operations are ideal. We first test whether coherence protects the accepted pair. For this
comparison, we fix the same rotation offset $\delta$ at both
nodes and on both paths. With both control pairs coherent, the unwanted $|\Psi^+\rangle$ amplitude cancels in each accepted record before the output correction. The corrected pair has $F_{\Phi^+}=\mathcal C=1$, and the success probability is $1-\tfrac12\sin^2\delta$. If either control pair is instead dephased in the computational basis, the accepted pair has $F_{\Phi^+}=1-\tfrac12\sin^2\delta$ and
$\mathcal C=\cos^2\delta$. At zero offset, both cases give a perfect accepted pair, but the success probability is $1$ with
both controls coherent and $1/2$ with one control pair dephased (see Appendix~\ref{app:history-ry-protection} for more details).

We next ask whether the cancellation requires Alice and Bob to have the same rotation error. We keep both control pairs coherent and allow the offsets $\delta_A$ and $\delta_B$ to differ, while keeping the offset the same on both paths within each node. Unequal offsets can introduce an additional $|\Psi^-\rangle$ amplitude in the individual histories, but both unwanted Bell amplitudes cancel in each accepted record. The success probability is then $(1+\cos\delta_A\cos\delta_B)/2$ [Eq.~\eqref{eq:unequal-ry-success} in Appendix~\ref{app:history-ry-protection}]. Whenever the device accepts, the corrected pair is still exactly $|\Phi^+\rangle$, even if only one node has a rotation error. Thus, for this input, interference protects the accepted pair without requiring matching errors between the nodes. This single device result does not establish how much that protection contributes to the cascade advantage for mixed inputs, or rule out a definite order protocol that reaches the same target fidelity at the same or lower expected raw pair cost under matched resource and noise constraints.  (see Appendix~\ref{app:history-ry-protection} for more details).

The resource comparison depends on both the protocol and the
chosen fidelity target. Hybrid and DEJMPS each consume two
input pairs per attempt, whereas ZHK consumes four. This
difference contributes to ZHK's raw pair cost, together with
the success probability at each layer and the number of layers
needed to reach the target. For the inputs and error model
studied here, Hybrid can reach $F_{\Phi^+}\geq0.95$ using
fewer raw pairs on average than either protocols. This does
not imply that Hybrid reaches $0.99$ over the widest range of
offsets, gives the highest concurrence at layer~20, or
maintains a high yield at greater depth.

The reported saving is therefore a saving in expected raw pair
consumption under the stated calibration, circuits, correction
rules and resource assumptions. It does not establish a lower
total implementation cost, since the comparison does not
include the hardware required for coherent routing and order
control. Nor do the sampled offsets define a universal error
threshold: a target not reached within 20 layers may still be
reached at greater depth.

\section{Conclusion}
\label{sec:conclusion}
We introduced the Hybrid entanglement distillation protocol in which two shared noisy pairs coherently control the paths and local gate orders of initially separable targets. For independent Bell diagonal inputs, the specified vacuum extensions, ideal calibration and local corrections give exactly the unnormalized accepted output of DEJMPS. Thus, both protocols have the same success probability, conditional state whenever acceptance is nonzero, and ideal raw pair yield under matched resource assumptions. Their performance differs under coherent errors: starting from raw pairs with fidelity $0.55$ and concurrence $0.10$, Hybrid reaches fidelity $0.95$ at a common offset of $6^\circ$ using about one twelfth as many raw pairs on average as DEJMPS and fewer than ZHK. At a common offset of $12^\circ$, Hybrid retains fidelity of $0.9062$ and concurrence of 0.8240 at layer~20, whereas both benchmarks protocols have numerically zero concurrence. For Werner inputs with starting fidelities from $0.55$ to $0.94$,
Hybrid reaches $F_{\Phi^+}\geq0.95$ within 23 layers at every sampled
combination of fidelity and offset up to $12^\circ$. At each sampled nonzero offset, Hybrid uses fewer raw pairs on average
than either benchmark whenever that benchmark also reaches the target. For a single Hybrid device with two $|\Phi^+\rangle$ control pairs, we also show that path and order interference cancels the unwanted amplitude from a common internal gate rotation error before the output correction. This protects the accepted Bell pair against that particular fault. These findings therefore support a model specific quality resource advantage, in selected regimes of the specified correlated coherent error, for our Hybrid entanglement distillation protocol compared to DEJMPS and ZHK. The findings provide insights into how efficient entanglement distillation protocols are developed for scalable distributed quantum computers.

\section*{Acknowledgments}
The authors acknowledge scholarship support through CSIRO's Next Generation Graduates Scholarship Program at Deakin University.

\section*{Data Availability}
The Python simulation code, simulation parameters, and 
numerical data underlying the figures and tables are 
available from the corresponding author upon request.

\section*{Conflicts of Interest}
The authors declare no conflicts of interest.

\section*{AI Use Disclosure}
We used OpenAI Codex (models: \texttt{gpt-5.6-sol}, \texttt{gpt-6-astra}, \texttt{gpt-6.1-sol}, and \texttt{gpt-6.2-astra}) to assist with Python code and to check the grammar in the manuscript. The authors directed, reviewed, edited and verified the AI assisted work and take full responsibility for the content of the manuscript.

\appendices

\section{Derivation of the Hybrid entanglement distillation protocol}
\label{app:hybrid-derivation}

Here we derive the local channel, the joint state
before measurement, and the conditional target
states. The constituent channels are trace preserving. We use the binary Bell state convention \cite{araneda2016telecloning}:
\begin{equation}
|B_{xz}\rangle
=\frac{1}{\sqrt{2}}
 \sum_{k=0}^{1}(-1)^{zk}|k,k\oplus x\rangle,
\qquad
\Pi_{xz}=|B_{xz}\rangle\langle B_{xz}|,
\label{eq:A-bell-convention}
\end{equation}
where $x,z\in\{0,1\}$. Thus,
$B_{00}=\Phi^+$, $B_{01}=\Phi^-$,
$B_{10}=\Psi^+$ and $B_{11}=\Psi^-$.
The initial target state is
$|\varphi_T\rangle
=|\varphi_{T_A}\rangle\otimes|\varphi_{T_B}\rangle$,
with the normalized local states defined in Section~2.1.

\subsection{Vacuum extended local channel}
\label{app:hybrid-local-channel}

To describe operations that may include noise, we use the quantum
channel formalism. A quantum channel describes how an input density
matrix changes during an operation. It can be represented by a set
of matrices called Kraus operators, also referred to here as a
Kraus family \cite{nielsen2000quantum}. For a channel $\mathcal{E}$ acting on
an input state $\rho$, this representation is \cite{nielsen2000quantum}:
\begin{equation}
\mathcal{E}(\rho)
=
\sum_{\mu} K_{\mu}\rho K_{\mu}^{\dagger},
\qquad
\sum_{\mu} K_{\mu}^{\dagger}K_{\mu}=I
\end{equation}
Here, $\mu$ labels the Kraus operators, $\dagger$ denotes the
conjugate transpose, and $I$ is the identity operator on the input
space. The second relation ensures that the channel preserves the
total probability. Individual Kraus operators need not be unitary;
their combined action describes the channel \cite{nielsen2000quantum}.

In the present model, let
$\{U_{j,m}\}$, $\{\widetilde{U}_{j,n}\}$,
$\{V_{j,r}\}$ and $\{\widetilde{V}_{j,s}\}$
be Kraus families for the four local channels. The second
subscript identifies a Kraus operator within the corresponding
family. Thus, $m$, $n$, $r$ and $s$ label operators belonging to
the $U$, $\widetilde{U}$, $V$ and $\widetilde{V}$ channels,
respectively. For example, $U_{A,m}$ is the $m$ th Kraus operator
of the $U$ channel at Alice's node. These Kraus indices are summed over when calculating the channel output \cite{nielsen2000quantum}. At node $j\in\{A,B\}$, define: 
\begin{equation}
\begin{aligned}
F^{U,j}_{mn;0}&=U_{j,m}\widetilde U_{j,n},
&
F^{U,j}_{mn;1}&=\widetilde U_{j,n}U_{j,m},\\
F^{V,j}_{rs;0}&=V_{j,r}\widetilde V_{j,s},
&
F^{V,j}_{rs;1}&=\widetilde V_{j,s}V_{j,r}.
\end{aligned}
\label{eq:A-channel-histories}
\end{equation}
As in Sec.~2.2, $P_j$ and $C_j$ denote the path and order
control qubits at node $j$, with computational basis labels
$P,C\in\{0,1\}$, respectively. The switched Kraus operators are \cite{ebler2018enhanced}:
\begin{equation}
\begin{aligned}
S^{U,j}_{mn}
&=\sum_{C=0}^{1}
 |C\rangle\langle C|_{C_j}\otimes F^{U,j}_{mn;C},\\
S^{V,j}_{rs}
&=\sum_{C=0}^{1}
 |C\rangle\langle C|_{C_j}\otimes F^{V,j}_{rs;C}.
\end{aligned}
\label{eq:A-switched-kraus}
\end{equation}

Trace preservation of the constituent channels gives
$\sum_{m,n}(F^{U,j}_{mn;C})^\dagger
F^{U,j}_{mn;C}=I_{T_j}$ for either value of $C$. Orthogonality of the control projectors therefore yields:
\begin{equation}
\sum_{m,n}(S^{U,j}_{mn})^\dagger S^{U,j}_{mn}
=
\sum_{r,s}(S^{V,j}_{rs})^\dagger S^{V,j}_{rs}
=I_{C_jT_j}.
\label{eq:A-switch-completeness}
\end{equation}\\
The extended local space is \cite{chiribella2019quantum}:
\begin{equation}
\begin{aligned}
\mathcal H_{C_j}\otimes\widehat{\mathcal H}_{\rho_{T_j}}
&\simeq
(\mathcal H_{C_j}\otimes\mathcal H_{\rho_{T_j}})
\oplus\mathcal H_{C_j},\\
\widehat{\mathcal H}_{\rho_{T_j}}
&=\mathcal H_{\rho_{T_j}}\oplus
  \operatorname{span}\{|\mathrm{vac}\rangle\}.
\end{aligned}
\label{eq:A-extended-space}
\end{equation}
The second block retains the order control while the
target carrier is absent. Accordingly, the extensions
are \cite{chiribella2019quantum}:
\begin{equation}
\begin{aligned}
\widehat S^{U,j}_{mn}
&=S^{U,j}_{mn}\oplus a^{(j)}_{mn}I_{C_j},\\
\widehat S^{V,j}_{rs}
&=S^{V,j}_{rs}\oplus b^{(j)}_{rs}I_{C_j},
\end{aligned}
\qquad
\begin{aligned}
\sum_{m,n}|a^{(j)}_{mn}|^2&=1,\\
\sum_{r,s}|b^{(j)}_{rs}|^2&=1.
\end{aligned}
\label{eq:A-vacuum-extensions}
\end{equation}

Here, $a^{(j)}_{m,n}$ and $b^{(j)}_{r,s}$ are the
scalar vacuum amplitudes associated with the Kraus
operators $S^{U,j}_{m,n}$ and $S^{V,j}_{r,s}$, respectively. The extensions do not mix the occupied and vacuum sectors. When the target carrier is absent, each extended Kraus operator acts on the order control as a scalar multiple of $I_{C_j}$. Thus, both order control states acquire the same vacuum amplitude. Let $\kappa_j=(m,n,r,s)$.
Since the occupied arm is accompanied by vacuum in
the other arm, the effective local Kraus operator is \cite{patra2026communication,chiribella2019quantum}:
\begin{equation}
\begin{aligned}
N^{{\kappa_j}}_{j}
={}&|0\rangle\langle0|_{P_j}
 \otimes b^{(j)}_{rs}S^{U,j}_{mn}\\
 &+|1\rangle\langle1|_{P_j}
 \otimes a^{(j)}_{mn}S^{V,j}_{rs}.
\end{aligned}
\label{eq:A-local-kraus}
\end{equation}
The two path projectors eliminate cross terms in
$(N^{{\kappa_j}}_{j})^\dagger N^{{\kappa_j}}_{j}$.
Using Eqs.~\eqref{eq:A-switch-completeness}
and~\eqref{eq:A-vacuum-extensions}:
\begin{equation}
\begin{aligned}
\sum_{\kappa_j}
(N^{{\kappa_j}}_{j})^\dagger N^{{\kappa_j}}_{j}
={}&|0\rangle\langle0|_{P_j}\otimes I_{C_jT_j}\\
 &+|1\rangle\langle1|_{P_j}\otimes I_{C_jT_j}\\
={}&I_{P_jC_jT_j}.
\end{aligned}
\label{eq:A-local-completeness}
\end{equation}
Thus,
$\mathcal E_{\mathrm{hyb}}^{(j)}(\rho)
=\sum_{\kappa_j}N^{{\kappa_j}}_{j}\rho
(N^{{\kappa_j}}_{j})^\dagger$
is completely positive and trace preserving before
control measurement and acceptance. For subsequent calculations, write:
\begin{equation}
N^{{\kappa_j}}_{j}
=\sum_{P,C=0}^{1}
 |P\rangle\langle P|_{P_j}
 \otimes|C\rangle\langle C|_{C_j}
 \otimes M^{(j)}_{\kappa_j;PC},
\label{eq:A-block-decomposition}
\end{equation}
where the target operators are:
\begin{equation}
\begin{aligned}
M^{(j)}_{\kappa_j;0C}
&=b^{(j)}_{rs}F^{U,j}_{mn;C},\\
M^{(j)}_{\kappa_j;1C}
&=a^{(j)}_{mn}F^{V,j}_{rs;C}.
\end{aligned}
\label{eq:A-target-blocks}
\end{equation}

\subsection{Joint state and control measurements}
\label{app:hybrid-measurement}

Consider the $|B_{xz}\rangle_P\otimes|B_{yw}\rangle_C$. For the joint Kraus label $\kappa=(\kappa_A,\kappa_B)$, define:
\begin{equation}
\mathcal M_{\kappa;pc}^{xy}
=
M^{(A)}_{\kappa_A;pc}
\otimes
M^{(B)}_{\kappa_B;p\oplus x,c\oplus y}.
\label{eq:A-joint-history}
\end{equation}
where $p,c\in\{0,1\}$. Expanding the two Bell states and applying the local
channels gives:
\begin{equation}
\begin{aligned}
|\Psi_{\kappa}^{xz,yw}\rangle
={}&\frac12\sum_{p,c=0}^{1}(-1)^{zp+wc}
 |p,p\oplus x\rangle_P\\
&\quad\otimes|c,c\oplus y\rangle_C
 \otimes\mathcal M_{\kappa;pc}^{xy}|\varphi_T\rangle.
\end{aligned}
\label{eq:A-premeasurement-vector}
\end{equation}
For independent Bell diagonal resources, let the probability of $|B_{xz}\rangle$ and $|B_{yw}\rangle$ are  $p_{B_{xz}}$ and $q_{B_{yw}}$, respectively, then the complete
pre measurement state is:
\begin{equation}
\Omega
=
\sum_{x,z,y,w=0}^{1}p_{B_{xz}}q_{B_{yw}}
\sum_{\kappa}
|\Psi_{\kappa}^{xz,yw}\rangle
\langle\Psi_{\kappa}^{xz,yw}|.
\label{eq:A-premeasurement-state}
\end{equation}

For the raw record $\boldsymbol{s}=(s_{P_A},s_{P_B},s_{C_A},s_{C_B})$, let $S_P=s_{P_A}s_{P_B}$ and $S_C=s_{C_A}s_{C_B}$. The  basis overlap gives:
\begin{equation}
\begin{aligned}
&{}_X\langle\boldsymbol{s}|
p,p\oplus x,c,c\oplus y\rangle\\
&\qquad=
\frac{s_{P_B}^{x}s_{C_B}^{y}}4 S_P^pS_C^c.
\end{aligned}
\label{eq:A-measurement-overlap}
\end{equation}
Define the effective signs:
\begin{equation}
\sigma=(-1)^zS_P,\qquad
\tau=(-1)^wS_C.
\label{eq:A-effective-signs}
\end{equation}
The corresponding raw conditional vector is:
\begin{equation}
|\chi_{\boldsymbol{s};\kappa}^{xz,yw}\rangle
=
\frac{s_{P_B}^{x}s_{C_B}^{y}}8
\sum_{p,c=0}^{1}
\sigma^p\tau^c
\mathcal M_{\kappa;pc}^{xy}|\varphi_T\rangle.
\label{eq:A-raw-vector}
\end{equation}

For fixed Bell labels $(xz,yw)$ and Kraus index $\kappa$, the four raw vectors in a given parity class differ only by the record dependent sign $s_{P_B}^{x}s_{C_B}^{y}$. We define the following representative so that its outer product equals the sum of the four raw record outer products:

\begin{equation}
|\chi_{S_P,S_C;\kappa}^{xz,yw}\rangle
=
\frac14\sum_{p,c=0}^{1}
\sigma^p\tau^c
\mathcal M_{\kappa;pc}^{xy}|\varphi_T\rangle.
\label{eq:A-class-vector}
\end{equation}
Consequently,
\begin{equation}
|\chi_{\boldsymbol{s};\kappa}^{xz,yw}\rangle
=
\frac{s_{P_B}^{x}s_{C_B}^{y}}2
|\chi_{S_P,S_C;\kappa}^{xz,yw}\rangle.
\label{eq:A-raw-class-relation}
\end{equation}
Thus, the factor $1/4$ in
Eq.~\eqref{eq:A-class-vector} represents the pooled
class, whereas the physical raw projection has
prefactor $1/8$. The unnormalized state for a parity class is:
\begin{equation}
\begin{aligned}
\widetilde\rho_{S_P,S_C}
={}&\sum_{x,z,y,w=0}^{1}p_{B_{xz}}q_{B_{yw}}
\sum_{\kappa}
|\chi_{S_P,S_C;\kappa}^{xz,yw}\rangle
\langle\chi_{S_P,S_C;\kappa}^{xz,yw}|.
\end{aligned}
\label{eq:A-class-density}
\end{equation}
Its probability and normalized state are \cite{chitambar2014everything}:
\begin{equation}
\begin{aligned}
P(S_P,S_C)&=\operatorname{Tr}
\widetilde\rho_{S_P,S_C},\\
\rho_{S_P,S_C}
&=\frac{\widetilde\rho_{S_P,S_C}}{P(S_P,S_C)},
\qquad 0<P(S_P,S_C)\leq 1.
\end{aligned}
\label{eq:A-class-normalization}
\end{equation}
Completeness implies
$\sum_{S_P,S_C=\pm1}P(S_P,S_C)=1$.

For any Bell state $|\beta\rangle$, its unnormalized
overlap is \cite{jozsa1994fidelity}:
\begin{equation}
\begin{aligned}
Q_\beta(S_P,S_C)
&=\langle\beta|\widetilde\rho_{S_P,S_C}|\beta\rangle\\
&=\sum_{x,z,y,w=0}^{1}p_{B_{xz}}q_{B_{yw}}
 \sum_{\kappa}
 \left|\langle\beta|
 \chi_{S_P,S_C;\kappa}^{xz,yw}\rangle\right|^2.
\end{aligned}
\label{eq:A-bell-overlap}
\end{equation}
Hence
$P(S_P,S_C)=\sum_{\beta}Q_\beta(S_P,S_C)$,
and the conditional Bell overlap is
$Q_\beta(S_P,S_C)/P(S_P,S_C)$.

\subsection{Coherent unitary special case}
\label{app:hybrid-unitary}

Now assume that each complete vacuum extended
switched channel has a single unitary Kraus operator. The Kraus labels then disappear, and the vacuum phase associated with the corresponding path in node $j$ are $a_j$ and $b_j$:
\begin{equation}
a_j=e^{i\theta_{a_j}},\qquad
b_j=e^{i\theta_{b_j}},\qquad
\vartheta_j=\theta_{a_j}-\theta_{b_j}.
\end{equation}
Equation~\eqref{eq:A-target-blocks} becomes:
\begin{equation}
M^{(j)}_{PC}
=e^{i\theta_{b_j}}e^{iP\vartheta_j}H^{(j)}_{PC}.
\label{eq:A-unitary-local-block}
\end{equation}
For the chosen gate family (Table~\ref{tab:1} and Eq.~\eqref{eq:hybrid-gate-family}),
\begin{equation}
\begin{aligned}
H^{(j)}_{00}&=ZR_y(2\lambda),
&
H^{(j)}_{01}&=R_y(2\lambda)Z,\\
H^{(j)}_{10}&=XR_y(2\nu),
&
H^{(j)}_{11}&=R_y(2\nu)X.
\end{aligned}
\label{eq:A-unitary-histories}
\end{equation}
Define:
\begin{equation}
K_{pc}^{xy}
=H^{(A)}_{pc}\otimes
 H^{(B)}_{p\oplus x,c\oplus y}.
\label{eq:A-unitary-joint-history}
\end{equation}
Using $p\oplus x=x+(-1)^xp$, the distributed vacuum
factor separates as:
\begin{equation}
\mathcal M_{pc}^{xy}
=\gamma_x\eta_x^pK_{pc}^{xy},
\label{eq:A-distributed-phase}
\end{equation}
where
\begin{equation}
\begin{aligned}
\gamma_x
&=e^{i(\theta_{b_A}+\theta_{b_B}+x\vartheta_B)},\\
\eta_x
&=e^{i[\vartheta_A+(-1)^x\vartheta_B]}.
\end{aligned}
\label{eq:A-vacuum-phases}
\end{equation}

We first use these phase factors to obtain the joint state
before measurement. In Eq.~\eqref{eq:A-premeasurement-vector},
Alice's control bits are $(p,c)$ and Bob's are
$(p\oplus x,c\oplus y)$. The local operations leave these control bits unchanged.
For this term, they act on the targets through
$\mathcal M_{pc}^{xy}=\gamma_x\eta_x^p K_{pc}^{xy}$,
as given in Eq.~\eqref{eq:A-distributed-phase}.
Substituting this expression into
Eq.~\eqref{eq:A-premeasurement-vector} gives:
\begin{equation}
\label{eq:app-unitary-premeasurement-ket}
\begin{aligned}
|\Psi^{xz,yw}\rangle
&= \frac{\gamma_x}{2}
   \sum_{p,c=0}^{1} (-1)^{zp+wc}\eta_x^p \\
&\quad \times
   |p,p\oplus x\rangle_P \otimes |c,c\oplus y\rangle_C \\
&\quad \otimes
   \bigl(H^{(A)}_{pc} \otimes
         H^{(B)}_{p\oplus x,c\oplus y}\bigr)|\phi_T\rangle .
\end{aligned}
\end{equation}
 The factor $\gamma_x$
is outside the sum because $x$ is fixed, whereas $\eta_x^p$
depends on the path bit $p$ and remains inside.

We now turn to the target state after the controls are measured.
Substituting the same $\mathcal M_{pc}^{xy}$ (Eq.~\eqref{eq:A-distributed-phase}) into the parity class
vector in Eq.~\eqref{eq:A-class-vector} gives:\\
\begin{equation}
\begin{aligned}
|\chi^{xz,yw}_{S_P,S_C}\rangle
={}&\frac{\gamma_x}{4}
\Bigl[
K^{xy}_{00}+\tau K^{xy}_{01}\\
&\quad+\sigma\eta_x K^{xy}_{10}
+\sigma\tau\eta_x K^{xy}_{11}
\Bigr]|\phi_T\rangle .
\end{aligned}
\label{eqn76_A}
\end{equation}
For a fixed Bell input, $\gamma_x$ has unit modulus and cancels from the outer product of this vector. It may therefore be omitted when calculating the conditional state for that input. However, $\gamma_x$ can depend on $x$, so it is not generally a common phase for a coherent superposition of Bell inputs. Together with Eqs.~\eqref{eq:A-class-density} and~\eqref{eq:A-class-normalization}, this determines the conditional output for arbitrary target parameters and gate angles within the stated unitary extension model.

\subsubsection{Independence of the target state parameters}
\label{app:target-parameter-invariance}
\leavevmode\par

For the real target states in Eq.~\eqref{eq:hybrid-target-states}, changing $\alpha_j$ is
equivalent to rotating $|+\rangle$ about the $y$ axis \cite{nielsen2000quantum}:
\begin{equation}
\label{a31a}
|\phi_{T_j}(\alpha_j)\rangle = R_y(t_j)|+\rangle,
\qquad
t_j = 2\cos^{-1}\!\left(\sqrt{\alpha_j}\right) - \frac{\pi}{2}.
\end{equation}\\
Indeed, $|+\rangle=R_y(\pi/2)|0\rangle$, so the amplitudes of
$R_y(t_j)|+\rangle$ are
$\cos(t_j/2+\pi/4)=\sqrt{\alpha_j}$ and
$\sin(t_j/2+\pi/4)=\sqrt{1-\alpha_j}$. Each ideal history $H^{(j)}_{pc}$ in Eq.~\eqref{eq:A-unitary-histories} contains one
$R_y$ rotation and one Pauli operator, either $X$ or $Z$.
The rotation commutes with $Y$, whereas both $X$ and $Z$
anticommute with $Y$. Hence
$H^{(j)}_{pc}Y=-YH^{(j)}_{pc}$ for every history.
Using $R_y(t)=\cos(t/2)I-i\sin(t/2)Y$ \cite{nielsen2000quantum}, we obtain:
\begin{equation}
\label{eq:history-reverses-rotation}
\begin{aligned}
H^{(j)}_{pc} R_y(t)
&= \bigl[\cos(t/2)I + i\sin(t/2)Y\bigr] H^{(j)}_{pc} \\
&= R_y(-t) H^{(j)}_{pc}.
\end{aligned}
\end{equation}

Thus, in every term of Eq.~\eqref{eqn76_A}, changing the two target
preparations applies the same local rotation
$L=R_y(-t_A)\otimes R_y(-t_B)$ to the output. Since $L$ does
not depend on the history or the Bell input, it factors out of
the history sum and also applies to the mixture of Bell inputs.
For each parity class, the unnormalized output therefore satisfies:
\begin{equation}
\label{eq:parity-class-target-rotation}
\widetilde{\rho}_{S_P,S_C}(\alpha_A,\alpha_B)
= L\,\widetilde{\rho}_{S_P,S_C}(1/2,1/2)\,L^\dagger .
\end{equation}\\
Since $L^\dagger L=I$, taking the trace of
Eq.~\eqref{eq:parity-class-target-rotation} shows that the probability of each parity class is unchanged. For a class with nonzero probability, dividing both sides by this common probability gives $\rho'=L\rho L^\dagger$, where
$\rho=\rho_{S_P,S_C}(1/2,1/2)$ and
$\rho'=\rho_{S_P,S_C}(\alpha_A,\alpha_B)$ are the normalized class states.

To see why their concurrences are equal, we use
the transformation law for two qubit concurrence under
local filtering derived by Verstraete et al.~
\cite{verstraete2001local}. For a local filter $A\otimes B$ acting on $\rho$, the concurrence of the normalized output state $\rho'$ is:\\
\begin{equation}
\label{eq:local-filter-concurrence}
\mathcal{C}(\rho')
=
\mathcal{C}(\rho)\,
\frac{|\det A|\,|\det B|}
     {\operatorname{Tr}\!\left[
       (A^\dagger A\otimes B^\dagger B)\rho\right]} .
\end{equation}
Here $A=R_y(-t_A)$ and $B=R_y(-t_B)$. Both rotations have
determinant one, so the numerator is one. Since
$A^\dagger A=B^\dagger B=I$, the denominator is
$\operatorname{Tr}\rho=1$. Hence $\mathcal{C}(\rho')=\mathcal{C}(\rho)$. Thus, within the ideal gate model, the probability of each
parity class and, when defined, its concurrence are independent
of $\alpha_A,\alpha_B$, for arbitrary $\lambda,\nu$
and any fixed relative vacuum phases. The overlap with a fixed Bell state
need not remain unchanged.

\subsection{Hybrid measurement operator for the cascade}
\label{app:hybrid-cascade-operator}

Appendix~A.3 gives the conditional target state for each fixed
Bell input. A phase common to the output vector for that input
cancels from its density matrix. In the cascade, however, the
input to a later layer can contain coherences between different
Bell states. We therefore construct one measurement operator
for each raw record directly from the local histories in
Eq.~\eqref{eq:A-unitary-local-block}, retaining the relative
phases between its input columns.

For the Hybrid protocol ($q=\mathrm H$), the record $\boldsymbol{r}$ in
Eq.~\eqref{eq:noisy_recursive_operation} is the four sign
record $\boldsymbol{r}=\boldsymbol{s}=(s_{P_A},s_{P_B},s_{C_A},s_{C_B})$.
At node $j$, the local record is
$\boldsymbol{r_j}=(s_{P_j},s_{C_j})$. The device measures the four
controls and retains the two targets. The targets are prepared
locally in the states $|\phi_{T_A}\rangle$ and
$|\phi_{T_B}\rangle$ of Eq.~\eqref{eq:hybrid-target-states}. In every cascade device,
$\alpha_A=\alpha_B=1/2$, so
$|\phi_{T_A}\rangle=|+\rangle_{T_A}$ and
$|\phi_{T_B}\rangle=|+\rangle_{T_B}$.

Let $\widetilde M_{\mathrm H,\boldsymbol{r}}$ denote the joint record
operator, including the output correction. It acts on all
six input qubits and leaves the two targets as output.
With the target preparations fixed, the effective operator
$\widetilde K_{\mathrm H,\boldsymbol{r}}$ used in
Eq.~\eqref{eq:noisy_recursive_operation} satisfies:
\begin{equation}
\begin{aligned}
&\widetilde K_{\mathrm H,\boldsymbol{r}}
 \bigl(|p_A,p_B\rangle_P\otimes|c_A,c_B\rangle_C\bigr)\\
&\quad =
 \widetilde M_{\mathrm H,\boldsymbol{r}}\Bigl(
 |p_A,p_B\rangle_P\otimes|c_A,c_B\rangle_C\\
&\hspace{7em} {}\otimes
 |\phi_{T_A}\rangle\otimes|\phi_{T_B}\rangle
 \Bigr).
\end{aligned}
\label{eq:hybrid-record-action}
\end{equation}
Thus, $\widetilde M_{\mathrm H,\boldsymbol{r}}$ is a $4\times64$ operator,
whereas $\widetilde K_{\mathrm H,\boldsymbol{r}}$ is a $4\times16$
operator: only the two shared control pairs are supplied by
the preceding layer.

To construct $\widetilde K_{\mathrm H,\boldsymbol{r}}$, define the
$2\times4$ local map $A_{j,\boldsymbol{r_j}}$ by its action on the path ($p$)
and order bits ($c$) at node $j$:
\begin{equation}
\begin{aligned}
A_{j,\boldsymbol{r_j}}|p,c\rangle
={}& e^{ip\vartheta_j}
 \bigl({}_X\langle s_{P_j}|R_z(\epsilon_{P_j})|p\rangle\bigr)\\
&{}\times
 \bigl({}_X\langle s_{C_j}|R_z(\epsilon_{C_j})|c\rangle\bigr)
 \widetilde H^{(j)}_{pc}|\phi_{T_j}\rangle .
\end{aligned}
\label{eq:hybrid-local-record-map}
\end{equation}
Here $\widetilde H^{(j)}_{pc}$ is the occupied arm history
acting on the local target, constructed from the implemented
faulty gates in Table~2. The factor $e^{ip\vartheta_j}$ is the local
vacuum factor from Eq.~\eqref{eq:A-unitary-local-block},
after omitting a phase common to all input columns. The two
overlaps describe the control phase offsets of section~4 and
the subsequent $X$ basis measurements; each overlap includes
its factor $1/\sqrt{2}$.

For an input written in shared pair order, the corrected
operator acts as:
\begin{equation}
\begin{aligned}
&\widetilde K_{\mathrm H,\boldsymbol{r}}
 \bigl(|p_A,p_B\rangle_P\otimes|c_A,c_B\rangle_C\bigr)\\
&\quad =
 \widetilde U_{\boldsymbol{r}}\Bigl[
 \bigl(A_{A,\boldsymbol{r_A}}|p_A,c_A\rangle\bigr)
 \otimes
 \bigl(A_{B,\boldsymbol{r_B}}|p_B,c_B\rangle\bigr)
 \Bigr],
\end{aligned}
\label{eq:hybrid-full-record-kraus}
\end{equation}
where $\widetilde U_{\boldsymbol{r}}$ is the prescribed correction (see section 3.1) on the
two targets, including the gate offsets when the correction
is applied. The right hand side groups the control bits by
node solely to apply the two local maps. Evaluating Eq.~\eqref{eq:hybrid-full-record-kraus}
for the 16 computational-basis inputs gives the 16 columns
of $\widetilde K_{\mathrm H,\boldsymbol{r}}$.

\subsection{Correction symmetry and interference under rotation errors}
\label{app:common-ry-protection}

\subsubsection{Conjugate rotations in the output correction}
\label{app:matched-w-protection}
\leavevmode\par
Under the common signed offset in Table~2, the rotation axes in
Appendix~D.1 give $\widetilde{W^*}=(\widetilde W)^*$:
Alice's implemented gate remains the complex conjugate of Bob's.
Using $(A\otimes I)|\Phi^+\rangle=(I\otimes A^{\mathsf T})|\Phi^+\rangle$
and the unitarity of $\widetilde W$, we obtain:
\begin{equation}
\begin{aligned}
(\widetilde{W^*}\otimes\widetilde W)|\Phi^+\rangle
  &=(I\otimes\widetilde W\widetilde W^\dagger)|\Phi^+\rangle\\
  &=|\Phi^+\rangle .
\end{aligned}
\label{eq:matched-w-preserves-phi}
\end{equation}
Thus the final pair of rotations preserves the $\Phi^+$ fidelity
of any state entering it. This symmetry does not depend on path
or order interference and does not cover Bob's preceding
record dependent $Z$ gate.

For comparison, the same additive offset changes the DEJMPS
rotation angles to $\theta_A=\pi/2+\delta$ and
$\theta_B=-\pi/2+\delta$. Since $R_x(\theta)^{\mathsf T}=R_x(\theta)$,
the two angles add on the Bell input:
\begin{equation}
\begin{aligned}
&[R_x(\theta_A)\otimes R_x(\theta_B)]|\Phi^+\rangle\\
&\quad=(I\otimes R_x(2\delta))|\Phi^+\rangle\\
&\quad=\cos\delta\,|\Phi^+\rangle-i\sin\delta\,|\Psi^+\rangle .
\end{aligned}
\label{eq:matched-rx-bell-input}
\end{equation}
The infidelity is $\sin^2\delta$, while the concurrence remains
one because the rotations are local. Reversing only Bob's offset
restores $\theta_A+\theta_B=0$ and leaves $|\Phi^+\rangle$
unchanged. This comparison concerns the rotations alone, before
measurement and acceptance.

\subsubsection{Interference under internal rotation errors}
\label{app:history-ry-protection}
\leavevmode\par

We keep the output corrections ideal to isolate interference
inside the device. Both control pairs are prepared in
$|\Phi^+\rangle$ and both targets in $|+\rangle$, with the
calibration of Sec.~3.1.
\par\medskip
\noindent\textbf{(a) Equal rotation offsets at Alice and Bob}
\par\nobreak\smallskip

At both nodes and on both paths, the faulty rotation is
$R=R_y(\pi/2+\delta)$. Since both control pairs are in $|\Phi^+\rangle$, we have $x=y=0$
in Eq.~\eqref{eq:A-unitary-joint-history}. Thus, for each history $(p,c)$, Alice and Bob apply the same local operation to their respective $|+\rangle$ targets. Replacing both nominal rotations ($R_y$) in Eq.~\eqref{eq:A-unitary-histories} by $R$, applying the resulting joint history to $|+\rangle_{T_A}\otimes|+\rangle_{T_B}$, and
expressing the output in the Bell basis of
Eq.~\eqref{eq:binary-bell-states} gives:
\begin{equation}
\begin{aligned}
|v_{pc}\rangle=\frac{1}{\sqrt2}\bigl[
 &|\Phi^+\rangle-(-1)^{p+c}\cos\delta\,|\Phi^-\rangle\\
 &{}+(-1)^p\sin\delta\,|\Psi^+\rangle\bigr].
\end{aligned}
\label{eq:ryprobe-history}
\end{equation}
\leavevmode\par\textit{Both controls coherent:}
For an accepted record $\boldsymbol r$ with $s=S_P=S_C=\pm1$,
the record operator in Eq. \eqref{eq:hybrid-full-record-kraus} of Appendix~A.4 gives the uncorrected ket:
\begin{equation}
\begin{aligned}
|\chi_{\boldsymbol r}\rangle
&= \frac{1}{8}
   \sum_{p,c=0}^{1} s^{p+c}|v_{pc}\rangle \\
&= \frac{1}{8}\Bigl(
   |v_{00}\rangle + s|v_{01}\rangle
   + s|v_{10}\rangle + |v_{11}\rangle
   \Bigr).
\end{aligned}
\label{eq:ryprobe-accepted-record-ket}
\end{equation}
The unwanted $|\Psi^+\rangle$ amplitude cancels in each record
because:
\begin{equation}
\sum_{p,c=0}^1 s^{p+c}(-1)^p=(1-s)(1+s)=0 .
\end{equation}
The remaining ket is $|\Phi^+\rangle/(2\sqrt2)$ for $s=+1$
and $-\cos\delta\,|\Phi^-\rangle/(2\sqrt2)$ for $s=-1$.
After the prescribed correction, every nonzero accepted record
gives $|\Phi^+\rangle$. For a normalized Bell diagonal state, the singular values in
Eq.~\eqref{concurrence-eqn} are its Bell weights. Since
these sum to one, the concurrence is
$\mathcal C=\max\{0,2p_{\max}-1\}$, where $p_{\max}$ is the
largest Bell weight \cite{carnio2016generating, wootters1998entanglement}. Here counting four records per class then gives:
\begin{equation}
\begin{aligned}
P_{\rm succ}^{\rm coh}
 &=\tfrac48(1+\cos^2\delta)=1-\tfrac12\sin^2\delta,\\
\rho_{\rm acc}^{\rm coh}&=\Pi_{\Phi^+},\qquad
F_{\Phi^+}^{\rm coh}=\mathcal C^{\rm coh}=1 .
\end{aligned}
\label{eq:ryprobe-coherent}
\end{equation}

\leavevmode\par\textit{One control pair dephased:}
Computational basis dephasing preserves the $00$ and $11$
populations but removes their coherence. For a fixed record, we
therefore add amplitudes over the coherent bit and density
operators over the dephased bit. If the path is dephased, the
sum at fixed $p$ for $s=+1$ is:
\begin{equation}
\frac18\sum_c |v_{pc}\rangle
 =\frac{|\Phi^+\rangle+(-1)^p\sin\delta\,|\Psi^+\rangle}{4\sqrt2}.
\end{equation}
The opposite signs no longer cancel the $|\Psi^+\rangle$ weight
when the two projectors are added. If the order is dephased, the
unwanted term instead survives for $s=-1$, since at fixed $c$:
\begin{equation}
\begin{aligned}
&\frac18\sum_p(-1)^{p+c}|v_{pc}\rangle\\
&\quad=\frac{-\cos\delta\,|\Phi^-\rangle
       +(-1)^c\sin\delta\,|\Psi^+\rangle}{4\sqrt2}.
\end{aligned}
\end{equation}
In the other class, the uncorrected density operator per record
is $\cos^2\delta\,\Pi_{\Phi^-}/16$ for a dephased path $(s=-1)$,
or $\Pi_{\Phi^+}/16$ for a dephased order $(s=+1)$.

After Bob's conditional $Z$ and pooling, but before the common
$W^*\otimes W$, the unnormalized accepted state is:
\begin{equation}
\widetilde\rho_{\rm pre}
 =\frac{1+\cos^2\delta}{4}\Pi_{\Phi^+}
  +\frac{\sin^2\delta}{4}\Pi_\beta .
\end{equation}
Here $\beta=\Psi^+$ for path dephasing and $\beta=\Psi^-$ for
order dephasing, since $(I\otimes Z)|\Psi^+\rangle=-|\Psi^-\rangle$
in the $s=-1$ class. The common local correction preserves the
$\Phi^+$ overlap and concurrence. Taking the trace and normalizing
this two-component Bell mixture gives, in either case:
\begin{equation}
\begin{aligned}
P_{\rm succ}^{\rm deph}&=\tfrac12,\qquad
F_{\Phi^+}^{\rm deph}=1-\tfrac12\sin^2\delta,\\
\mathcal C^{\rm deph}&=2F_{\Phi^+}^{\rm deph}-1=\cos^2\delta .
\end{aligned}
\label{eq:ryprobe-dephased}
\end{equation}

With both controls coherent, this rotation error affects only
acceptance. Dephasing either pair leaves an unwanted Bell weight
in the accepted state whenever $\sin\delta\ne0$.

\par\medskip
\noindent\textbf{(b) Different rotation offsets at Alice and Bob}
\par\nobreak\smallskip

We now show that the cancellation does not require Alice and Bob to have the same rotation offset. With both control pairs coherent, let node $j$ use
$R_j=R_y(\pi/2+\delta_j)$ on both paths. The two paths at each
node therefore share an offset, but $\delta_A$ and $\delta_B$ may differ. Define $d_\pm=(\delta_A\pm\delta_B)/2$. Expanding the four histories $ZR_j,R_jZ,XR_j,R_jX$ as in Eq.~\eqref{eq:ryprobe-history} gives:
\begin{equation}
\begin{aligned}
|v_{pc}\rangle=\frac{1}{\sqrt{2}}\bigl[
 &\cos d_-\,|\Phi^+\rangle
 -(-1)^{p+c}\cos d_+\,|\Phi^-\rangle\\
 &+(-1)^p\sin d_+\,|\Psi^+\rangle
 +(-1)^c\sin d_-\,|\Psi^-\rangle\bigr].
\end{aligned}
\label{eq:unequal-ry-histories}
\end{equation}
The last term is absent when $\delta_A=\delta_B$. For an accepted
record with $s=S_P=S_C=\pm1$, the history weights in
Eq.~\eqref{eq:ryprobe-accepted-record-ket} are $s^{p+c}$.
Both unwanted Bell amplitudes cancel because:
\begin{equation}
\begin{aligned}
\sum_{p,c=0}^{1} s^{p+c}(-1)^p
&= \sum_{p,c=0}^{1} s^{p+c}(-1)^c \\
&= (1-s)(1+s) = 0.
\end{aligned}
\label{eq:unequal-ry-sign-cancellation}
\end{equation}
The uncorrected ket for each accepted record is therefore:
\begin{equation}
|\chi_{\boldsymbol r}\rangle=
\begin{cases}
 \dfrac{\cos d_-}{2\sqrt{2}}\,|\Phi^+\rangle, & s=+1,\\[5pt]
 -\dfrac{\cos d_+}{2\sqrt{2}}\,|\Phi^-\rangle, & s=-1.
\end{cases}
\label{eq:unequal-ry-record}
\end{equation}
There are four raw records in each class. Summing their squared
norms gives:
\begin{equation}
P_{\rm succ}^{\rm coh}
=\frac{\cos^2 d_-+\cos^2 d_+}{2}
=\frac{1+\cos\delta_A\cos\delta_B}{2}.
\label{eq:unequal-ry-success}
\end{equation}
After the prescribed correction, every accepted record of nonzero
probability gives $|\Phi^+\rangle$. Hence
$F_{\Phi^+}^{\rm coh}=\mathcal C^{\rm coh}=1$ whenever
$P_{\rm succ}^{\rm coh}>0$. Setting $\delta_A=\delta_B=\delta$
recovers Eq.~\eqref{eq:ryprobe-coherent}.

\section{General DEJMPS conditional operation and ideal limit}
\label{app:dejmps}

In DEJMPS protocol \cite{deutsch1996quantum,zuo2023coherent}, the first input pair is retained, while the second is measured in the computational basis. The accepted records
are $00$ and $11$. We first allow arbitrary coherent
imperfections in the local gates, keeping the measurements
ideal, and then recover the error free operation.

\begingroup
\renewcommand{\thefigure}{AB.1}
\begin{figure}
    \centering
    \includegraphics[width=1\linewidth]{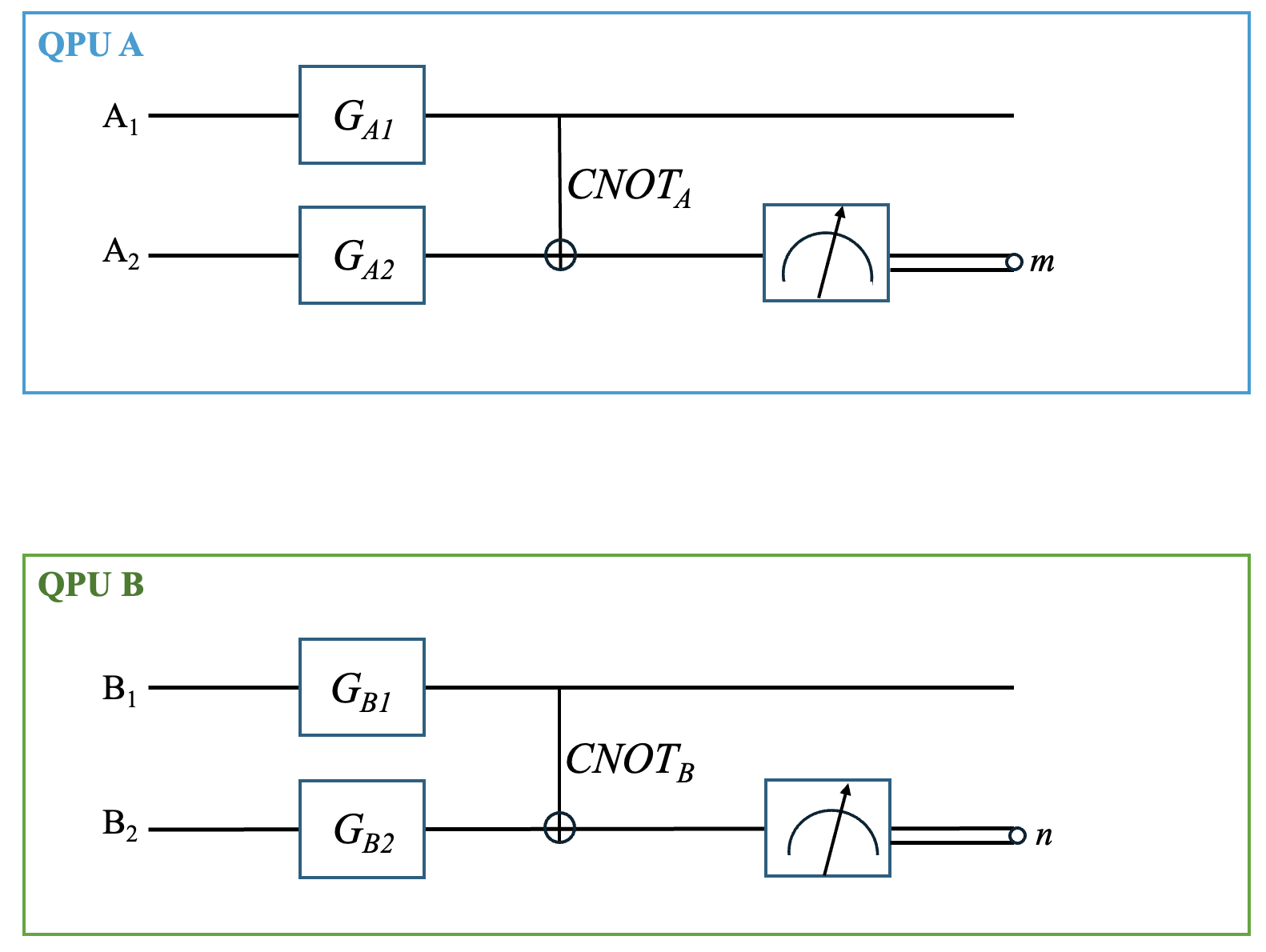}
    \caption{DEJMPS distillation circuit for two shared
    entangled pairs, $(A_1,B_1)$ and $(A_2,B_2)$ adapted from Refs.~\cite{zuo2023coherent,deutsch1996quantum}.
    Each party applies local rotations $G_{j1},G_{j2}$,
    followed by a $CNOT_j$ with qubit $j_1$ controlling
    $j_2$. Computational basis measurements of $A_2$ and
    $B_2$ give outcomes $m$ and $n$. The pair $(A_1,B_1)$
    is retained when $m=n$. The gate symbols denote the
    implemented unitaries }
    \label{fig:AB-dejmps-circuit}
\end{figure}
\endgroup

\subsection{Local measurement operators}

Consider two shared entangled pairs, $(A_1,B_1)$ and
$(A_2,B_2)$, distributed between QPU~A and QPU~B (see Figure AB.1).
Alice holds qubits $A_1,A_2$, while Bob holds
$B_1,B_2$. Each party first applies local single qubit
rotations, denoted by $G_{jk}$ for party
$j\in\{A,B\}$ and pair $k\in\{1,2\}$.
A local CNOT $CNOT_{j}$ then couples the two qubits,
with $j_1$ as the control and $j_2$ as the target.
The target qubits $A_2$ and $B_2$ are measured in the
computational basis, giving outcomes $m,n\in\{0,1\}$, respectively.
The remaining pair $(A_1,B_1)$ is retained when the
outcomes coincide, $m=n$, as required by the DEJMPS
acceptance rule \cite{deutsch1996quantum,zuo2023coherent}. Here, $G_{jk}$ and $CNOT_j$ denote the
implemented unitary operators, which may differ from
their ideal values due to coherent gate errors. Define:
\begin{equation}
\begin{aligned}
V^D_j &= CNOT_j(G_{j1}\otimes G_{j2}),\\
L_r^{(j)} &= (I\otimes\langle r|)V^D_j,
\qquad r\in\{0,1\}.
\end{aligned}
\label{eq:B-local-measurement}
\end{equation}
Here, $L_r^{(j)}$ maps the two local input qubits to
the retained qubit, conditioned on the measurement
outcome $r$ at node $j$. For Alice, $r=m$, whereas
for Bob, $r=n$. Unitarity gives:
\begin{equation}
\sum_{r=0}^{1}
\bigl(L_r^{(j)}\bigr)^\dagger L_r^{(j)}
=I_4.
\label{eq:B-local-completeness}
\end{equation}

\subsection{General conditional output}

For the Bell state input combination
$|B_{xz}\rangle_1\otimes|B_{yw}\rangle_2$,
pair~1 consists of $(A_1,B_1)$ and pair~2 consists of
$(A_2,B_2)$, as shown in
Figure~\ref{fig:AB-dejmps-circuit}.
Expanding the two Bell states in the computational basis gives:
\begin{equation}
\begin{aligned}
    |B_{xz}\rangle_1\otimes|B_{yw}\rangle_2
    =\frac12\sum_{u,v=0}^{1}
    &(-1)^{zu+wv}|u,u\oplus x\rangle_{A_1B_1}\\
    &\otimes|v,v\oplus y\rangle_{A_2B_2}.
\end{aligned}
\label{eq:B-input-expansion}
\end{equation}\\
Grouping the qubits by party, each term supplies
$|u,v\rangle_{A_1A_2}$ to Alice and
$|u\oplus x,v\oplus y\rangle_{B_1B_2}$ to Bob. The local measurement operators $L_m^{(A)}$ leaves qubit $A_1$ after outcome
$m$ on $A_2$, while $L_n^{(B)}$ leaves qubit $B_1$
after outcome $n$ on $B_2$. For each computational basis contribution, define:
\begin{equation}
\begin{aligned}
    |h_{mn;uv}^{xy}\rangle
    ={}&
    \left(L_m^{(A)}|u,v\rangle_{A_1A_2}\right)\\
    &\otimes
    \left(
    L_n^{(B)}
    |u\oplus x,v\oplus y\rangle_{B_1B_2}
    \right).
\end{aligned}
\label{eq:B-local-contributions}
\end{equation}
These are generally unnormalized vectors on the remaining
pair $(A_1,B_1)$.

By linearity, the unnormalized conditional output for
measurement record $(m,n)$ is:
\begin{equation}
\begin{aligned}
    |d_{mn}^{xz,yw}\rangle
    =\frac12\Bigl[
       &|h_{mn;00}^{xy}\rangle
       +(-1)^w|h_{mn;01}^{xy}\rangle\\
       &+(-1)^z|h_{mn;10}^{xy}\rangle
       +(-1)^{z+w}|h_{mn;11}^{xy}\rangle
       \Bigr].
\end{aligned}
\label{eq:B-general-conditional-vector}
\end{equation}
The four contributions are added coherently because
they originate from the superpositions within a fixed product of two Bell states. For independent Bell diagonal input pairs with probabilities
$p_{B_{xz}}$ and $q_{B_{yw}}$, respectively, the joint input is a statistical mixture of Bell state input combinations.
The unnormalized state associated with record $(m,n)$ is
therefore:
\begin{equation}
    \widetilde{\rho}_{D,mn}
    =
    \sum_{x,z,y,w=0}^{1}
    p_{B_{xz}}q_{B_{yw}}\,
    |d_{mn}^{xz,yw}\rangle
    \langle d_{mn}^{xz,yw}|.
    \label{eq:B-general-record-state}
\end{equation}
Its probability is
$P_{mn}=\operatorname{Tr}\widetilde{\rho}_{D,mn}$,
and its normalized conditional state is
$\widetilde{\rho}_{D,mn}/P_{mn}$ whenever $0<P_{mn}\leq1$.

The DEJMPS acceptance rule retains $(A_1,B_1)$
for both coincident outcomes, $(m,n)=(0,0)$ and $(1,1)$ \cite{deutsch1996quantum,zuo2023coherent}.
Pooling these accepted records gives:
\begin{equation}
\begin{aligned}
    \widetilde{\rho}_D
       &=\widetilde{\rho}_{D,00}
         +\widetilde{\rho}_{D,11},\\
    P_D&=\operatorname{Tr}\widetilde{\rho}_D,\\
    \rho_D&=\frac{\widetilde{\rho}_D}{P_D},
    \qquad 0<P_D\leq1.
\end{aligned}
\label{eq:B-general-accepted-state}
\end{equation}
Distinct measurement records are added as density
operators, not as amplitudes.

\subsection{Including coherent gate angle errors}

Starting from the ideal DEJMPS rotations of Deutsch
et al.~\cite{deutsch1996quantum}, we introduce coherent
rotation angle errors following the error model described
by Hashim et al.~\cite{hashim2025practical}. For rotations
about the intended $x$ axis, the implemented gates are:
\begin{equation}
\begin{aligned}
G_{jk}&=R_x(\theta_{jk}),\\
\theta_{Ak}&=\frac{\pi}{2}+\delta_{Ak},\\
\theta_{Bk}&=-\frac{\pi}{2}+\delta_{Bk},
\end{aligned}
\label{eq:B-rotation-errors}
\end{equation}\\
where all offsets are signed and can be chosen
independently. Here $\delta_{jk}$ is the signed offset of the single qubit rotation on qubit $k$ at node $j$. We denote the signed CNOT
offset at the same node by $\delta_j$. The two CNOT offsets
$\delta_A$ and $\delta_B$ can be chosen separately. In the
common offset simulation, we set $\delta_A=\delta_B=\delta_g$
and $\delta_{Ak}=\delta_{Bk}=\delta_g$ for $k=1,2$. For the chosen coherent CNOT error model \cite{zhang2022hidden}, the implemented gate is:
\begin{equation}
\begin{aligned}
    \widetilde {CNOT}_j
    &=e^{-i\delta_g CNOT/2}CNOT\\
    &=e^{-i\delta_g/2}|0\rangle\langle0|\otimes I\\
    &\quad+|1\rangle\langle1|
          \otimes R_x(\delta_g)X,
\end{aligned}
\label{eq:B-cnot-errors}
\end{equation}
where $CNOT$ is the ideal CNOT.

To express the local measurement operators explicitly,
define the rotation matrix elements
\cite{hashim2025practical}:
\begin{equation}
\begin{aligned}
    r_\theta(a,b)
    &:=\langle a|R_x(\theta)|b\rangle,\\
    R_x(\theta)
    &=
    \begin{pmatrix}
       \cos(\theta/2)&-i\sin(\theta/2)\\
       -i\sin(\theta/2)&\cos(\theta/2)
    \end{pmatrix}.
\end{aligned}
\label{eq:B-rotation-entries}
\end{equation}
Resolving $\widetilde {CNOT}_j$ into its two control blocks
and using
$R_x(\delta_g)XR_x(\theta_{j2})
=XR_x(\theta_{j2}+\delta_g)$
gives:
\begin{equation}
\begin{aligned}
L_r^{(j)}|s,t\rangle
={}&e^{-i\delta_g/2}\,
r_{\theta_{j1}}(0,s)\,
r_{\theta_{j2}}(r,t)\,|0\rangle\\
&+
r_{\theta_{j1}}(1,s)\,
r_{\theta_{j2}+\delta_g}(r\oplus1,t)\,|1\rangle.
\end{aligned}
\label{eq:B-explicit-local-output}
\end{equation}
Here, $s,t\in\{0,1\}$ label the local input resource and carrier basis states, respectively. The resulting unnormalized state belongs to the retained
qubit $j_1$. Substitution into
Eq.~\eqref{eq:B-general-conditional-vector}
then gives the conditional output for arbitrary values
of the four rotation offsets and the two CNOT offsets
within the specified error model.

For DEJMPS ($q=\mathrm D$), the measurement record in
Eq.~\eqref{eq:noisy_recursive_operation} is $\boldsymbol{r}=(m,n)$. The implemented measurement
operator $\widetilde K_{\mathrm D,\boldsymbol{r}}$ acts on the two shared
input pairs as:
\begin{equation}
\begin{aligned}
&\widetilde K_{\mathrm D,\boldsymbol{r}}
 \bigl(|a,b\rangle_{A_1B_1}\otimes|c,d\rangle_{A_2B_2}\bigr)\\
&\quad =
 \bigl(L^{(A)}_m|a,c\rangle_{A_1A_2}\bigr)
 \otimes
 \bigl(L^{(B)}_n|b,d\rangle_{B_1B_2}\bigr).
\end{aligned}
\label{eq:B-joint-record-operator}
\end{equation}
The local maps are given by Eq.~\eqref{eq:B-explicit-local-output} and already include
the rotation and CNOT gate offsets. The right hand side is
the unnormalized output ket on $(A_1,B_1)$ for record $\boldsymbol{r}$.
Evaluating this expression for all
$a,b,c,d\in\{0,1\}$ gives the 16 columns of the
$4\times16$ operator $\widetilde K_{\mathrm D,\boldsymbol{r}}$.

Writing $K_{mn}\equiv\widetilde K_{\mathrm D,(m,n)}$ for
brevity, the accepted records are $(0,0)$ and $(1,1)$.
For an arbitrary normalized two pair input $\omega_{12}$,
summing the density operators for these two records gives:
\begin{equation}
    \widetilde{\rho}_D
    =\sum_{t=0}^{1}K_{tt}\omega_{12}K_{tt}^{\dagger}.
    \label{eq:B-arbitrary-input}
\end{equation}
For independent Bell diagonal inputs their joint input state is:
\begin{equation}
    \omega_{12}
    =
    \sum_{x,z,y,w=0}^{1}
    p_{B_{xz}}q_{B_{yw}}\,
    \Pi_{xz}^{(1)}\otimes\Pi_{yw}^{(2)},
    \label{eq:B-bell-diagonal-input}
\end{equation} \\Since
\begin{equation}
    K_{tt}
    \bigl(|B_{xz}\rangle_1\otimes|B_{yw}\rangle_2\bigr)
    =|d_{tt}^{xz,yw}\rangle,
\end{equation}
substituting the Bell diagonal input
of Eq.~\eqref{eq:B-bell-diagonal-input} into the accepted map
of Eq.~\eqref{eq:B-arbitrary-input} and using the identity
above gives:
\begin{equation}
\begin{aligned}
    \widetilde{\rho}_D
    =\sum_{x,z,y,w=0}^{1}
    &p_{B_{xz}}q_{B_{yw}}\\
    &\times\sum_{t=0}^{1}
    |d_{tt}^{xz,yw}\rangle
    \langle d_{tt}^{xz,yw}|.
\end{aligned}
\label{eq:B-bell-diagonal-accepted}
\end{equation}
This is the probability weighted accepted state.

In either case, the success probability is
$P_D=\operatorname{Tr}\widetilde{\rho}_D$, and the
normalized output is
$\rho_D=\widetilde{\rho}_D/P_D$ when $0<P_D\leq 1$. When $P_{\mathrm D}>0$, two independently obtained copies
of the normalized output supply the next layer, so that
$\omega_{12}=\rho_{\mathrm D}\otimes\rho_{\mathrm D}$ in Eq.~\eqref{eq:B-arbitrary-input}. This update retains any Bell basis coherences generated at the preceding layer and is the DEJMPS case of
Eq.~\eqref{eq:noisy_recursive_operation}.

\subsection{Error free special case}

To recover ideal DEJMPS~\cite{deutsch1996quantum}, we set $\delta_{g}=0$, i.e. both CNOT offsets to zero, $\delta_A=\delta_B=0$, and set the local rotation offsets to zero, $\delta_{Ak}=\delta_{Bk}=0$ for $k=1,2$. Thus, $\theta_{Ak}=\pi/2$ and $\theta_{Bk}=-\pi/2$ for both input pairs. With these settings, the local measurement map in Eq.~\eqref{eq:B-explicit-local-output} becomes reduces to:\\
\begin{equation}
    L_r^{(j)}|s,t\rangle
    =
    \sum_{a=0}^{1}
    r_{\theta_{j1}}(a,s)\,
    r_{\theta_{j2}}(r\oplus a,t)\,|a\rangle.
    \label{eq:B-ideal-local-output}
\end{equation} \\
Substituting these local vectors into
Eq.~\eqref{eq:B-general-conditional-vector},
with $m=n=t$ for the accepted records, gives:
\begin{equation}
    |d_{tt}^{xz,yw}\rangle
    =
    \begin{cases}
      \displaystyle
      \frac{i^{z+w}(-1)^{wt}}{\sqrt2}
      |B_{x\oplus z,z\oplus w}\rangle,
      &x\oplus z=y\oplus w,\\[4pt]
      0,&\text{otherwise}.
    \end{cases}
    \label{eq:B-ideal-record-vector}
\end{equation}

For each compatible Bell state input combination,
outcomes $00$ and $11$ each occur with probability
$1/2$ and produce the same retained Bell state up to
a global phase. Pooling their unnormalized projectors
therefore gives the ideal DEJMPS accepted operation:
\begin{equation}
\begin{aligned}
    \mathcal{D}_{\mathrm{acc}}
    (\Pi_{xz}\otimes\Pi_{yw})
    &=\sum_{t=0}^{1}
      |d_{tt}^{xz,yw}\rangle
      \langle d_{tt}^{xz,yw}|\\
    &=
    \begin{cases}
      \Pi_{x\oplus z,z\oplus w},
      & x\oplus z=y\oplus w,\\
      0, & \text{otherwise}.
    \end{cases}
\end{aligned}
\label{eq:B-ideal-accepted-map}
\end{equation}
Here, $\Pi_{xz}=|B_{xz}\rangle\langle B_{xz}|$, and
$\mathcal{D}_{\mathrm{acc}}$ includes the ideal local
rotations, bilateral CNOT and acceptance of both
coincident measurement outcomes. Incompatible input
combinations contribute zero to the accepted output.

For independent Bell diagonal inputs with probabilities
$(a,b,c,d)$ and $(e,f,g,h)$ in the order
$(\Phi^+,\Phi^-,\Psi^+,\Psi^-)$, the probability weighted
sum in Section~B.3 consequently reduces to \cite{deutsch1996quantum}:
\begin{equation}
\begin{aligned}
    \widetilde{\rho}_D
    ={}&(ae+dh)\Pi_{\Phi^+}
       +(ah+de)\Pi_{\Phi^-}\\
       &+(bf+cg)\Pi_{\Psi^+}
       +(bg+cf)\Pi_{\Psi^-}.
\end{aligned}
\label{eq:B-dejmps-output}
\end{equation}
Taking the trace gives the success probability:
\begin{equation}
    P_D=(a+d)(e+h)+(b+c)(f+g).
    \label{eq:B-dejmps-success}
\end{equation}
For $0<P_D\leq1$, the normalized output and its fidelity
with the fixed target $|\Phi^+\rangle$ are:
\begin{equation}
    \rho_D=\frac{\widetilde{\rho}_D}{P_D},
    \qquad
    F_{\Phi^+}=\frac{ae+dh}{P_D}.
\end{equation}\\
For an incompatible Bell state input combination, $P_D=0$ and there is no accepted output. Outcomes $01$ and $10$ are discarded, so their conditional states are not used in the cascade. Thus, the general noisy operation of Section~B.3
recovers ideal DEJMPS when all offsets vanish

\section{Proof of the calibrated correspondence}
\label{app:equivalence}

For our Hybrid protocol, we impose the calibration
$\alpha_A=\alpha_B=1/2$,
$\lambda=\nu=\pi/4$, and
$\vartheta_A=\vartheta_B=0\pmod{2\pi}$.
Thus, $|\varphi_T\rangle=|++\rangle$ and
$\eta_0=\eta_1=1$. At this calibration, $\gamma_0=\gamma_1
=e^{i(\theta_{b_A}+\theta_{b_B})}$. This phase is common to
all Bell inputs and all four histories, so we omit it from
the Hybrid output kets throughout this appendix. The Hybrid protocol accepts $S_P=S_C$ and applies:
\begin{equation}
\begin{aligned}
U_{S_P} &= W^*\otimes(WZ^{b_P}),
& b_P &= \frac{1-S_P}{2},\\
W &= \frac{I-i(X+Y+Z)}{2}.
\end{aligned}
\label{eq:C-correction}
\end{equation}
Here $*$ denotes entrywise complex conjugation.
The rightmost operator acts first, so Bob applies
$Z^{b_P}$ before $W$. Any pair of independent Bell diagonal inputs is a
probability weighted mixture of sixteen Bell state input
combinations. Since the unnormalized accepted operations
are linear, it is sufficient to show that they agree on
each projector product $\Pi_{xz}\otimes\Pi_{yw}$.

\subsection{Calibrated interference and acceptance}

The local histories in
Eq.~\eqref{eq:A-unitary-histories} satisfy:
\begin{equation}
\begin{aligned}
H_{00}^{(j)}|+\rangle&=-|1\rangle,
&
H_{01}^{(j)}|+\rangle&=|0\rangle,\\
H_{10}^{(j)}|+\rangle&=|0\rangle,
&
H_{11}^{(j)}|+\rangle&=|1\rangle.
\end{aligned}
\label{eq:C-local-actions}
\end{equation}
Equivalently,
\begin{equation}
H_{pc}^{(j)}|+\rangle
=(-1)^{(1-p)(1-c)}
 |1\oplus p\oplus c\rangle.
\label{eq:C-local-action}
\end{equation}\\
Set $\ell=x\oplus y$ and
$t_{pc}=1\oplus p\oplus c$.
Multiplying Alice's and Bob's history signs (Eq. ~\eqref{eq:A-unitary-joint-history} ) gives:
\begin{equation}
K_{pc}^{xy}|++\rangle
=
(-1)^{x+y+xy+py+cx}
|t_{pc},t_{pc}\oplus\ell\rangle.
\label{eq:C-joint-action}
\end{equation}
All exponents of $(-1)$ may be evaluated modulo two. Define:
\begin{equation}
\begin{aligned}
\sigma'&=(-1)^{z+y}S_P,
&
\tau'&=(-1)^{w+x}S_C,\\
&\sigma'\tau'=(-1)^{x+y+z+w}S_PS_C.
\end{aligned}
\label{eq:C-relative-signs}
\end{equation}

Substitution into the parity class vector in Eq.~\eqref{eqn76_A} gives:
\begin{equation}
\begin{aligned}
|\chi_{S_P,S_C}^{xz,yw}\rangle
={}&\frac{(-1)^{x+y+xy}}4
\Big[
(1+\sigma'\tau')|1,1\oplus\ell\rangle\\
&\hspace{25mm}
+(\sigma'+\tau')|0,\ell\rangle
\Big]\\
={}&\frac{(-1)^{x+y+xy}}4(1+\sigma'\tau')
\Big[
|1,1\oplus\ell\rangle
+\tau'|0,\ell\rangle
\Big],
\end{aligned}
\label{eq:C-factorized-class-vector}
\end{equation}
where $\sigma'+\tau'=\tau'(1+\sigma'\tau')$ because $\sigma',\tau'\in\{\pm1\}$.  This groups histories $00,11$ and $01,10$,
respectively, which produce the same target basis
states.

The two target basis states are orthogonal, so
\begin{equation}
\begin{aligned}
P(S_P,S_C\mid xz,yw)
&=\left\|\chi_{S_P,S_C}^{xz,yw}\right\|^2\\
&=\frac{|1+\sigma'\tau'|^2}{8}
=\frac{1+\sigma'\tau'}{4}.
\end{aligned}
\label{eq:C-class-probability}
\end{equation} \\
Hence a parity class is nonzero if and only if:
\begin{equation}
S_PS_C=(-1)^{x\oplus z\oplus y\oplus w}.
\label{eq:C-selection-rule}
\end{equation}
This condition follows from interference before
the acceptance rule is imposed. Combining Eq.~\eqref{eq:C-selection-rule} with
$S_P=S_C$ gives:
\begin{equation}
x\oplus z=y\oplus w.
\label{eq:C-accepted-inputs}
\end{equation}
For a compatible Bell state input combination, the classes
$(S_P,S_C)=(+1,+1)$ and $(-1,-1)$ each have
probability $1/2$.
Each contains four raw records of probability $1/8$,
as follows from Eq.~\eqref{eq:A-raw-class-relation}.
The total acceptance probability is therefore one.
For an incompatible sector, all nonzero records
belong to the opposite parity classes and are rejected.

\subsection{Fixed corrections and the accepted map}

For a nonzero accepted class, define:
\begin{equation}
m=x\oplus w\oplus b_P.
\end{equation}\\
Since $\tau'=(-1)^{w+x}S_C=(-1)^{w+x+b_P}=(-1)^m$ in that class,
Eq.~\eqref{eq:C-factorized-class-vector} implies, upto a global phase, 
\begin{equation}
|\chi_{S_P,S_P}^{xz,yw}\rangle
=
\frac{1}{\sqrt{2}}|B_{\ell m}\rangle
\qquad
\
\label{eq:C-uncorrected-class}
\end{equation}\\
The identity, upto a global phase, 
\begin{equation}
(I\otimes Z^{b_P})|B_{\ell m}\rangle
= |B_{\ell,m\oplus b_P}\rangle
\label{eq:C-phase-correction}
\end{equation}
aligns the two accepted parity classes.
For the remaining Clifford correction \cite{wang2025local},
\begin{equation}
WXW^\dagger=Y,\qquad
WZW^\dagger=X,\qquad
(W^*\otimes W)|\Phi^+\rangle=|\Phi^+\rangle.
\end{equation}
Using $|B_{\ell m}\rangle=(I\otimes X^\ell Z^m)|\Phi^+\rangle$ \cite{wang2025local},
these identities give, upto a global phase, 
\begin{equation}
(W^*\otimes W)|B_{\ell m}\rangle
= |B_{\ell\oplus m,\ell}\rangle.
\label{eq:C-clifford-action}
\end{equation}\\
That is, the correction $W^*\otimes W$ maps the label pair $(a,b)$ to $(a\oplus b,a)$. Thus, using $\ell=x\oplus y$, we obtain, upto a global phase:
\begin{equation}
\begin{aligned}
U_{S_P}|\chi_{S_P,S_P}^{xz,yw}\rangle
&= \frac{1}{\sqrt{2}}
  |B_{\ell\oplus(x\oplus w),\,\ell}\rangle \\
&= \frac{1}{\sqrt{2}}
  |B_{y\oplus w,\,x\oplus y}\rangle \\
&= \frac{1}{\sqrt{2}}
  |B_{x\oplus z,\,z\oplus w}\rangle .
\end{aligned}
\label{eq:C-corrected-class}
\end{equation}
For the last line, the accepted input condition
$x\oplus z=y\oplus w$ in Eq.~\eqref{eq:C-accepted-inputs}
also gives $x\oplus y=z\oplus w$ by taking the XOR of both
sides with $y\oplus z$.

Adding the projectors for the two accepted parity classes gives the accepted output of the Hybrid protocol:
\begin{equation}
\begin{aligned}
\mathcal H_{\mathrm{acc}}
(\Pi_{xz}\otimes\Pi_{yw})
&=
\sum_{S_P=\pm1}
U_{S_P}
|\chi_{S_P,S_P}^{xz,yw}\rangle
\langle\chi_{S_P,S_P}^{xz,yw}|
U_{S_P}^{\dagger}\\
&=
\begin{cases}
\Pi_{x\oplus z,z\oplus w},
& x\oplus z=y\oplus w,\\
0, & \text{otherwise}.
\end{cases}
\end{aligned}
\label{eq:C-hybrid-sector-map}
\end{equation}
Here $\mathcal H_{\mathrm{acc}}$ includes the fixed
local target preparation and the output corrections.

\subsection{Equality for Bell diagonal resources}

Under the stated ideal calibration and fixed corrections,
Eqs.~\eqref{eq:C-hybrid-sector-map}
and~\eqref{eq:B-ideal-accepted-map} give identical
unnormalized accepted outputs for every Bell state input
combination. Independent Bell diagonal resources have
the joint state:
\begin{equation}
    \rho_P\otimes\rho_C
    =
    \sum_{x,z,y,w=0}^{1}
    p_{B_{xz}}q_{B_{yw}}\,
    \Pi_{xz}\otimes\Pi_{yw}.
    \label{eq:C-resource-expansion}
\end{equation}
For the DEJMPS comparison, let the same density operators
$\rho_P$ and $\rho_C$ describe its first and second
input pairs, respectively. Since both unnormalized
accepted operations are linear, their equality on
each projector product implies:
\begin{equation}
\begin{aligned}
    \mathcal H_{\mathrm{acc}}(\rho_P\otimes\rho_C)
    &=
    \mathcal D_{\mathrm{acc}}(\rho_P\otimes\rho_C)\\
    &=\widetilde{\rho}_{\mathrm{acc}}.
\end{aligned}
\label{eq:C-map-equivalence}
\end{equation}
The common unnormalized state is given by
Eq.~\eqref{eq:B-dejmps-output}, equivalently
Eq.~\eqref{eq:correspondence_accepted_state}.
Taking its trace gives the same success probability
for both protocols, as stated in
Eq.~\eqref{eq:correspondence_probability}.
Whenever this probability is nonzero, normalization
gives the same accepted density matrix and hence
the same fixed-target fidelity in
Eq.~\eqref{eq:31}.

This equality concerns the pooled accepted output. Hybrid accepts
eight raw records grouped into two parity classes,
whereas DEJMPS accepts the two records $00$ and $11$.
Within each protocol, the unnormalized density
operators of accepted records are summed before
normalization. Different Bell state input combinations
are likewise combined with their classical population
weights, rather than as amplitudes. The result therefore
establishes the calibrated correspondence for independent
Bell diagonal inputs.

\section{SCGA-CP error model}
\label{app:coherent_error_derivation}

This appendix explains the error model in
Table~\ref{tab:coherent_gate_errors} and
Sec.~\ref{sec:coherent_error_model}, and their
inclusion in the accepted operation.
All angles are in radians.
Gate offsets $\delta_g$ and control phase offsets
$\epsilon_Q$ describe distinct errors.
In the common offset scenario, both equal $\delta$
at enabled locations, and remain
fixed throughout each cascade.

\subsection{Single qubit gate errors}
\label{appD:single_qubit_gates}

For a real unit vector $\widehat{\mathbf n}$,
the standard rotation operator is
\cite{hashim2025practical}:
\begin{equation}
\begin{aligned}
R_{\widehat{\mathbf n}}(\theta)
&=e^{-i\theta\widehat{\mathbf n}
       \cdot\boldsymbol{\sigma}/2}\\
&=\cos(\theta/2)I
-i\sin(\theta/2)
 \widehat{\mathbf n}\cdot\boldsymbol{\sigma},
\end{aligned}
\label{eq:rotation_definition}
\end{equation}
where $\boldsymbol{\sigma}=(X,Y,Z)$. Following the gate error model in \cite{hashim2025practical}, we write the faulty gate as:
\begin{equation}
\widetilde{G}=R_{\widehat{\mathbf n}_G}(\delta_g)G,
\end{equation}
where $G$ is the ideal gate and $\delta_g$ is the rotation
error about its specified axis $\widehat{\mathbf n}_G$. Since rotations about the same axis commute:
\begin{equation}
R_{\widehat{\mathbf n}}(\delta_g)
R_{\widehat{\mathbf n}}(\theta_G)
=R_{\widehat{\mathbf n}}(\theta_G+\delta_g).
\label{eq:appD_angle_addition}
\end{equation}
Thus, $\delta_g$ is an additive signed offset seen in gate errors in Table~\ref{tab:coherent_gate_errors}. 

 The entries in Table~\ref{tab:coherent_gate_errors}
follow directly from this rule in Eq. ~\eqref{eq:appD_angle_addition} and the identities \cite{hashim2025practical}:
\begin{equation}
\begin{aligned}
X&=iR_x(\pi),
& Z&=iR_z(\pi)\\
\end{aligned}
\end{equation}\\
For $W=[I-i(X+Y+Z)]/2$, using
Eq.~\eqref{eq:rotation_definition} gives:
\begin{equation}
\begin{aligned}
\widehat{\mathbf n}_W
&=\frac{(1,1,1)}{\sqrt3},
& W&=R_{\widehat{\mathbf n}_W}(2\pi/3),\\
\widehat{\mathbf n}_{W^*}
&=\frac{(-1,1,-1)}{\sqrt3},
& W^*&=R_{\widehat{\mathbf n}_{W^*}}(2\pi/3)
\end{aligned}
\label{eq:correction_rotation_axes}
\end{equation}\\Their implemented angles are therefore
$2\pi/3+\delta_g$ about the respective axes.

\subsection{Coherent CNOT error}
\label{appD:cnot_error}

Let $P_b=|b\rangle\langle b|$, $b\in\{0,1\}$and
$C=P_0\otimes I+P_1\otimes X$, with the first
qubit acting as control.
We use the direct CNOT error model in
\cite{zhang2022hidden}:
\begin{equation}
\widetilde {CNOT}(\delta_g)
=e^{-i\delta_g {CNOT}/2}{CNOT}.
\label{eq:appD_cnot_hamiltonian_error}
\end{equation}
Resolving the exponential into its two control
blocks and multiplying by $C$ gives \cite{zhang2022hidden}:
\begin{equation}
\begin{aligned}
\widetilde {CNOT}(\delta_g)
={}&e^{-i\delta_g/2}P_0\otimes I\\
&+P_1\otimes R_x(\delta_g)X.
\end{aligned}
\label{eq:coherent_cnot_error}
\end{equation}
Thus, the control $1$ branch receives an
additional target rotation, while the control $0$
branch acquires phase $e^{-i\delta_g/2}$.
This branch dependent phase cannot be removed
as a global phase of the complete gate.

\subsection{Local control phase errors}
\label{appD:control_phase_motivation}
\label{appD:local_control_phases}

Relative phases affect interference between
coherently controlled channels
\cite{oi2003interference}.
Experimental phase fluctuations and systematic
phase shifts that lead to phase errors (about 0.3 rad) are discussed in channel
interferometers
\cite{pang2023experimental}
and optical quantum switches
\cite{procopio2015experimental}.
Phase stability is also addressed in
Ref.~\cite{antesberger2024higher}.
These observations motivate a phase sensitivity
study.

We model a relative phase offset of each local
control by the coherent $Z$ rotation error
$E_Q(\epsilon_Q)=R_z^{(Q)}(\epsilon_Q)$, using the
standard unitary error description
\cite{hashim2025practical}:
\begin{equation}
R_z(\epsilon)
=e^{-i\epsilon/2}
\begin{pmatrix}
1&0\\
0&e^{i\epsilon}
\end{pmatrix}.
\label{eq:control_phase_matrix}
\end{equation}
To explain the action of the phase offset, consider a
control initially in
$|\psi_{\mathrm{ctrl}}\rangle=a_0|0\rangle+a_1|1\rangle$, with
$|a_0|^2+|a_1|^2=1$, and an normalized target state
$|\psi\rangle$. The control states $|0\rangle$ and
$|1\rangle$ select the unitary histories $U_0$ and $U_1$,
respectively. The joint controlled operation is:
\begin{equation}
\begin{aligned}
U_{\mathrm{ctrl}}=|0\rangle\langle0|\otimes U_0
 +|1\rangle\langle1|\otimes U_1.
\end{aligned}
\end{equation}

By linearity, the state before the control phase offset is:
\begin{equation}
\begin{aligned}
|\Psi\rangle
&=U_{\mathrm{ctrl}}\bigl(|\psi_{\mathrm{ctrl}}\rangle\otimes|\psi\rangle\bigr)\\
&=a_0|0\rangle|\psi_0\rangle
 +a_1|1\rangle|\psi_1\rangle,
\end{aligned}
\end{equation}\\
where $|\psi_0\rangle = U_0|\psi\rangle$ and
$|\psi_1\rangle = U_1|\psi\rangle$ are the target states
for control values $0$ and $1$, respectively. These target states describe the two controlled
alternatives and need not be orthogonal.
Applying $R_z(\epsilon)$ to the control then gives:
\begin{equation}
\begin{aligned}
&(R_z(\epsilon)\otimes I)|\Psi\rangle\\
&\quad=e^{-i\epsilon/2}
\Bigl[
a_0|0\rangle|\psi_0\rangle
+a_1e^{i\epsilon}|1\rangle|\psi_1\rangle
\Bigr].
\end{aligned}
\label{eq:appD_relative_control_phase}
\end{equation}
Apart from the common prefactor, the operation
adds relative phase $\epsilon$ between the
two paths or order histories. For $|s\rangle_X=(|0\rangle+s|1\rangle)/\sqrt2$,
$s=\pm1$, the corresponding measurement amplitude is:
\begin{equation}
{}_X\langle s|R_z(\epsilon)
=\frac{e^{-i\epsilon/2}}{\sqrt2}
\bigl(\langle0|+s e^{i\epsilon}\langle1|\bigr).
\label{eq:appD_phase_readout}
\end{equation}
Each offset is applied once per local control,
immediately before its ideal $X$ basis measurement.

\subsection{Distributed control phases}
\label{appD:distributed_control_phases}

For the Hybrid control register
$\mathcal Q=(P_A,P_B,C_A,C_B)$, the combined
control phase operation is:
\begin{equation}
\begin{aligned}
E_{\mathrm H}
={}&R_z^{(P_A)}(\epsilon_{P_A})
 \otimes R_z^{(P_B)}(\epsilon_{P_B})
\\
&\otimes R_z^{(C_A)}(\epsilon_{C_A})
 \otimes R_z^{(C_B)}(\epsilon_{C_B}).
\end{aligned}
\label{eq:hybrid_control_phase_operator}
\end{equation}
ZHK has only the order control pair, giving:
\begin{equation}
E_{\mathrm Z}
=
R_z^{(C_A)}(\epsilon_{C_A})
\otimes R_z^{(C_B)}(\epsilon_{C_B}).
\label{eq:zhk_control_phase_operator}
\end{equation}
Each local control receives its offset once, immediately
before its ideal $X$ basis measurement. In Hybrid, the
order control at each node is shared by both paths;
its offset is therefore not applied separately to each
path. The configured vacuum phases remain unchanged.

We use the Bell state convention in Eq. ~\eqref{eq:binary-bell-states} or ~\eqref{eq:A-bell-convention} and the computational basis action:
\begin{equation}
R_z(\theta)|b\rangle
=
e^{-i(-1)^b\theta/2}|b\rangle,
\qquad b\in\{0,1\}.
\label{eq:02}
\end{equation}
Defining $\omega_x=\epsilon_A+(-1)^x\epsilon_B$,
Eqs.~\eqref{eq:binary-bell-states}
and~\eqref{eq:02} give:
\begin{equation}
\begin{aligned}
&[R_z(\epsilon_A)\otimes R_z(\epsilon_B)]|B_{xz}\rangle
\\
&\quad=
\frac{1}{\sqrt2}\Bigl[
e^{-i\omega_x/2}|0,x\rangle
+(-1)^z e^{i\omega_x/2}|1,1\oplus x\rangle
\Bigr].
\end{aligned}
\label{eq:appD_bell_component_phases}
\end{equation}\\
Factoring out the common phase $e^{-i\omega_x/2}$ in
Eq.~\eqref{eq:appD_bell_component_phases} shows that the second Bell component acquires
an additional phase $e^{i\omega_x}$ relative to the first.
For the path pair $|B_{xz}\rangle$, setting
$(\epsilon_A,\epsilon_B)=(\epsilon_{P_A},\epsilon_{P_B})$ gives
$\phi_x=\epsilon_{P_A}+(-1)^x\epsilon_{P_B}$.
For the order pair $|B_{yw}\rangle$, the first Bell label
is $y$, so setting
$(\epsilon_A,\epsilon_B)=(\epsilon_{C_A},\epsilon_{C_B})$ gives
$\psi_y=\epsilon_{C_A}+(-1)^y\epsilon_{C_B}$.
These are the relative phase angles used in Eq.~\eqref{eq:distributed_control_phases}. When the two local offsets are equal,
$\epsilon_A=\epsilon_B=\epsilon$, we have
$\omega_0=2\epsilon$ and $\omega_1=0$.
The operation consequently mixes $\Phi^+$ and
$\Phi^-$, while leaving $\Psi^\pm$ unchanged.

\subsubsection*{Conditional Hybrid output for fixed Bell inputs}
\leavevmode\par

For a fixed Bell input combination $(xz,yw)$, the control
state associated with the Hybrid history $(p,c)$ in in Eq.~\eqref{eq:ideal-joint-state} is:
\begin{equation}
\begin{aligned}
|\mathrm{ctrl}^{xy}_{pc}\rangle
:= |p,p\oplus x\rangle_P \otimes |c,c\oplus y\rangle_C,
\qquad p,c\in\{0,1\}.
\end{aligned}
\label{EqD4}
\end{equation}\\
The computational basis phases in
Eq.~\eqref{eq:appD_bell_component_phases} give the first line below. Since $p,c\in\{0,1\}$, we use $(-1)^b=1-2b$ for each bit to separate the common phase from the history dependent phase:
\begin{equation}
\begin{aligned}
E_{\mathrm H}|\mathrm{ctrl}^{xy}_{pc}\rangle
&=
e^{-\frac{i}{2}[(-1)^p\phi_x+(-1)^c\psi_y]}
|\mathrm{ctrl}^{xy}_{pc}\rangle
\\
&=
e^{-\frac{i}{2}[(1-2p)\phi_x+(1-2c)\psi_y]}
|\mathrm{ctrl}^{xy}_{pc}\rangle
\\
&=
e^{-i(\phi_x+\psi_y)/2}
e^{i(p\phi_x+c\psi_y)}
|\mathrm{ctrl}^{xy}_{pc}\rangle.
\end{aligned}
\label{eq:appD_history_phase}
\end{equation}

The first factor is common to all four histories,
whereas the second changes their relative phases. For a measurement record
$\boldsymbol{s}=(s_{P_A},s_{P_B},s_{C_A},s_{C_B})$,
each $X$-basis overlap is
${}_X\langle s|b\rangle=s^b/\sqrt2$.
Consequently, the four control projection gives:
\begin{equation}
\begin{aligned}
{}_X\langle\boldsymbol{s}|\mathrm{ctrl}^{xy}_{pc}\rangle
&=
\frac{
s_{P_A}^{p}s_{P_B}^{p\oplus x}
s_{C_A}^{c}s_{C_B}^{c\oplus y}
}{4}
\\
&=
\frac{s_{P_B}^{x}s_{C_B}^{y}}{4}
S_P^pS_C^c.
\end{aligned}
\label{eq:appD_record_overlap}
\end{equation}\\
The premeasurement state in Eq.~\eqref{eq:ideal-joint-state}
assigns the coefficient
$\gamma_x(-1)^{zp+wc}\eta_x^p/2$ to history $(p,c)$.
Combining this coefficient with the control rotation in
Eq.~\eqref{eq:appD_history_phase} and the measurement overlap
in Eq.~\eqref{eq:appD_record_overlap}, we obtain the phase factor:
\[
\zeta_{\boldsymbol{s}}^{xy}
=
\gamma_x\,s_{P_B}^{x}s_{C_B}^{y}
e^{-i(\phi_x+\psi_y)/2}.
\]
This factor is common to the four histories for a fixed Bell
input and raw record, so it can be taken outside the history
sum. The unnormalized target ket for record $\boldsymbol{s}$ is:
\begin{equation}
\begin{aligned}
|\chi_{\boldsymbol{s}}^{xz,yw}(\boldsymbol{\epsilon})\rangle
&= \frac{\zeta_{\boldsymbol{s}}^{xy}}{8}
   \sum_{p,c=0}^{1}(\sigma\eta_x)^p\tau^c \\
&\quad \times e^{i(p\phi_x+c\psi_y)}
   K_{pc}^{xy}|\phi_T\rangle .
\end{aligned}
\label{eq:appD_phase_offset_history_sum}
\end{equation}
Here $\boldsymbol{\epsilon}$ denotes the four local control
phase offsets. Expanding the four histories gives:
\begin{equation}
\begin{aligned}
|\chi_{\boldsymbol{s}}^{xz,yw}(\boldsymbol{\epsilon})\rangle
&= \frac{\zeta_{\boldsymbol{s}}^{xy}}{8}
   \Bigl[K_{00}^{xy}+\tau e^{i\psi_y}K_{01}^{xy}\\
&\quad +\sigma\eta_x e^{i\phi_x}K_{10}^{xy}\\
&\quad +\sigma\tau\eta_x e^{i(\phi_x+\psi_y)}K_{11}^{xy}
   \Bigr]|\phi_T\rangle .
\end{aligned}
\label{eq:raw_record_control_phase_offsets}
\end{equation}

If gate angle offsets are also present, the
histories $K_{pc}^{xy}$ are constructed from the implemented
gates in Table~\ref{tab:coherent_gate_errors}. For a fixed Bell input, $\zeta_{\boldsymbol{s}}^{xy}$ cancels from the density matrix. For a coherent superposition of Bell
inputs, it can differ between components contributing to the
same record. The cascade therefore uses the phase consistent
record operator of Appendix~A.4. The $K_{10}^{xy}$ and $K_{11}^{xy}$ terms share the path
factor:
\begin{equation}
\begin{aligned}
\eta_x e^{i\phi_x}
&= e^{i[\vartheta_A+(-1)^x\vartheta_B]}
   e^{i[\epsilon_{P_A}+(-1)^x\epsilon_{P_B}]}\\
&= e^{i[(\vartheta_A+\epsilon_{P_A})
       +(-1)^x(\vartheta_B+\epsilon_{P_B})]} .
\end{aligned}
\label{eq-offset}
\end{equation}
The $K_{11}^{xy}$ term also carries the order factor:
\begin{equation}
\eta_x e^{i(\phi_x+\psi_y)}
= \bigl(\eta_x e^{i\phi_x}\bigr)e^{i\psi_y}.
\label{eq-offset-path-order}
\end{equation}
An order control offset changes the relative phase of the
$c=1$ histories ($K_{01}^{xy}$ and $K_{11}^{xy}$), whereas
a vacuum phase shift changes that of the $p=1$ histories
($K_{10}^{xy}$ and $K_{11}^{xy}$). The two changes are
therefore not equivalent in general.

\subsection{Applying the errors}
\label{app:applying_errors}

We replace each ideal gate by its faulty matrix in
Table~2, using the error models derived in
Sections~D.1--D.4. Within each quantum switch, the
same faulty gate matrices are used in both orders. The CNOT error includes both the phase on the control $0$
branch and the target rotation on the control $1$
branch. Each control phase offset $R_z(\epsilon_Q)$ is
applied once, immediately before that control's
ideal $X$ basis measurement. The Hybrid's order control
at each party is shared by the two paths, so its
offset is not applied separately to each path. Zero offsets may recover the ideal protocol.

\section{ZHK entanglement distillation protocol under SCGA-CP error model}
\label{app:zhk-instrument}

Here we construct the measurement operator $\widetilde{K}_{\mathrm{Z},r}$
used in Eq.~\eqref{eq:noisy_recursive_operation} for an accepted record $r$ of the ZHK protocol~\cite{zuo2023coherent}. ZHK is a four input entangled pair EDP; for each entangled pair $\chi_i$, $s_{ij}\in\{0,1\}$ labels the computational basis state of its qubit at node $j\in\{A,B\}$. Let $D_1$ and $D_2$ denote the two DEJMPS operations.
The index $k\in\{1,2\}$ labels the operation $D_k$, not its
position in the chosen order. Figure~\ref{fig:zhk-local-order-histories} shows the two local histories coherently controlled by the shared pair $\chi_0$. At each node, the control state $|0\rangle$ selects $D_1$ followed by $D_2$, whereas $|1\rangle$ selects the reverse order. The initial carrier is $\chi_3$, while $\chi_2$ and $\chi_1$ are the resource pairs for $D_1$ and $D_2$, respectively,
regardless of their order. Each step measures the current
carrier and retains the resource pair as its output.
We assume ideal routing to a common output register in both histories and use the gate and control offsets specified in Table~2 and Appendix~D.

\setcounter{figure}{0}
\renewcommand{\thefigure}{AE.\arabic{figure}}

\begin{figure}
    \centering
    \includegraphics[width=1\linewidth]{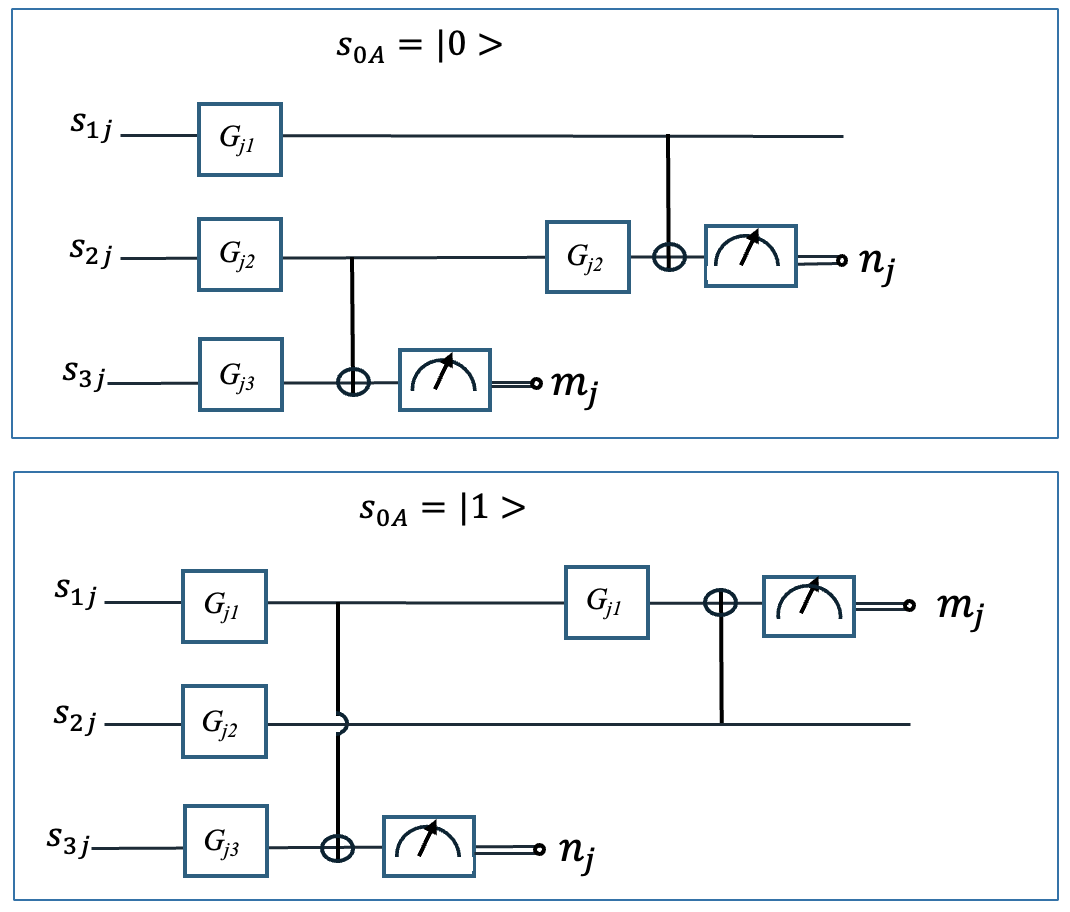}
\caption{Local order histories of the ZHK protocol at node
$j\in\{A,B\}$, drawn separately based on the circuit in
Fig.~4 of Zuo et al.~\cite{zuo2023coherent}.
(a) For $s_{0j}=0$, step $D_1$ is followed by $D_2$, and
wire $1_j$ is retained.
(b) For $s_{0j}=1$, step $D_2$ is followed by $D_1$, and
wire $2_j$ is retained. In both panels, $m_j$ and $n_j$
denote the measurement outcomes of $D_1$ and $D_2$,
respectively. The surviving qubit is routed to the same
output register $O_j$ in both histories; this ideal routing
is not shown.}
\label{fig:zhk-local-order-histories}
\end{figure}

\subsection{Two local order histories}

For party $j$ and step $k$, write
$L_r^{(j,k)}$ for the DEJMPS operator of Eq.~\eqref{eq:B-local-measurement}
\cite{deutsch1996quantum}, with outcome $r\in\{{m_j},{n_j}\}$.
Its input order is (\emph{resource}, \emph{carrier}). Define:
\begin{equation}
  \ell_r^{(j,k)}(a;s,t)
  :=\langle a|L_r^{(j,k)}|s,t\rangle .
  \label{eq:zhke-local-entry}
\end{equation}
This is the coefficient of $|a\rangle$ on the right hand side of
Eq.~\eqref{eq:B-explicit-local-output}. It already includes the two local gate rotation errors and
the CNOT errors of Eqs.~\eqref{eq:B-rotation-errors}--~\eqref{eq:B-cnot-errors}. Let $m_j$ label the result of $D_1$ and $n_j$ that of $D_2$, regardless of which step is performed first. For local input bits $\mathbf{s_j}=(s_{1j},s_{2j},s_{3j})$ in pair order $(\chi_1,\chi_2,\chi_3)$. For a fixed order $s_{0j}$, corresponding to $\chi_0$, and measurement outcomes $m_j$ of $D_1$ and $n_j$ of $D_2$, the ket $H^{(j)}_{s_{0j};{m_j}{n_j}}|\mathbf{s}\rangle$ is the
unnormalized state of the surviving qubit at node $j$ after both steps. Its explicit form for each order is:
\begin{equation}
\begin{aligned}
 H^{(j)}_{0;{m_j}{n_j}}|\mathbf{s_j}\rangle
 &= L_{n_j}^{(j,2)}
    \Bigl(|s_{1j}\rangle \otimes
          L_{m_j}^{(j,1)}|s_{2j},s_{3j}\rangle\Bigr),\\
 H^{(j)}_{1;{m_j}{n_j}}|\mathbf{s_j}\rangle
 &= L_{m_j}^{(j,1)}
    \Bigl(|s_{2j}\rangle \otimes
          L_{n_j}^{(j,2)}|s_{1j},s_{3j}\rangle\Bigr).
\end{aligned}
\label{eq:ZHKeqn1}
\end{equation} 

In each line, the inner operator produces the intermediate carrier; the outer operator combines it with the remaining \emph{resource} qubit. Expanding the final ket in the computational basis gives:
\begin{equation}
\begin{aligned}
 H^{(j)}_{s_{0j};{m_j}{n_j}}|\mathbf{s_j}\rangle
 = \sum_{a=0}^{1} H^{(j)}_{s_{0j};{m_j}{n_j}}[a;\mathbf{s_j}]\,|a\rangle,
 \qquad
\\ H^{(j)}_{s_{0j};{m_j}{n_j}}[a;\mathbf{s_j}]
 := \langle a|H^{(j)}_{s_{0j};{m_j}{n_j}}|\mathbf{s_j}\rangle .
\end{aligned}
\label{eq:ZHKeqn2}
\end{equation}
Inserting $I=\sum_{u=0}^{1}|u\rangle\langle u|$ on the
unmeasured intermediate carrier then gives the matrix elements
of the two $2\times 8$ local operators:
\begin{align}
 H_{0;{m_j}{n_j}}^{(j)}[a;\mathbf{s_j}]
 &=\sum_{u=0}^1
   \ell_{n_j}^{(j,2)}(a;s_{1j},u)\,
   \ell_{m_j}^{(j,1)}(u;s_{2j},s_{3j}),
   \label{eq:zhke-history-zero}\\
 H_{1;{m_j}{n_j}}^{(j)}[a;\mathbf{s_j}]
 &=\sum_{u=0}^1
   \ell_{m_j}^{(j,1)}(a;s_{2j},u)\,
   \ell_{n_j}^{(j,2)}(u;s_{1j},s_{3j}).
   \label{eq:zhke-history-one}
\end{align}

In short, in both histories, wire $3_j$ holds the initial carrier.
For $s_{0j}=0$, wire $2_j$ serves as the carrier for the
second step and wire $1_j$ holds the final output.
For $s_{0j}=1$, wire $1_j$ serves as the carrier for the
second step and wire $2_j$ holds the final output
(Fig.~\ref{fig:zhk-local-order-histories}).

\subsection{Distributed control and accepted records}

Write the raw measurement record as
$\boldsymbol r=(m_A,m_B,n_A,n_B,h_A,h_B)$, where $m_j$ and
$n_j$ are the outcomes of $D_1$ and $D_2$ at node $j$, and
$h_j=0$ or $1$ denotes the $+$ or $-$ control outcome,
respectively. We accept a record only when Alice and Bob agree
in all three measurements. The eight accepted records therefore
form the set:\\
\begin{equation}
\label{eq:zhk-accepted-records}
\mathcal{A}_{\mathrm{ZHK}}
= \bigl\{(M,M,N,N,h,h) \mid M,N,h \in \{0,1\}\bigr\}.
\end{equation}
As for the DEJMPS record operator in
Eq.~\eqref{eq:B-joint-record-operator}, we specify the
joint operator by its action on each input basis ket. Writing the input in pair order gives:
\begin{equation}
\begin{aligned}
 &G^{{m_A}{n_A}{m_B}{n_B}}_{s_{0A} s_{0B}}
 |s_{1A}s_{1B},\,s_{2A}s_{2B},\,s_{3A}s_{3B}\rangle\\
 &\quad =
 \bigl(H^{(A)}_{s_{0A};{m_A}{n_A}}|\mathbf{s}_A\rangle\bigr)
 \otimes
 \bigl(H^{(B)}_{s_{0B};{m_B}{n_B}}|\mathbf{s}_B\rangle\bigr).
\end{aligned}
\label{eq:zhk3}
\end{equation}
The two factors are the unnormalized surviving qubit kets at
Alice and Bob, respectively, for this basis input. Taking the
inner product with $\langle a_A,a_B|$
gives the matrix elements:
\begin{equation}
\begin{aligned}
 &\langle a_A,a_B|G_{s_{0A} s_{0B}}^{{m_A}{n_A}{m_B}{n_B}}
       |s_{1A}s_{1B},s_{2A}s_{2B},s_{3A}s_{3B}\rangle\\
 &\qquad =
 H_{s_{0A};{m_A}{n_A}}^{(A)}[a_A;\mathbf{s}_A]\,
 H_{s_{0B};{m_B}{n_B}}^{(B)}[a_B;\mathbf{s}_B].
\end{aligned}
\label{eq:zhke-bilateral}
\end{equation}\\
The subscripts of $G_{s_{0A}s_{0B}}$ label the local gate orders
in the computational basis. Thus, $G_{00}$ and $G_{11}$ describe
equal local orders ($s_{0A}=s_{0B}$), whereas $G_{01}$ and
$G_{10}$ describe opposite local orders ($s_{0A}\ne s_{0B}$).
By contrast, $h_A$ and $h_B$ label the outcomes of the subsequent
$X$-basis measurements. Even when $h_A=h_B$, an accepted record
can contain contributions from $G_{01}$ and $G_{10}$.

Let $E_{\mathrm Z}$ be the two control phase operator in
Eq.~\eqref{eq:zhk_control_phase_operator}, applied once immediately before the $X$ measurements.
For an arbitrary six qubit data ket $|\xi\rangle$, projection of the
control gives the accepted record operator:
\begin{equation}
\begin{aligned}
 &\widetilde K_{\mathrm{Z},\boldsymbol{r}}
     \bigl(|s_{0A} s_{0B}\rangle\otimes|\xi\rangle\bigr)\\
 &\quad =
 \bigl({}_X\langle h,h|E_{\mathrm Z}|s_{0A} s_{0B}\rangle\bigr)
 G_{s_{0A} s_{0B}}^{{m_A}{n_A}{m_B}{n_B}}|\xi\rangle .
\end{aligned}
\label{eq:zhke-record}
\end{equation}
Equation~\eqref{eq:zhke-record} specifies the operator on each
control basis state and hence, by linearity, on their superpositions.
Histories contributing to the \emph{same} record are added as
amplitudes. Only after forming that record's density operator are all accepted records summed, as in Eq.~\eqref{eq:noisy_recursive_operation}. 

\subsection{Bell diagonal control and full state recursion}

For a control Bell state $|B_{yw}\rangle$ in the convention of Eq.~\eqref{eq:binary-bell-states}, only the histories $(0,y)$ and $(1,1\oplus y)$ occur.
The local control phase errors is modeled as rotation, see Eq.~\eqref{eq:zhk_control_phase_operator}, that gives these histories the relative phase $\psi_y$ of Eq.\eqref{eq:distributed_control_phases}, as shown in Eq. \eqref{eq:appD_bell_component_phases}. Evaluating the two rotated measurement bras in Eq.~\eqref{eq:zhke-record} using Eq.~ \eqref{eq:appD_phase_readout} then gives:
\begin{equation}
\begin{aligned}
T_{m_A n_A m_B n_B}^{yw}
  &= G_{0,y}^{m_A n_A m_B n_B} \\
  &\quad + (-1)^w e^{i\psi_y}
     G_{1,1\oplus y}^{m_A n_A m_B n_B}.
\end{aligned}
\label{eq:zhke-interference}
\end{equation}

\begin{equation}
\begin{aligned}
&\widetilde{K}_{\mathrm{Z},r}
  \bigl(|B_{yw}\rangle \otimes |\xi\rangle\bigr) \\
&\quad = \frac{(-1)^{hy} e^{-i\psi_y/2}}{2\sqrt{2}}\,
  T_{m_A n_A m_B n_B}^{yw} |\xi\rangle .
\end{aligned}
\label{eq:zhke-bell-record}
\end{equation}\\
The factor $1/(2\sqrt{2})$ contains one Bell amplitude and two
single qubit measurement overlaps. For fixed $y,w,m_A,n_A,m_B,n_B$, the two
accepted values of $h$ differ at most by a sign, so pooling them
gives $2|1/(2\sqrt{2})|^2=1/4$.
For an independent Bell diagonal control
$\chi_0=\sum_{y,w}p_{yw}^{(0)}|B_{yw}\rangle\langle B_{yw}|$
and data $\Omega_{ZHK}=\chi_1\otimes\chi_2\otimes\chi_3$, the
unnormalized accepted state is therefore:
\begin{equation}
 \widetilde\rho_{\mathrm{ZHK}}
 =\frac14\sum_{M,N,y,w=0}^{1}p_{yw}^{(0)}
   T_{m_A n_A m_B n_B}^{yw}\,\Omega_{ZHK}\,(T_{m_A n_A m_B n_B}^{yw})^\dagger ,
 \label{eq:zhke-bell-output}
\end{equation}
where $M=m_A=m_B$ and $N=n_A=n_B$. For the common offset $\epsilon_{C_A}=\epsilon_{C_B}=\delta$,
Eq. \eqref{eq:distributed_control_phases}   gives $\psi_0=2\delta$ and $\psi_1=0$: the control
offset changes the relative phase of the $00/11$ histories but
not of the $01/10$ histories. Gate errors still enter both through
Eqs.~\eqref{eq:zhke-history-zero}--\eqref{eq:zhke-history-one}.

Equation~\eqref{eq:zhke-bell-output} is a specialization, not a
Bell diagonal approximation for later layers. In the cascade we
use Eq.~\eqref{eq:zhke-record} directly in Eq.~\eqref{eq:noisy_recursive_operation}, with four
independent copies of the preceding accepted state, including any
Bell basis coherences. The success probability and normalized output
then follow from Eq.\eqref{eqn_success_prob}, and the yield from Eq. \eqref{eq:protocol_dependent_yield} with $n_{\mathrm{ZHK}}=4$.

\bibliographystyle{IEEEtran}
\bibliography{references}

\end{document}